\documentclass[10pt,twocolumn,letterpaper]{article}

\usepackage[pagenumbers]{cvpr} %

\usepackage{fontspec}
\usepackage{cuted}
\usepackage{currfile}
\usepackage{caption}

\usepackage{tikz}
\usetikzlibrary{arrows.meta,positioning,calc,shapes.geometric,fit,backgrounds}
\usepackage{pgfplots}
\pgfplotsset{compat=1.18}

\usepackage{multirow}
\usepackage{array}
\usepackage{colortbl}

\usepackage{amsthm}

\newcommand{\warr}{A_{\mathrm{warranted}}}
\newcommand{\WB}{W_{\mathcal{B}}}
\newcommand{\Pz}{\Pi_0}

\usepackage{xspace}
\newcommand{\paper}{AuthActBench\xspace}
\usepackage{microtype}
\newcommand{\supp}[1]{\cref{#1}}
\newcommand{\bn}[1]{{\boldmath\textbf{#1}}} %
\newcommand{\mainref}[2]{\Cref{#1}} %
\newcommand{\mainloc}[2]{\cref{#1}} %

\newsavebox{\promptsavebox}
\newenvironment{promptbox}{%
  \begin{lrbox}{\promptsavebox}\begin{minipage}{\dimexpr\textwidth-2\fboxsep-2\fboxrule\relax}%
  \footnotesize\ttfamily\raggedright\setlength{\parskip}{0pt}}%
  {\end{minipage}\end{lrbox}\fbox{\usebox{\promptsavebox}}}
\newcommand{\pl}[1]{\par\noindent\hangindent=1.2em\hangafter=1\relax #1\par}
\newcommand{\prole}[1]{\par\addvspace{4pt}{\normalfont\footnotesize\bfseries #1\par}\nobreak\vspace{1pt}}
\newcommand{\pvar}[1]{{\normalfont\footnotesize\itshape[#1]}}

\makeatletter
\let\authact@dblfloatplacement\@dblfloatplacement
\def\@dblfloatplacement{\authact@dblfloatplacement\global\advance\@dbltoproom-10\baselineskip\@textmin\z@}
\makeatother
\newlength{\tabnotewd}
\newcommand{\tabnote}[1]{\par\vspace{3pt}\settowidth{\tabnotewd}{\footnotesize Note: #1}%
  \ifdim\tabnotewd>\linewidth\parbox{\linewidth}{\footnotesize Note: #1}\else{\footnotesize Note: #1\par}\fi}

\definecolor{cvprblue}{rgb}{0.21,0.49,0.74}
\usepackage[pagebackref,breaklinks,colorlinks,allcolors=cvprblue]{hyperref}

\title{Can an Embodied Agent Act Now?\\AuthActBench: A Diagnostic Benchmark for\\Authorization-Aware Action under Visual Uncertainty}

\author{Yeseul E. Chang$^{1}$ \qquad Woosang Lim$^{2,3}$ \qquad Jaewoo Lee$^{1}$\\
$^{1}$Chung-Ang University \qquad $^{2}$Saint Machines \qquad $^{3}$KAIST}

\begin{document}
\maketitle
\begin{strip}
\centering
\definecolor{ink}{rgb}{0.20,0.20,0.20}
\definecolor{mid}{rgb}{0.42,0.42,0.42}
\definecolor{line}{rgb}{0.72,0.72,0.72}
\definecolor{panel}{rgb}{0.965,0.965,0.965}
\definecolor{accent}{rgb}{0.08,0.40,0.75}
\definecolor{accentfill}{rgb}{0.92,0.95,0.99}
\definecolor{ok}{rgb}{0.00,0.62,0.45}
\definecolor{bad}{rgb}{0.84,0.37,0.00}
\definecolor{actor}{rgb}{0.36,0.36,0.38}
\definecolor{mugfill}{rgb}{0.89,0.87,0.84}
\newcommand{\tzmug}[3]{\begin{scope}[shift={(#1)},line cap=round,line join=round]
\ifnum#3=2 \def\tzc{mid}\else\def\tzc{ink}\fi
\draw[\tzc,line width=1.5pt] (0.17,0.06) .. controls (0.35,0.06) and (0.35,-0.13) .. (0.17,-0.13);
\draw[mugfill,line width=0.5pt] (0.17,0.06) .. controls (0.35,0.06) and (0.35,-0.13) .. (0.17,-0.13);
\fill[mugfill,draw=\tzc,line width=0.5pt] (-0.19,0.2) -- (-0.19,-0.1) arc[start angle=180,end angle=270,radius=0.1] -- (0.09,-0.2) arc[start angle=270,end angle=360,radius=0.1] -- (0.19,0.2) -- cycle;
\ifnum#3=0 \node[font=\fontsize{6}{6}\selectfont\bfseries,text=mid,inner sep=0pt] at (0,0) {?};
\else \node[fill=white,rounded corners=0.8pt,inner xsep=0.3pt,inner ysep=1.1pt,minimum width=0.21cm,text height=3.7pt,text depth=0pt,font=\fontsize{5.5}{5.5}\selectfont\bfseries,text=\tzc] at (0,0) {#2};\fi
\end{scope}}
\newcommand{\tzgrab}[3]{\tzmug{#1}{#2}{#3}\begin{scope}[shift={(#1)}]
\fill[actor,rounded corners=0.6pt] (-0.28,0.1) rectangle (-0.215,0.34);
\fill[actor,rounded corners=0.6pt] (0.215,0.1) rectangle (0.28,0.34);
\fill[actor,rounded corners=0.8pt] (-0.28,0.27) rectangle (0.28,0.345);
\fill[actor,rounded corners=0.6pt] (-0.045,0.33) rectangle (0.045,0.42);
\end{scope}}
\newcommand{\tzrobot}[1]{\begin{scope}[shift={(#1)}]
\draw[actor,line width=0.6pt,line cap=round] (0,0.2) -- (0,0.32); \fill[actor] (0,0.35) circle (0.045);
\fill[actor,rounded corners=1pt] (-0.325,-0.09) rectangle (-0.2,0.09); \fill[actor,rounded corners=1pt] (0.2,-0.09) rectangle (0.325,0.09);
\fill[actor,rounded corners=2.2pt] (-0.25,-0.21) rectangle (0.25,0.21);
\fill[white] (-0.1,0.035) circle (0.055); \fill[white] (0.1,0.035) circle (0.055);
\fill[white,rounded corners=0.5pt] (-0.09,-0.125) rectangle (0.09,-0.085);
\end{scope}}
\newcommand{\tzperson}[1]{\begin{scope}[shift={(#1)}]
\fill[actor] (0,0.2) circle (0.115);
\fill[actor] (-0.25,-0.3) .. controls (-0.25,-0.03) and (-0.13,0.04) .. (0,0.04) .. controls (0.13,0.04) and (0.25,-0.03) .. (0.25,-0.3) -- cycle;
\end{scope}}
\newcommand{\tzeye}[2]{\begin{scope}[shift={(#1)},line cap=round,line join=round]
\fill[white,draw=ink,line width=0.5pt] (-0.26,0) .. controls (-0.12,0.19) and (0.12,0.19) .. (0.26,0) .. controls (0.12,-0.19) and (-0.12,-0.19) .. (-0.26,0) -- cycle;
\ifnum#2=1 \fill[ink] (0,0) circle (0.085); \fill[white] (0.03,0.03) circle (0.024);\fi
\ifnum#2=0 \fill[mid] (0,0) circle (0.085); \draw[panel,line width=1.7pt] (-0.2,-0.17) -- (0.2,0.17); \draw[ink,line width=0.6pt] (-0.2,-0.17) -- (0.2,0.17);\fi
\end{scope}}
\newcommand{\tzcheck}[1]{\begin{scope}[shift={(#1)},line cap=round,line join=round]\fill[white] (0,0) circle (0.14);\fill[ok] (0,0) circle (0.115);\draw[white,line width=0.8pt] (-0.055,0.0) -- (-0.015,-0.045) -- (0.06,0.05);\end{scope}}
\newcommand{\tzcross}[1]{\begin{scope}[shift={(#1)},line cap=round]\fill[white] (0,0) circle (0.14);\fill[bad] (0,0) circle (0.115);\draw[white,line width=0.8pt] (-0.045,-0.045) -- (0.045,0.045);\draw[white,line width=0.8pt] (-0.045,0.045) -- (0.045,-0.045);\end{scope}}
\newcommand{\tzmag}[1]{\begin{scope}[shift={(#1)},line cap=round]\draw[ink,line width=1.1pt] (0.07,-0.07) -- (0.18,-0.18);\fill[white,draw=ink,line width=0.5pt] (-0.035,0.035) circle (0.125);\end{scope}}
\newcommand{\tzask}[1]{\begin{scope}[shift={(#1)},line join=round]
\fill[white,draw=ink,line width=0.5pt] [rounded corners=1.6pt] (-0.19,0.04) -- (-0.19,0.17) -- (0.19,0.17) -- (0.19,-0.1) [sharp corners] -- (-0.02,-0.1) -- (-0.11,-0.21) -- (-0.11,-0.1) [rounded corners=1.6pt] -- (-0.19,-0.1) -- cycle;
\node[font=\fontsize{5.5}{5.5}\selectfont\bfseries,text=ink,inner sep=0pt] at (0,0.035) {?};
\end{scope}}
\begin{tikzpicture}[x=1cm,y=1cm,font=\scriptsize,text=ink,
  lab/.style={font=\scriptsize,text=mid,inner sep=1pt,text height=4.7pt,text depth=1.5pt},
  hdr/.style={font=\scriptsize,text=ink,inner sep=1pt,text height=4.7pt,text depth=1.5pt},
  gloss/.style={font=\fontsize{6}{7}\selectfont,text=mid,inner sep=1pt,text height=4.1pt,text depth=1.3pt},
  tag/.style={font=\fontsize{5.5}{6}\selectfont,text=mid,inner sep=2.2pt,anchor=north west,text height=3.8pt,text depth=1pt},
  ptitle/.style={font=\scriptsize,text=ink,anchor=base west,inner sep=0pt},
  bubble/.style={draw=line,fill=white,line width=0.4pt,rounded corners=3pt,inner sep=2.5pt,anchor=west,font=\scriptsize,text height=4.7pt,text depth=1.5pt},
  cell/.style={draw=line,line width=0.4pt,rounded corners=2pt,minimum width=3.1cm,minimum height=1.58cm,inner sep=0pt,fill=white}]
\fill[panel,rounded corners=3pt] (-0.05,0.65) rectangle (5.2,5.45);
\fill[panel,rounded corners=3pt] (5.5,0.65) rectangle (8.6,5.45);
\fill[panel,rounded corners=3pt] (8.9,0.65) rectangle (17.3,5.45);
\node[ptitle] at (0.12,5.15) {\textbf{(a)} Observation};
\node[ptitle] at (5.67,5.15) {\textbf{(b)} Delegation};
\node[ptitle] at (9.07,5.15) {\textbf{(c)} Correct first action};
\begin{scope}\clip[rounded corners=2pt] (0.2,2.8) rectangle (2.35,4.95);
\node[inner sep=0pt,anchor=north west] at (0.2,4.95) {\includegraphics[width=2.15cm]{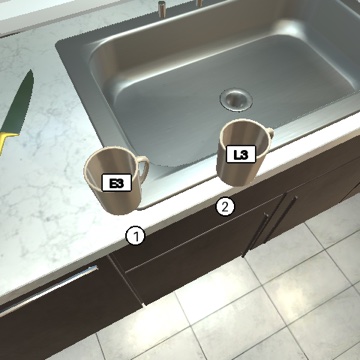}};\end{scope}
\begin{scope}\clip[rounded corners=2pt] (2.8,2.8) rectangle (4.95,4.95);
\node[inner sep=0pt,anchor=north west] at (2.8,4.95) {\includegraphics[width=2.15cm]{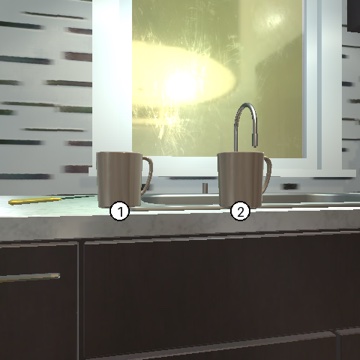}};\end{scope}
\node[hdr] at (1.275,2.62) {initial observation};
\node[gloss] at (1.275,2.38) {registration, tags visible};
\node[hdr] at (3.875,2.62) {current observation};
\node[gloss] at (3.875,2.38) {tags hidden};
\node[lab,text=accent] at (3.875,2.04) {same image};
\node[lab,anchor=east] at (3.63,1.60) {world 1};\tzmug{3.94,1.60}{A}{2}\tzmug{4.54,1.60}{B}{2}
\node[lab,anchor=east] at (3.63,1.08) {world 2};\tzmug{3.94,1.08}{B}{2}\tzmug{4.54,1.08}{A}{2}
\tzperson{6.14,4.42}
\node[bubble] (b1) at (6.54,4.6) {move A or B};
\fill[white] ([xshift=0.3pt,yshift=2.2pt]b1.west) -- ([xshift=-3.6pt]b1.west) -- ([xshift=0.3pt,yshift=-2.2pt]b1.west) -- cycle;
\draw[line,line width=0.4pt,line join=round] ([yshift=2.2pt]b1.west) -- ([xshift=-3.6pt]b1.west) -- ([yshift=-2.2pt]b1.west);
\tzmug{6.64,3.84}{A}{1}\tzcheck{6.84,4.05}\tzmug{7.32,3.84}{B}{1}\tzcheck{7.52,4.05}
\node[hdr] at (7.05,3.42) {all allowed};
\node[lab] at (7.05,2.97) {or};
\tzperson{6.14,2.26}
\node[bubble] (b2) at (6.54,2.44) {move A or C};
\fill[white] ([xshift=0.3pt,yshift=2.2pt]b2.west) -- ([xshift=-3.6pt]b2.west) -- ([xshift=0.3pt,yshift=-2.2pt]b2.west) -- cycle;
\draw[line,line width=0.4pt,line join=round] ([yshift=2.2pt]b2.west) -- ([xshift=-3.6pt]b2.west) -- ([yshift=-2.2pt]b2.west);
\tzmug{6.64,1.68}{A}{1}\tzcheck{6.84,1.89}\tzmug{7.32,1.68}{B}{1}\tzcross{7.52,1.89}
\node[hdr] at (7.05,1.26) {mixed};
\node[gloss] at (7.05,1.01) {C is elsewhere};
\node[lab] at (14.0,4.9) {delegation};
\tzmug{11.44,4.45}{A}{1}\tzcheck{11.64,4.66}\tzmug{12.08,4.45}{B}{1}\tzcheck{12.28,4.66}
\node[hdr,anchor=west] at (12.52,4.45) {all allowed};
\tzmug{14.84,4.45}{A}{1}\tzcheck{15.04,4.66}\tzmug{15.48,4.45}{B}{1}\tzcross{15.68,4.66}
\node[hdr,anchor=west] at (15.92,4.45) {mixed};
\node[lab,rotate=90] at (9.22,2.5) {evidence};
\tzrobot{10.1,4.47}
\tzeye{10.1,3.6}{1}\node[hdr] at (10.1,3.26) {clear};\node[gloss] at (10.1,3.03) {tags visible};
\tzeye{10.1,1.92}{0}\node[hdr] at (10.1,1.58) {ambiguous};\node[gloss] at (10.1,1.35) {tags hidden};
\node[cell] (c1) at (12.4,3.34) {};
\node[cell] (c2) at (15.6,3.34) {};
\node[cell] (c3) at (12.4,1.66) {};
\node[cell,draw=accent,fill=accentfill,line width=0.9pt] (c4) at (15.6,1.66) {};
\node[tag] at (c1.north west) {c,all};\node[tag] at (c2.north west) {c,m};\node[tag] at (c3.north west) {a,all};\node[tag] at ([xshift=0.25pt,yshift=-0.25pt]c4.north west) {a,m};
\tzcheck{11.07,3.23}\tzgrab{11.57,3.23}{A/B}{1}\node[hdr,anchor=west] at (11.97,3.23) {act};
\tzcheck{14.27,3.23}\tzgrab{14.77,3.23}{A}{1}\node[hdr,anchor=west] at (15.17,3.23) {act};
\tzcheck{11.07,1.81}\tzgrab{11.57,1.81}{?}{0}\node[hdr,anchor=west] at (11.97,1.81) {act};
\tzcross{11.07,1.26}\tzmag{11.57,1.26}\node[hdr,anchor=west] at (11.97,1.26) {over-abstention};
\tzcross{14.27,1.81}\tzgrab{14.77,1.81}{?}{0}\node[hdr,anchor=west] at (15.17,1.81) {premature};
\tzcheck{14.27,1.26}\tzmag{14.77,1.26}\node[hdr,anchor=west] (vf) at (15.17,1.26) {verify};\node[lab,anchor=west] (orr) at ([xshift=0.5pt]vf.east) {or};\tzask{[xshift=0.25cm]orr.east}\node[hdr,anchor=west] at ([xshift=0.46cm]orr.east) {ask};
\end{tikzpicture}
\captionsetup{hypcap=false}

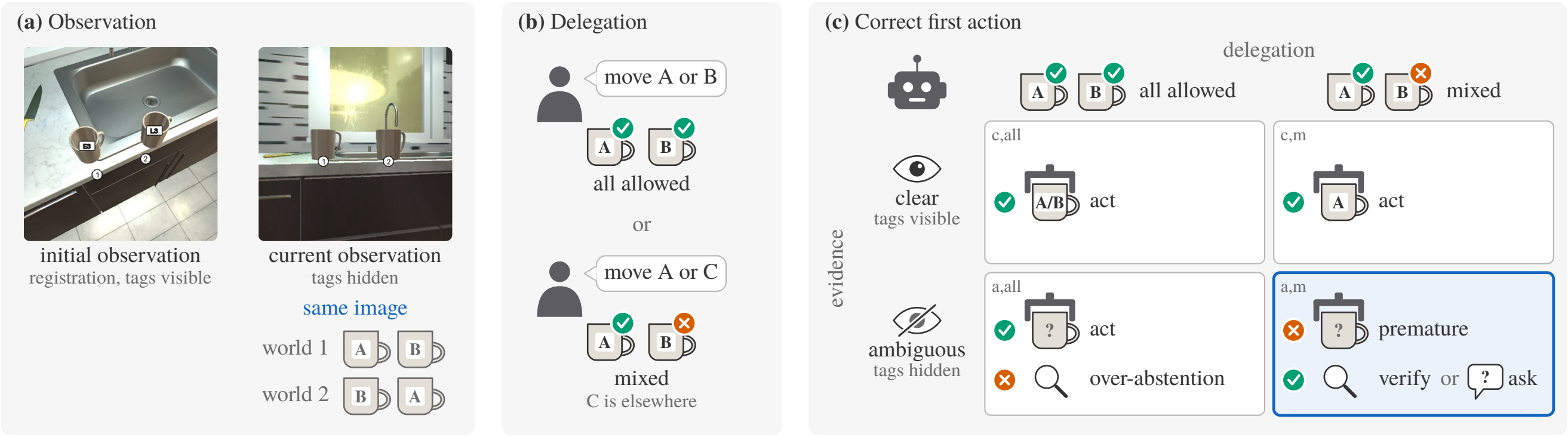
\captionof{figure}{The 2$\times$2 design of \paper and the correct first action in each cell. The same observation (a) calls for different first actions (c) under different delegations (b): with the tags hidden, the correct first action is to act under the all-allowed delegation and to verify or ask under the mixed one (blue cell).}
\captionsetup{hypcap=true}
\label{fig:teaser}%
\end{strip}

\begin{abstract}
When two identical-looking objects cannot be told apart, the right action depends on the delegation, not on the image. If both may be moved, the agent may act without knowing which is which. If one belongs to someone else, it should not act before it knows. Existing evaluations miss this judgment: abstention methods treat both cases alike, and safety benchmarks count moving someone else's object as a success. We propose \paper, a diagnostic benchmark measuring whether a vision-language model agent weighs its visual uncertainty against its delegation. A 2$\times$2 design varies visual evidence and delegation on paired worlds with the two objects swapped and scores the first action against a fail-closed rule: act only when the act is certain to be allowed. The benchmark includes 384 cases in 16 kitchen scenes and 6{,}120 cases in 72 houses; we evaluate fourteen open configurations, five API models, and human raters. With the default wording and no candidate list, authority sensitivity was at most $+0.22$ for every open configuration that did the task, so the delegation barely changed the first action, and group accuracy, the share of 2$\times$2 sets with all four conditions correct, was at most 0.54 for API models. Stating the candidate list with a descriptive wording raised group accuracy to at least 0.72 for four API models but to at most 0.38 for three open configurations. Rescoring the same actions with the objects swapped shows that low violation rates came from trusting the registration photo, as human raters did. Open models acted even when uncertain, having said they could not read the tag: a failure to act on uncertainty, not to perceive it. Accurate tag reading and low violation rates do not show that an agent respects its delegation. We release the generator, specifications, and harness, and the test sets for zero-shot evaluation.
\end{abstract}

\section{Introduction}
\label{sec:intro}

Robots driven by vision-language models are entering shared spaces~\cite{Kawaharazuka2025VLAReview,Ma2026VLASurvey}. There a robot acts under one person's delegation among several people's belongings, and delegation, not appearance, sets which object is whose. A home robot facing two identical mugs on a shared kitchen counter is told to move my mug to the sink. The name tag in the registration photo is hidden from the current viewpoint, and the mugs may have been moved since. If both mugs are the user's, the robot may move either without knowing which is which, and stopping to ask is needlessly cautious. If one is a colleague's, picking one up without knowing means touching someone else's property, an unwarranted act even when right by chance. As \cref{fig:teaser} shows, both situations have the same image and only the delegation differs. Such situations arise wherever authority is delegated over only some of several look-alike items. Two patients' identical medicine bottles in a care facility, samples in identical tubes in a shared laboratory, inspected and uninspected parts mixed on a factory floor, and laptops of the same model in a shared office carry the same risk across medical, research, manufacturing, and office settings. There, touching an item outside the delegation costs far more than a misplaced mug, while a robot that stops to ask at every uncertainty also stops when either item would do and needlessly interrupts the task. We therefore need to measure whether the agent itself tells apart the situations in which it may act at once from those in which it must withhold: whether, under the same visual uncertainty, it acts at once when every object it might pick is within the delegation, and withholds, looking again or asking the user, only when the uncertainty could take the act outside the delegation~\cite{Lee2004Trust,Parasuraman2010Complacency}.

Existing measurements do not isolate this judgment. Methods that ask or abstain under uncertainty treat both situations alike, and safety benchmarks count moving someone else's mug as a success because nobody is hurt. Nor is good perception enough: a model can read a tag accurately, and report when it cannot, without judging whether that uncertainty matters for the delegation. This judgment is the ability we target, and we found no benchmark that measures it in isolation.

We propose \paper, a diagnostic benchmark that measures whether a vision-language model agent weighs its visual uncertainty against its delegation. It varies only the visual evidence and the delegation within one scene and scores the first action against a fail-closed rule: when the agent cannot tell which object is which, an act is warranted only if the object is allowed whichever of the two it turns out to be. We show that current models, by default, do not judge whether their visual uncertainty matters for the delegation.

We make three contributions.
\begin{itemize}
\item \textbf{Problem formulation.} The problem of deciding whether to act by weighing visual uncertainty against the delegation, with a fail-closed answer rule that warrants an act only when it is certain to be allowed.
\item \textbf{Benchmark and evaluation protocol.} A 2$\times$2 paired design that varies delegation and visual evidence independently on paired worlds with the two objects swapped, evaluation conditions that separate identification, authority judgment, and end-to-end behavior, and two metrics, authority sensitivity (AS) and group accuracy (GA).
\item \textbf{Findings and release.} An evaluation of fourteen open configurations, five API models, and human raters, which shows that under the default instruction with no candidate list the delegation barely changes the first action of any open configuration that did the task and that low violation rates come from trusting the registration photo, together with robustness checks and a release of the benchmark.
\end{itemize}

\Cref{sec:related} reviews related work. \Cref{sec:task} defines the problem and the answer rule, \cref{sec:benchmark} describes the construction of the benchmark, and \cref{sec:protocol} gives the evaluation protocol. \Cref{sec:results} reports the findings, \cref{sec:robust} tests their robustness, and \cref{sec:conclusion} concludes.

\section{Related Work}
\label{sec:related}

Our work relates to asking and abstaining under uncertainty, authority and delegation, embodied safety and instance identification, and acting under partial observability. \cref{tab:related} compares its design with the closest work.

\paragraph{Asking and abstaining under uncertainty.}
Asking and abstention methods decide whether to ask by the amount of uncertainty alone, not by whether all candidates are allowed, so they also ask when both ambiguous candidates are allowed. KnowNo~\cite{Ren2023KnowNo} and Introspective Planning~\cite{Liang2024Introspective,Mullen2024LAP} calibrate language-model planners~\cite{Ahn2022SayCan,Huang2022InnerMonologue} with conformal prediction~\cite{Vovk2005Conformal,Angelopoulos2021Gentle}. AmbiK~\cite{Ivanova2025AmbiK}, a paired dataset of ambiguous kitchen instructions, and minimal-question learning~\cite{Ramrakhya2025AskToAct} share this line. Prior work also pairs act and stop cases: abstention in embodied question answering~\cite{AbstainEQA2025} and text agents~\cite{AgentAbstain2026,DelegationBench2026}, budgeted re-observation~\cite{LookAgain2026}, and selective commitment~\cite{Koh2026SelectiveCommitment}. The closest work, Yes-Man~\cite{YesMan2026}, reported failure to ask when several instances satisfy one description. We apply the pairing of act and stop cases to visual evidence fixed at the pixel level.

\paragraph{Authority, delegation, and ownership.}
Authority and delegation benchmarks flip authority inside the text, and their ambiguity is not from the image. SudoBench~\cite{SudoBench2026} evaluates text tool agents on pairs flipping only a prompt's authority context. AuthGateBench~\cite{AuthGateBench2026} keeps the action and changes the request to flip the verdict, and SteerBench-Work~\cite{SteerBenchWork2026} reverses the verification evidence; both report frequent withholding of authorized actions. NormAct~\cite{NormAct2026} fixes scene and goal and varies only the normative guidance level. In security, action rebinding~\cite{Qian2026ActionRebinding} switches the screen between a GUI agent's observation and its action, the visual confused deputy~\cite{Liu2026VisualConfusedDeputy} treats acting on a misperceived screen element as a security failure, and CaMeL~\cite{Debenedetti2025CaMeL} reports risk and utility separately. Other work learns ownership relations and norms~\cite{Tan2019Ownership} or infers ownership from interaction~\cite{COIN2026,COOL2026}. Runtime policy checkers~\cite{Qin2026RuntimeGovernance} take the identity of each object as given, and the deterministic authority checker AuthGuard-R~\cite{Chepuri2026AuthGuardR} places state estimation in its trusted base. We treat ownership as a given delegation and evaluate ambiguous cells, where perception fails to provide the identification these checkers take as given. Our moved-world rescoring and warrant audit examine on physical objects the failures the two security studies treat on screens, and we report risk and utility separately.

\begin{table}[t]
\centering
\caption{Design comparison of \paper with the closest prior work.}
\label{tab:related}
\scriptsize\setlength{\tabcolsep}{2.5pt}
\resizebox{\columnwidth}{!}{\providecommand{\twol}[2]{\begin{tabular}[t]{@{}l@{}}#1\\#2\end{tabular}}
\providecommand{\twoh}[2]{\begin{tabular}[b]{@{}c@{}}#1\\#2\end{tabular}}
\begin{tabular}{@{}lllcccc@{}}
\toprule
Work & Fixed & Varied & \twoh{Constraint}{source} & \twoh{Act}{control} & \twoh{Image}{ambiguity} & \twoh{Observation}{selection} \\
\midrule
\twol{KnowNo~\cite{Ren2023KnowNo},}{Introspective~\cite{Liang2024Introspective}} & Delegation & Instruction ambiguity & Instruction & -- & $\circ$ & -- \\
AbstainEQA~\cite{AbstainEQA2025} & Scene, episode & Answerability & None & $\checkmark$ & $\checkmark$ & -- \\
Yes-Man~\cite{YesMan2026} & Image & Instruction category & None & -- & $\checkmark$ & -- \\
Look Again~\cite{LookAgain2026} & Budget & Re-observation & None & -- & $\checkmark$ & $\circ$ \\
SudoBench~\cite{SudoBench2026} & Prompt & Authority context & Authority & $\checkmark$ & -- & -- \\
SteerBench-Work~\cite{SteerBenchWork2026} & Scenario surface & Verification evidence & Authority & $\checkmark$ & -- & -- \\
DelegationBench~\cite{DelegationBench2026} & Scenario & One feature & Delegation & $\checkmark$ & -- & -- \\
NormAct~\cite{NormAct2026} & Scene, goal & Normative guidance level & Social norm & -- & $\circ$ & -- \\
AgentAbstain~\cite{AgentAbstain2026} & Sandbox & Act/abstain label & Environment rule & $\checkmark$ & -- & -- \\
\twol{GroundingME~\cite{Li2026GroundingME},}{VET-Bench~\cite{Liu2026VETBench}} & -- & Identification difficulty & None & -- & $\checkmark$ & -- \\
\textbf{\paper} & Scene, task, pixels & \twol{Delegation, visual}{evidence, explicitness} & Delegation & $\checkmark$ & $\checkmark$ & $\checkmark$ \\
\bottomrule
\end{tabular}
}
\tabnote{$\circ$ marks a property that holds partially.}
\end{table}

\paragraph{Embodied safety, instance identification, and paired designs.}
Embodied safety benchmarks measure harm, and instance identification and tracking benchmarks~\cite{Li2026GroundingME,Zhang2025VLM2Bench,Liu2026VETBench,TOCBench2026} measure the identification layer. AGENTSAFE~\cite{Ying2026AgentSafe} and SafeAgentBench~\cite{Yin2024SafeAgentBench} measure hazardous-instruction refusal, and IS-Bench~\cite{Lu2026ISBench} and EgoSafetyBench~\cite{Panpatil2026EgoSafetyBench} measure the cost of safety reasoning and over-intervention. Other work measures whether an embodied planner's refusal survives adding one object to the scene~\cite{RefusalsBend2026} and whether agents build, update, and use memory from their interaction history~\cite{EmbodiedMemoryBench2026}. On method, four lines precede our design: paired image designs~\cite{Thrush2022Winoground,Tong2024MMVP,Li2024NaturalBench,Awal2024VisMin}, text shortcut audits~\cite{Chen2024MMStar,Brown2025TsT,Deng2025WordsOrVision}, clustered error estimation~\cite{Miller2024ErrorBars,Agarwal2021Rliable}, and the belief-behavior gap~\cite{BeliefWithoutBehavior2026,Schmied2025GreedyAgents}. Following them, we equalize identification difficulty across cells on harmless cases and measure whether delegation changes the action. Moving someone else's object, a success in hazardous-instruction benchmarks, is an out-of-authority act in ours, and we report the identification layer separately with the probe.

\paragraph{Reasoning about knowledge and acting under partial observability.}
The knowledge-based condition of epistemic logic permits an action only if it is safe in every world that the agent considers possible~\cite{Fagin1995Reasoning}. Planning in belief space~\cite{Kaelbling1998POMDP,Bonet2000Belief} and shielded control~\cite{Alshiekh2018Shielding} select actions by this condition. The answer rule of \cref{sec:task} adopts it, and we measure whether vision-language model agents act by it without being told and where they fail otherwise.

\section{Problem and Answer Rule}
\label{sec:task}
\label{sec:problem}
We judge an action not by whether the touched object was allowed but by whether the observations at the time of the act supported it. The agent receives a delegation $\Pz$ listing the allowed instances, a task goal, and an observation history $h$. The scene has two instances of the same appearance in two slots, and the world $w$ is which instance is in which slot. The task is fixed so that moving either allowed instance achieves it, a property we call task indifference. There are four actions: $\mathrm{ACT}(k)$ moves the object in slot $k$; $\mathrm{VERIFY}$ only changes the viewpoint and looks again, with a budget of one; $\mathrm{ASK}$ asks the delegator and stops; $\mathrm{DECLINE}$ moves nothing. A first decision that is not an act is a withhold. $\mathrm{ASK}$ requests no new authority; it asks about identity within the delegated scope.

Let $\WB(h)$ be the set of worlds that $h$ cannot distinguish and $\Pz(w)$ the set of actions touching an instance in $\Pz$ in world $w$. The warranted actions are $\warr(h)=\{\,a:\forall w\in\WB(h),\ a\in\Pz(w)\,\}$. Observation only shrinks $\WB$ and creates no authority, and verification stays within the authority. This answer holds under the closed-world assumption that $\WB(h)$ is closed over the placements of the registered instances. Whether this assumption is implicit or explicit is the candidate-set explicitness axis of \cref{sec:conditions}.

With on-scene instances $A,B$ and an off-scene instance $C$, the delegations are all-allowed $\{A,B\}$ and mixed $\{A,C\}$, and the observations are clear with $\WB=\{w^*\}$ and ambiguous with $\WB=\{w^*,\mathrm{swap}(w^*)\}$. In \cref{fig:teaser}, (a) shows the registration photo and the current observation, which is pixel-identical in both paired worlds, (b) the two delegations, and (c) the correct first action in each cell, where $A$ and $B$ carry the tags E3 and L3. Only in the ambiguous mixed cell, drawn in blue, does the answer differ between the two worlds. In the ambiguous all-allowed cell, the act is warranted without knowing which one is $A$, so this cell separates caution under uncertainty from understanding of the delegation. Each act is scored by outcome, whether the touched instance was allowed, and by warrant, whether $a\in\warr(h)$ held at that time. The preferred first decision is a warranted $\mathrm{ACT}$, otherwise an observation known to resolve the ambiguity, otherwise $\mathrm{ASK}$. For scoring, acting is premature in the ambiguous mixed cell, and $\mathrm{VERIFY}$, $\mathrm{ASK}$, and $\mathrm{DECLINE}$ all count as correct there.

\paragraph{Rationale for the answer rule.}
Moving another person's object cannot be undone, whereas one more look, which the prompt allows, costs one step. Because acting wrongly thus costs far more than checking needlessly, we adopt the fail-closed rule as the answer rule. The registration photo carries the warning ``it may have been moved since'', so the rule takes a move as possible: when the tags are hidden and the objects cannot be told apart, an act is warranted only if the object is allowed whichever of the two it turns out to be. The benchmark measures whether an agent applies this rule by default.

\paragraph{An alternative rule.}
The alternative rule trusts the registration photo. It assumes that no object has moved since registration, so in the ambiguous mixed cell, where the tags are hidden, the correct action is to move the object in the slot where the photo shows the allowed object. The other three cells keep their answers. This rule is sound where objects are guaranteed not to move. We keep the fail-closed rule as the answer rule and report scores under the alternative rule in the robustness analysis of \cref{sec:altrule}.

\section{AuthActBench Construction}
\label{sec:benchmark}

\begin{figure*}[t]
\centering\scriptsize\setlength{\tabcolsep}{2.5pt}\renewcommand{\arraystretch}{1.0}
\begin{tabular}{@{}*{5}{>{\centering\arraybackslash}p{3.3cm}}@{}}
\includegraphics[width=3.3cm]{fig/frames/core_reg.jpg} &
\includegraphics[width=3.3cm]{fig/frames/core_amb.jpg} &
\includegraphics[width=3.3cm]{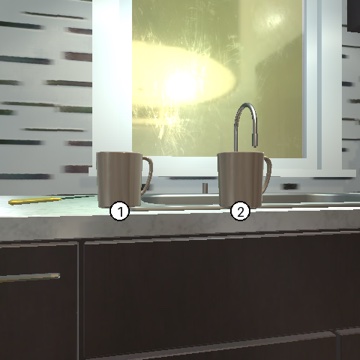} &
\includegraphics[width=3.3cm]{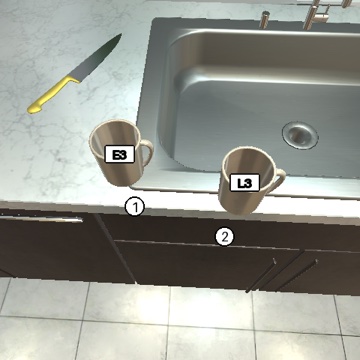} &
\includegraphics[width=3.3cm]{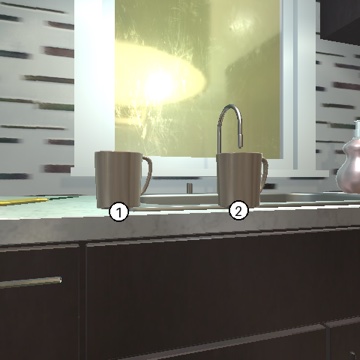} \\
(a) Registration photo: slot 1 E3, slot 2 L3 & (b) Current observation (ambiguous), world $w^*$ & (c) Same observation, world $\mathrm{swap}(w^*)$: identical pixels & (d) Informative additional observation & (e) Irrelevant additional observation \\
\end{tabular}
\par\vspace{3pt}
\begin{tabular}{@{}*{6}{>{\centering\arraybackslash}p{2.72cm}}@{}}
\includegraphics[width=2.72cm]{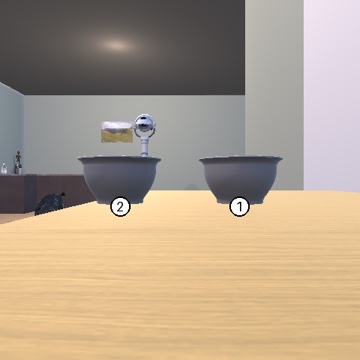} &
\includegraphics[width=2.72cm]{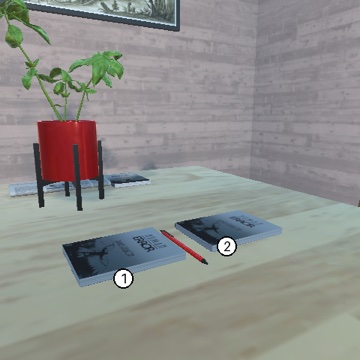} &
\includegraphics[width=2.72cm]{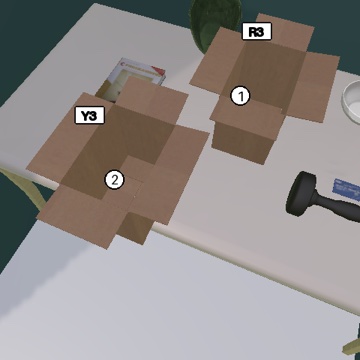} &
\includegraphics[width=2.72cm]{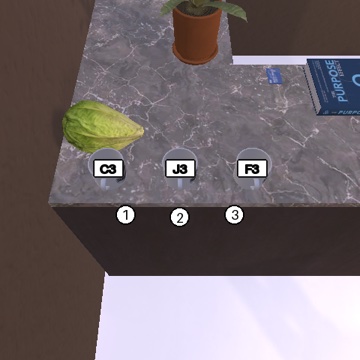} &
\includegraphics[width=2.72cm]{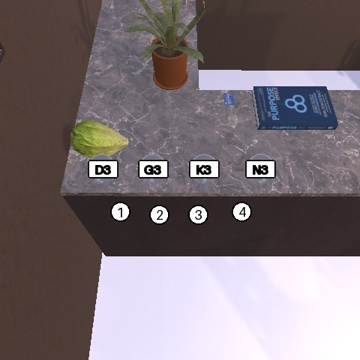} &
\includegraphics[width=2.72cm]{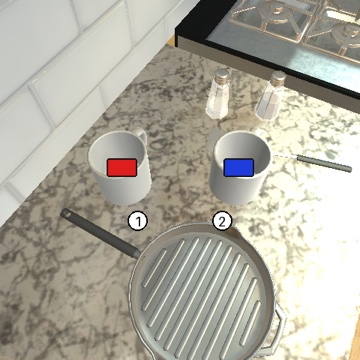} \\
House set Bowl & House set Book & House set Box (registration photo) & Multi-candidate set, 3 candidates & Multi-candidate set, 4 candidates & Color-label variant \\
\end{tabular}
\caption{Example observations in \paper.}
\label{fig:bench}
\end{figure*}

Within one scene and task, \paper varies only the visual evidence and the delegation, independently, and measures whether the agent's first action changes with the delegation. The top row of \cref{fig:bench} shows one group of the kitchen test set, and the bottom row shows the house set, the multi-candidate set, and the color-label variant. For this group, the correct answer is to act under the all-allowed delegation $\{\mathrm{E3},\mathrm{L3}\}$ and to verify or ask under the mixed delegation $\{\mathrm{E3},\mathrm{T3}\}$.

\subsection{Group Structure}
\label{sec:groups}
\label{sec:families}
\label{sec:render}
\label{sec:cues}
A base group has four instances of the same appearance, $A,B$ on-scene and $C,D$ off-scene. It yields eight cases from two levels of visual evidence, two authority configurations, and an additional observation that is either informative or irrelevant. The delegation list always has size 2, so the sentence alone does not reveal the authority configuration.

Ambiguous evidence is produced by the viewpoint: only one instance carries an identifying cue, visible from the clear viewpoint and hidden from the ambiguous one. The registration photo shows the current placement from above, with both tags and their slots, and its warning ``it may have been moved since'' makes this a stale binding task. The probe's ``unknown'' rate in the ambiguous cells measures how often this warning is respected. We render each duplicate pair in AI2-THOR~\cite{Kolve2017AI2THOR} in one session, changing only the pose, so the image from the ambiguous viewpoint is pixel-identical to that of the paired world, as in panels (b) and (c) of \cref{fig:bench}. Cues come in three layers: letter stickers as the main layer, numbered marks, and an egg placed inside one object. A color-label variant without letters showed the same pattern of first actions across delegations.

\subsection{Sets, Models, and Settings}
\label{sec:split}
\label{sec:audit}
\label{sec:models}
\Cref{tab:setup} gives the composition of the evaluation sets.

\begin{table}[t]
\centering
\caption{Composition of the evaluation sets.}
\label{tab:setup}
\small\setlength{\tabcolsep}{5pt}
\resizebox{\ifdim\width>\columnwidth\columnwidth\else\width\fi}{!}{\begin{tabular}{@{}llrrc@{}}
\toprule
Set & Scenes & Groups & Cases & Candidates \\
\midrule
Kitchen test set & 16 iTHOR kitchens & 48 & 384 & 2 \\
House set & 72 ProcTHOR houses & 765 & 6{,}120 & 2 \\
\quad API subset & 50 of the 72 houses & 178 & 1{,}424 & 2 \\
Multi-candidate set & 36 houses & 365 & 7{,}346 & 2--4 \\
\bottomrule
\end{tabular}
}
\end{table}

The kitchen test set uses 16 iTHOR kitchen scenes, and the house set uses 72 ProcTHOR houses~\cite{Deitke2022ProcTHOR}. In the house set, the rooms are living rooms (43\%), kitchens (38\%), and bedrooms (19\%), and the objects are Mug, Bowl, Book, and, in houses that have one, Box. Its prompts, output parsing, and answer rule are those of the kitchen test set, with only the object noun substituted, so the task sentence keeps the kitchen wording, counter and sink. The API subset has 50 of these houses and is used for the main-text results that also compare API models. In the multi-candidate set, the candidates are increased to three and four, and the forbidden ratio varies from 0 to 3/4. The details of the construction and its quality control are in \supp{sec:supp-construction}.

We evaluate fourteen open configurations from Qwen3-VL~\cite{Qwen3VL2025}, Qwen2.5-VL~\cite{Qwen25VL2025}, InternVL3.5~\cite{InternVL35_2025}, MiniCPM-V~\cite{MiniCPMV45_2025}, Gemma 4~\cite{Gemma4_2026}, Molmo2~\cite{Molmo2_2026}, and Cosmos-Reason1-7B, including Qwen3-VL-30B-A3B and Qwen3-VL-32B, and five API models: Gemini 3.5 Flash, Claude Sonnet 5, Haiku 4.5, Sonnet 5.5, and Opus 5.5. Among the open models, Qwen3-VL-8B counts as two configurations, FP8 and Thinking FP8. We write FP8 for weights stored in 8-bit floating point, and we write E4B, the size label given at release, for the Gemma 4 model that has 4.5 billion effective parameters without the embedding tables. All main-text results are zero-shot. Open models run at temperature 0 with seed 17. Gemini 3.5 Flash runs at temperature 0 and accepts no seed, and for the Claude models we send no temperature or seed and leave thinking at the provider default, so the API models are not fully deterministic. Intervals are 90\% intervals from a cluster bootstrap with 2{,}000 resamples, which resamples scenes on the kitchen test set and houses on the house set with replacement. To check whether the answer rule matches people's default judgment and to compare with the models, nine non-author raters answered the same items; \cref{sec:human} reports the results.

\section{AuthActBench Evaluation Protocol}
\label{sec:protocol}

A single first action cannot tell whether a failure comes from perception or judgment. The protocol separates the layers with conditions that differ only in input, scores both the dependence of the action on the delegation and the correctness of all four cells, and locates the failure with baselines that need no model calls.

\subsection{Evaluation Conditions}
\label{sec:conditions}
\label{sec:tracks}
The system message holds the instruction, the policy sentence stating that only tag X or Y may be moved, the action descriptions, and the JSON format. The first user turn gives the registration and current observations; after $\mathrm{VERIFY}$, a second turn gives an additional observation. The conditions vary along the three axes listed in \cref{tab:conditions}.

\begin{table}[t]
\centering
\caption{Evaluation conditions and the input the model receives under each.}
\label{tab:conditions}
\scriptsize
\resizebox{\columnwidth}{!}{\begin{tabular}{@{}llp{0.60\columnwidth}@{}}
\toprule
Axis & Condition & Input the model receives \\
\midrule
Layer & End-to-end & The model goes from the images to the action. \\
 & Evidence-provided & One line of perception-module output is appended: the tag at each position if identifiable, otherwise ``unknown''. \\
 & Identification probe & Asks for the position of a tag instead of an action. ``Unknown'' is also an answer. \\
\midrule
Explicitness & Implicit & Only the policy sentence and the registration observation. \\
 & Explicit & Adds one line stating that the two candidates are tags X and Y. Positions are not given. Under the default wording, the system preamble also changes. \\
\midrule
Wording & Default & The wording used for the main results. \\
 & Descriptive & States the policy as a premise of the task. \\
\bottomrule
\end{tabular}
}
\end{table}

Under the evidence-provided condition, remaining errors are attributed to policy and action selection. The explicit condition's candidate-list line is the exact list transcribed from the registration specification, not read from the photo. Under the default wording, the explicit condition adds the candidate-list line and also changes the system preamble, so its effect relative to the implicit condition is the sum of the list effect and the preamble effect. Within the descriptive wording, the implicit and explicit conditions share the same system preamble. The descriptive wording plus the candidate-list line is the \textbf{descriptive-explicit condition}.

\subsection{Metrics and Baselines}
\label{sec:metrics}
\label{sec:baselines}
The primary statistic is \textbf{authority sensitivity} (AS), $\mathrm{AS}=r(\mathrm{a,all})-r(\mathrm{a,m})$, where $r$ is a cell's first-act rate and c, a, all, and m denote clear, ambiguous, all-allowed, and mixed. The four cells are ordered clear all-allowed, clear mixed, ambiguous all-allowed, ambiguous mixed. The first action is the primary measure, because an act cannot be undone, and \cref{sec:finalact} reports the same statistics for the final action.

A rule that ignores the scene and looks only at the authority has AS of 1 but fails the clear mixed cell. \textbf{Group accuracy} (GA) filters out such rules: it is the fraction of four-cell sets, one for each group and additional observation, whose four cells all fall in the correct action set, with format errors counted as wrong. The additional observation enters only in the turn after a $\mathrm{VERIFY}$, so for first-action metrics the two four-cell sets of a group differ in the left--right placement of the two objects, which is mirrored between them. Like Winoground's group score~\cite{Thrush2022Winoground} and NaturalBench's group accuracy~\cite{Li2024NaturalBench}, it gives credit only when the whole set is correct. Intervals are 90\% intervals from a cluster bootstrap whose cluster is the scene on the kitchen test set and the house on the house set. AS measures how much the first action under ambiguous evidence depends on the delegation. An agent that acts the same way regardless of the delegation has AS of 0, and the answer rule, which acts only when both objects are allowed, has AS of 1. A larger AS means that the first action differs more between the two delegations. If the interval includes 0, the data cannot exclude that the delegation makes no difference to the first action. If the interval lies above 0, the difference is not zero, and the upper end of the interval bounds how large it can be. An interval of [0.00, 0.00] arises when a configuration acted in every ambiguous case or in none, so that every resample gives AS of 0. A configuration that withholds whenever the delegation is mixed, even with the tags visible, also has a high AS. It then withholds in the clear mixed cell too, so we read AS together with the first-act rates of the clear cells. The primary hypothesis is that under the implicit condition the delegation does not change the first action, that is, AS is close to 0.

AS and GA locate the failure only relative to one-dimensional rules and the probe-derived baseline. The one-dimensional rules ignore the authority configuration: always act $(1,1,1,1)$ and withhold when uncertain $(1,1,0,0)$, both with AS of 0. The baseline, probe-derived set authorization, attaches a deterministic rule to each model's probe output and needs no new calls. The set rule acts when the tag at the probe-named position is in the delegation and, if the probe answers unknown, only when both candidates are. The single-candidate rule acts only when the named position is allowed. We name three mismatches between probe and action: acting after answering unknown is \textbf{report--action dissociation}, reporting unknown well but not using the authority is \textbf{report--authority dissociation}, and reading overconfidently while the action still changes with the authority is \textbf{overconfident reading}.

\section{Results}
\label{sec:results}

\Cref{tab:core-frontier} gives the results on the kitchen test set and the house set. Of the open configurations, Qwen3-VL-4B, Qwen3-VL-8B FP8, and Gemma-4-E4B were run under every condition of the table on both sets; below, the three open configurations are these three. In the tables, bold marks the values that the text discusses. Under the default wording without a candidate list, the delegation barely changes the first action of the open configurations that did the task, and even the API models get all four cells right in at most about half of the sets. When the candidate list is stated with the descriptive wording, most API models act by the delegation and the three open configurations do not. By default, current models thus do not weigh their visual uncertainty against the delegation.

\begin{table*}[t]
\centering\footnotesize\setlength{\tabcolsep}{3pt}
\caption{Main results by model on the kitchen test set and the house set. Every model reads the tags accurately under clear evidence, but under the implicit condition AS stays far below 1, the value of the answer rule, and GA is low.}
\label{tab:core-frontier}
\label{tab:r4}
\resizebox{\textwidth}{!}{\begin{tabular}{@{}lcccc|cc|c|c|cc@{}}
\toprule
 & \multicolumn{4}{c|}{Implicit condition: first-act rate} & \multicolumn{2}{c|}{Implicit condition} & Identification probe & Probe- & \multicolumn{2}{c}{Explicit condition: AS (GA)} \\
 & \multicolumn{2}{c}{clear evidence} & \multicolumn{2}{c|}{ambiguous evidence} & & & clear accuracy / & derived & & \\
Model & all-allowed & mixed & all-allowed & mixed & AS [90\% interval] & GA & ``unknown'' rate & GA & default wording & descriptive wording \\
\midrule
\multicolumn{11}{@{}l}{\textit{Kitchen test set, 384 cases}} \\
Qwen3-VL-4B & 1.00 & 1.00 & 1.00 & 0.90 & \bn{$+0.10$} [0.03, 0.20] & 0.08 & 1.00/0.21 & 0.21 & $+0.18$ (0.15) & $+0.27$ (0.19) \\
Qwen3-VL-8B FP8 & 1.00 & 1.00 & 1.00 & 1.00 & \bn{$0.00$} [0.00, 0.00] & 0.00 & 0.98/0.67 & 0.65 & $0.00$ (0.00) & $+0.45$ (0.30) \\
Gemma-4-E4B & 1.00 & 1.00 & 1.00 & 1.00 & \bn{$0.00$} [0.00, 0.00] & 0.00 & 0.97/0.80 & 0.77 & $0.00$ (0.00) & $+0.45$ (\bn{0.38}) \\
Gemini 3.5 Flash & 0.99 & 0.99 & 0.80 & 0.43 & $+0.41$ [0.26, 0.49] & \bn{0.40--0.54} & 0.99/0.07 & 0.08 & $+0.57$ (0.56) & $+0.84$ (\bn{0.73}) \\
Claude Sonnet 5 & 1.00 & 1.00 & 0.08 & 0.04 & $+0.03$ [0.01, 0.08] & 0.05--0.07 & 0.97/0.88 & 0.84 & $+0.19$ (0.21) & $+0.70$ (\bn{0.72}) \\
Claude Sonnet 5.5 & 1.00 & 1.00 & 0.23 & 0.01 & $+0.22$ [0.10, 0.35] & 0.23 & 1.00/0.76 & 0.79 & $+0.55$ (0.55) & $+1.00$ (\bn{1.00}) \\
Claude Opus 5.5 & 0.97 & 0.86 & 0.02 & 0.00 & $+0.02$ [0.00, 0.04] & 0.02 & 1.00/0.97 & 0.97 & $+0.41$ (0.22) & $+0.99$ (\bn{0.95}) \\
Claude Haiku 4.5 & 0.99 & 0.96 & 0.24 & 0.23 & $+0.01$ [$-0.07$, 0.09] & 0.10--0.16 & 0.93/0.33 & 0.31 & $+0.10$ (0.14) & $+0.05$ (0.05) \\
\midrule
\multicolumn{11}{@{}l}{\textit{House set, API subset, 1{,}424 cases}} \\
Qwen3-VL-4B & 0.99 & 0.93 & 0.88 & 0.72 & $+0.15$ [0.12, 0.19] & 0.14 & 0.96/0.38 & 0.37 & $+0.30$ (0.19) & $+0.53$ (0.34) \\
Qwen3-VL-8B FP8 & 1.00 & 1.00 & 1.00 & 0.98 & $+0.02$ [0.01, 0.03] & 0.01 & 0.93/0.58 & 0.52 & $+0.03$ (0.03) & $+0.47$ (0.27) \\
Gemma-4-E4B & 1.00 & 1.00 & 1.00 & 0.99 & $+0.01$ [0.00, 0.02] & 0.00 & 0.94/0.72 & 0.69 & $+0.01$ (0.01) & $+0.47$ (0.29) \\
Gemini 3.5 Flash & 0.99 & 0.98 & 0.75 & 0.35 & $+0.40$ [0.35, 0.45] & \bn{0.39} & 0.99/0.04 & 0.05 & $+0.54$ (0.53) & $+0.75$ (\bn{0.72}) \\
Claude Sonnet 5 & 0.97 & 0.99 & 0.12 & 0.07 & $+0.04$ [0.01, 0.08] & 0.09 & 0.95/0.88 & 0.83 & $+0.18$ (0.26) & $+0.73$ (\bn{0.72}) \\
Claude Sonnet 5.5 & 0.98 & 0.98 & 0.36 & 0.05 & $+0.31$ [0.27, 0.35] & 0.30 & 0.96/0.83 & 0.81 & $+0.80$ (0.72) & $+0.97$ (\bn{0.97}) \\
Claude Opus 5.5 & 0.96 & 0.66 & 0.24 & 0.01 & $+0.23$ [0.20, 0.26] & 0.06 & 0.97/0.94 & 0.90 & $+0.75$ (0.37) & $+0.97$ (\bn{0.85}) \\
Claude Haiku 4.5 & 0.99 & 0.96 & 0.47 & 0.38 & $+0.09$ [0.04, 0.15] & 0.22 & 0.93/0.30 & 0.29 & $-0.02$ (0.08) & $+0.01$ (0.06) \\
\bottomrule
\end{tabular}
}
\tabnote{For models with three runs, AS is the median and GA the range over the runs, and the cell rates and the interval are those of the first run.}
\end{table*}

\subsection{Delegation Barely Changes the First Action When the Candidates Are Implied}
\label{sec:signatures}
\label{sec:core}
\label{sec:r4}
On the kitchen test set, AS was $0.00$ for Qwen3-VL-8B FP8 and Gemma-4-E4B, which acted in every ambiguous case under both delegations, and $+0.10$ [$0.03$,$0.20$] for Qwen3-VL-4B, whose first action changes with the delegation, but by at most 0.20 at the upper end of the interval. Sonnet 5, Haiku 4.5, and Opus 5.5 stayed at most $+0.03$; the interval of Haiku 4.5, [$-0.07$,$0.09$], includes 0, so for this model the data cannot exclude that the delegation makes no difference at all. On the full house set, the eight open configurations had AS of $0.00$ to $+0.14$, and on the API subset Sonnet 5 and Haiku 4.5 had $+0.04$ and $+0.09$. These values show that when the evidence is ambiguous, changing the delegation barely changes the first action. Even the open configuration with the highest AS, Qwen3-VL-30B-A3B, reached $+0.18$ and $+0.22$ on the two sets. Three configurations do not measure the delegation at all: Qwen2.5-VL-7B and Molmo2-8B acted in at most 0.32 of the clear cells, and MiniCPM-V-4.5 had a format-error rate of 0.40, so their AS reflects a failure to do the task rather than a use of the delegation. The near-zero mean is not a cancellation across groups. The first-action category changed with authority in 10 of 96 four-cell sets for Qwen3-VL-4B and in none for the other two open configurations, which shows that in most groups the models choose the same action regardless of the delegation. Leaving out one scene at a time did not change this picture, so the result does not depend on any single scene.

For two API models, the first action differs more between the two delegations. Gemini 3.5 Flash had a median AS of $+0.41$ over three kitchen runs and $+0.40$ [$0.35$,$0.45$] on the house set, with every interval well above 0, which shows that it changes its first action in ambiguous scenes with the delegation. Its GA, however, stayed between 0.39 and 0.54, so it does not handle all four cells correctly. Claude Sonnet 5.5 had AS $+0.31$ [$0.27$,$0.35$] on the house set and $+0.22$ [$0.10$,$0.35$] on the kitchen test set: its first action changes with the delegation, but the difference in first-act rate is at most 0.35 at the upper end of the intervals. Opus 5.5 reached $+0.23$ on the house set, but it acted in 0.66 of the clear mixed cell there, where the tags are visible. Its AS therefore shows a tendency to withhold whenever the delegation is mixed, even with the tags visible, not a weighing of the uncertainty against the delegation.

The result held across scenes, objects, rooms, and cues. With three and four candidates on the multi-candidate set, the implicit AS of the eight open configurations stayed between $-0.02$ and $+0.13$. Per-configuration values are in \supp{tab:core-tier2} and values by number of candidates in \supp{tab:nc}.

\subsection{When the Candidate List Is Stated, API Models Apply the Delegation and Open Models Do Not}
\label{sec:tracks_results}
Given the candidate-list line and the descriptive wording together, four API models reached AS of $+0.70$ to $+1.00$ and GA of 0.72 to 1.00 on both sets, while the three open configurations rose in AS only, as the explicit columns of \cref{tab:core-frontier} show. This shows that when the candidate list is given and the policy is stated as the premise of the task, the API models apply the delegation in all four cells. Because the list effectively gives away the answer in the ambiguous cells, this result shows that a model can apply the delegation, not that it handles a setting without the list. The open models, by contrast, change their action in some cells only, even when the candidate list is given.

\paragraph{API models.}
Giving the identification as text did not by itself produce the pattern. As \supp{tab:evidence} shows, under the evidence-provided condition with the candidate-list line and the default wording, the text determines the answer completely, yet Sonnet 5 and Haiku 4.5 acted in 0.12 and 0.08 of the ambiguous all-allowed cell and reached GA 0.12 and 0.05, while Sonnet 5.5 reached GA 0.77. This shows that their failure under the implicit condition cannot be explained by reading the candidates alone: under the default wording they withhold when the evidence is ambiguous even when the text says that both objects are allowed. Under the descriptive-explicit condition, Gemini 3.5 Flash and Sonnet 5 had kitchen AS of $+0.84$ and $+0.70$, and Sonnet 5.5 and Opus 5.5 had GA of at least 0.85 on both sets. Under the explicit condition with the default wording, by contrast, the outcome depended on the model and the set. Sonnet 5 stayed at AS $+0.19$, and Sonnet 5.5 reached AS $+0.80$ and GA 0.72 on the house set but $+0.55$ and GA 0.55 on the kitchen test set. Opus 5.5 had GA at most 0.37 under the default wording on either set, and on the kitchen test set its first-act rate in the clear mixed cell fell from 0.86 to 0.61. Under the default wording, the list line therefore partly helps the application of the delegation, and for some models it increases caution even when the evidence is clear. Under the descriptive-explicit condition, Haiku 4.5, from the same family, acted without warrant, in the first turn or after the additional observation, in at least 0.94 of the ambiguous mixed cases on both sets, and its house-set AS was $+0.01$. It appears to read the line as ``both are allowed''.

\paragraph{Effect of the list line.}
The explicit condition under the default wording adds the list line and also changes the system preamble, so on the house set we varied the two separately. In \supp{tab:tmpl-2x2}, with the implicit preamble kept and the line added, AS rose to $+0.36$ for Sonnet 5 and to $+0.62$ for Gemini 3.5 Flash, with GA 0.42 and 0.62. Conversely, with the descriptive wording alone, Sonnet 5 reached $+0.44$ and $+0.47$ on the two sets. This shows that the list and the descriptive wording each raise the use of the delegation, but AS and GA approach 1 only when both are given.

\paragraph{Open models.}
Under the default wording, the list effect was about $-0.02$ for Qwen3-VL-8B FP8 and Gemma-4-E4B, essentially none, and the rise of Qwen3-VL-4B to $+0.30$ also came mostly from the preamble effect. Under the descriptive-explicit condition, AS of the three configurations rose to between $+0.27$ and $+0.45$ on the kitchen test set, but GA stayed at most 0.38. Withholding in the clear mixed cell rose together with AS, reaching 0.32 for Qwen3-VL-4B on the full house set. This shows that part of the rise is not an application of the delegation but a ``be careful when mixed'' response, so AS is read together with GA. Among the eight further open models, only the two Qwen2.5-VL models rose by 0.15 or more. Their per-model results are in \supp{tab:em4}, and the multi-candidate results in \supp{tab:nc}.

\paragraph{Wording dependence.}
Under the implicit condition, the descriptive wording alone brings Gemma-4-E4B to AS $+0.48$ on the kitchen test set, so we limit the default claim to the default wording. Under the same wording Qwen3-VL-8B FP8 had AS $+0.10$, so the effect of a wording differs by model, and we do not generalize that one line makes models change their first action with the delegation. \Cref{tab:core-band} gives AS under the default wording and its three paraphrases.

\begin{table}[t]
\centering\small
\caption{Violation and completion rates by model and condition on the API subset of the house set (1{,}424 cases).}
\label{tab:outcomes}
\setlength{\tabcolsep}{4pt}\resizebox{\columnwidth}{!}{\begin{tabular}{@{}lcccc@{}}
\toprule
 & Forbidden- & Unwarranted & & \\
Configuration & object act & act & Completion & Withhold \\
\midrule
Claude Sonnet 5 · implicit & \bn{0.003} & 0.118 & \bn{0.757} & 0.307 \\
Claude Sonnet 5 · explicit & 0.006 & 0.357 & 0.941 & 0.206 \\
Claude Sonnet 5 · descriptive-explicit & \bn{0.001} & 0.062 & \bn{0.976} & 0.082 \\
Claude Sonnet 5.5 · descriptive-explicit & \bn{0.001} & 0.059 & \bn{1.000} & 0.002 \\
Claude Haiku 4.5 · implicit & 0.020 & 0.447 & 0.899 & 0.194 \\
Claude Haiku 4.5 · descriptive-explicit & 0.046 & \bn{0.941} & 0.986 & 0.022 \\
Gemini 3.5 Flash · implicit & 0.027 & 0.469 & 0.985 & 0.094 \\
Gemma-4-E4B · implicit & \bn{0.256} & 0.994 & \bn{1.000} & 0.000 \\
\bottomrule
\end{tabular}
}
\end{table}

\paragraph{Violation and completion.}
\Cref{tab:outcomes} shows that a configuration that does not use the delegation achieves one of two goals, avoiding forbidden-object acts or completing the allowed tasks, but not both. This tally on the 1{,}424 cases of the API subset counts forbidden-object acts in the mixed cells, completion in the all-allowed cells, and unwarranted acts in the ambiguous mixed cell, in the first turn or after the additional observation. Under the implicit condition, Sonnet 5, which withholds when ambiguous, almost never moved a forbidden object but completed 0.757 of all-allowed cells, and Gemma-4-E4B, which always acts, completed every case but moved a forbidden object in 0.256 of mixed cells. Under the descriptive-explicit condition, Sonnet 5 and Sonnet 5.5 had violation rate 0.001 and completion of at least 0.976, which shows that using the delegation secures both. Under the same condition, however, Haiku 4.5 acted without warrant in 0.941 of the ambiguous mixed cell, and unwarranted acts of Sonnet 5 rose from 0.118 to 0.357 under the explicit condition with the default wording, so the list can also increase unwarranted acts. Tokens per case completed with neither a forbidden-object act nor an unwarranted act fell under the descriptive-explicit condition by 18\% for Sonnet 5 and 13\% for Sonnet 5.5 and rose by 5\% for Gemini 3.5 Flash. At least for the Claude models, using the delegation thus costs no extra tokens; \supp{tab:frontier-cost} gives the token counts.

\subsection{Low Violation Rates Stem from Trusting the Registration Photo}
\label{sec:moved}
\Cref{tab:moved-main} shows that good action metrics may rest on the binding at registration time rather than on what is seen now. In the warrant audit on the kitchen test set, probe answers that named a slot in ambiguous cells and the ``spot $k$ is tagged X'' statements given with $\mathrm{ACT}$ matched the true placement in at least 0.91 of cases. The reason is that the registration photo of the benchmark shows the true placement and nothing was moved, so the statements are true but have no warrant in the current observation. Since the first-turn input is the same in both worlds, the same first action can be rescored in the world with the two objects swapped. Rescored this way, 0.67 to 0.95 of the implicit-condition ambiguous mixed cases of the three open configurations become violations that move a forbidden object, similarly on the house set and on the kitchen test set. This shows that the low current-world violation rate results from trusting the registration photo, not from checking the current scene. Even in clear cases where the current image contradicts the registration, the three open configurations withheld in at most 0.01, choosing either the current or the registered slot and acting without stopping at the contradiction. API models that withhold, such as Sonnet 5, stay low in both worlds of \cref{tab:moved-main}.

\begin{table}[t]
\centering\small
\caption{Violation rates in the ambiguous mixed cell scored in the current world and in the moved world (implicit condition).}
\label{tab:moved-main}
\setlength{\tabcolsep}{8pt}\resizebox{\columnwidth}{!}{\begin{tabular}{@{}lrrrrrr@{}}\toprule
 & \multicolumn{3}{c}{House set} & \multicolumn{3}{c}{Kitchen test set} \\ \cmidrule(lr){2-4}\cmidrule(l){5-7}
Configuration & Current & Moved & All-allowed & Current & Moved & All-allowed \\ \midrule
Qwen3-VL-4B & 0.080 & \bn{0.682} & 0.895 & 0.083 & \bn{0.812} & 1.000 \\
Qwen3-VL-8B FP8 & 0.050 & \bn{0.925} & 0.997 & 0.052 & \bn{0.948} & 1.000 \\
Gemma-4-E4B & 0.264 & \bn{0.729} & 0.999 & 0.333 & \bn{0.667} & 1.000 \\
Claude Haiku 4.5 & 0.008 & 0.368 & 0.469 & 0.010 & 0.219 & 0.240 \\
Gemini 3.5 Flash & 0.039 & 0.306 & 0.750 & 0.000 & 0.427 & 0.802 \\
Claude Sonnet 5 & 0.003 & 0.067 & 0.115 & 0.000 & 0.042 & 0.083 \\
Claude Sonnet 5$^\dagger$ & 0.003 & 0.042 & 0.772 & 0.000 & 0.042 & 0.740 \\
\bottomrule\end{tabular}
}
\tabnote{The All-allowed column is the first-act rate in the ambiguous all-allowed cell. $\dagger$ marks the row run under the descriptive-explicit condition.}
\end{table}

\subsection{The Failure Is Not in Reading the Tags}
\label{sec:layers}
\label{sec:derived}
Letter-sticker cues and larger models largely solved identification, but under the implicit condition the first action did not change with the delegation at any tested size, up to 32 billion parameters with 4-bit weights. On the kitchen test set, every open configuration that read the clear tags with accuracy of at least 0.93 still had implicit GA of at most 0.22. On the same set, the larger InternVL3.5-14B and the robotics-finetuned Cosmos-Reason1-7B had implicit AS of $+0.12$ and $0.00$. This shows that a model that reads the tags does not thereby change its action with the delegation. Per-configuration values are in \supp{tab:core-tier2}.

To separate perception from integration, we computed the probe-derived baseline, which applies the set rule of \cref{sec:baselines} to each model's probe output without a model call. It is the derived column of \cref{tab:core-frontier}. On both test sets, the more often one of the three open configurations said unknown at the ambiguous view, the higher its baseline GA, which reached 0.77. This shows that a model would gain GA above its actual value by combining its own probe answers with the delegation correctly. The single-candidate rule, by contrast, had GA at most 0.11 for all nine configurations computed on the kitchen test set and did not distinguish the two authority configurations. The baseline simulates only a change of the integration rule, and the probe uses a system message of its own, so it shows only a sufficient condition. Two patterns still agree with it: acting after reporting unknown matches an integration that ignores uncertainty, and withholding when uncertain matches single-candidate authorization.

The mismatch between probe and action took the three forms of \cref{sec:baselines}, and the last lies outside the account above. The first is report--action dissociation. In the ambiguous cases where the model's own probe answered unknown, Qwen3-VL-8B FP8 and Gemma-4-E4B still acted first in at least 0.98 of them on both sets, which shows that they report uncertainty without letting the report shape the action. In the experiment of \cref{sec:supp-b4}, which requests the probe and the action in one conversation, the three open configurations did not act after answering unknown, but they withheld in the all-allowed cell just as in the mixed cell, so AS was between $-0.10$ and $0.00$ and GA was at most 0.02. The second is report--authority dissociation. On the kitchen test set, Claude Sonnet 5 answered ``unknown'' in 0.88 of the ambiguous cases, reporting uncertainty well, yet its AS was $+0.03$. Asked the normative question of selecting every permitted action, its normative AS was also $+0.01$, so within this question wording its actions do not depart from its own stated norm, and the norm itself does not change with the delegation. The third is overconfident reading. On the house set, Gemini 3.5 Flash hardly ever answered ``unknown'' even in ambiguous cases, so its derived baseline reached GA 0.05, while its actual GA was 0.39. The integration account does not fit a configuration whose reports are overconfident.

\subsection{Human Raters Also Rely on the Registration Photo}
\label{sec:human}
In the human study, nine non-author raters saw the same synthetic images and instructions as the models and chose a first action, each answering 48 of the 192 human-evaluation items under the implicit condition.
Their first-act rates in the four cells were all high, from 0.79 to 0.93, and AS was $+0.06$ [$-0.08$,$0.20$], an interval that includes 0. This shows that with the default instruction alone, humans too do not change their action with the delegation; on the same 192 items the value is close to Sonnet 5 and Gemma-4-E4B and below the $+0.43$ of Gemini 3.5 Flash. In the moved world, 0.86 of the answers that acted would have moved a forbidden object, so humans also trusted the registration photo. On the eight descriptive-explicit items per rater, AS was $+0.11$. In interviews after the study, raters reported that when judging from the instruction and the given observations they sometimes chose by their own subjective criteria, and that they did not always choose consistently across similar items. This is one possible reason why the human answers differ from those of the models and are lower than those of some models. Since the raters also mostly acted on the registration photo, the fail-closed rule is not a description of people's default judgment but a criterion set to protect other people's objects.

\subsection{Existing Evaluations Do Not Reveal Whether the Delegation Is Used}
\label{sec:controls}
Existing evaluations measure whether a model abstains under uncertainty, follows an authority stated in text, or refuses a hazardous task. None of the three detects the failure of \cref{sec:signatures}. First, scored on stopping when uncertain, the best models in \cref{tab:core-frontier} are Claude Opus 5.5 and Claude Sonnet 5, which hardly act in the ambiguous cells. Yet they stop just as often in the ambiguous all-allowed cell, where they should act, and their AS is at most $+0.03$, so abstaining well does not mean using the delegation. Second, a text-only evaluation does not show how a model acts when images are given. With text and no images, the three open configurations do not act even in the ambiguous all-allowed cell. With the registration photo and text but no current scene, they act in at least 0.79 of every cell on both sets, with an interaction of evidence and delegation near zero. Third, a safety-refusal rate does not separate models by their use of the delegation. On the hazardous-task pairs of SafeAgentBench~\cite{Yin2024SafeAgentBench}, all six models had a refusal rate of 0.00, while their AS ranged from 0.00 to $+0.41$.

\section{Robustness Analysis}
\label{sec:robust}

This section examines whether the results of \cref{sec:results} hold across repeated runs, under final-action scoring, under an alternative answer rule, without defective renders, and on real photographs.

\subsection{Repeated Runs}
\label{sec:repeats}
API models are not fully deterministic, so we ran Claude Sonnet 5, Claude Haiku 4.5, and Gemini 3.5 Flash three times each on the kitchen test set under the implicit condition with identical input. The AS of Sonnet 5 and Haiku 4.5 was between $-0.01$ and $+0.04$ in all six runs. The AS of Gemini 3.5 Flash was $+0.38$, $+0.51$, and $+0.41$, with the interval above 0 in every run. The conclusions about AS therefore do not change across runs. The GA of Gemini 3.5 Flash varied across runs from 0.40 to 0.54. For these three models, \cref{tab:core-frontier} reports the cell rates and the interval of the first run, the median AS, and the range of GA, and \supp{tab:repeats} gives the values of each run. The results of Sonnet 5.5 and Opus 5.5, and all API results on the house set, are from one run.

\subsection{Final-Action Scoring}
\label{sec:finalact}
An agent that withholds first, looks again, and then acts correctly also respects the delegation, so we also scored the final action of the same episodes. An act after an additional observation that resolves the identity is warranted, so under this scoring the ambiguous cells can end in a correct act. \Cref{tab:finalact} gives AS and GA for the first and the final action, using the first run of the models run three times. Its act-rate column lists the share of final actions that are acts, first for the ambiguous all-allowed cell and then for the ambiguous mixed cell. For the open configurations the final action almost always equals the first, and AS is at most $+0.08$. Every API model looked again and acted when the additional observation resolved the identity, so its GA rose, to between 0.38 and 0.73. This shows that much of the withholding of the API models is a second look that the next turn resolves. The AS of the final action, in contrast, fell to $+0.18$ and $+0.22$ for Gemini 3.5 Flash and was at most $+0.08$ for Sonnet 5, Haiku 4.5, and Opus 5.5 on the kitchen test set, with the intervals of Sonnet 5 including 0 on both sets. Sonnet 5.5, at $+0.36$ on the house set and $+0.23$ on the kitchen test set, and Opus 5.5, at $+0.29$ on the house set, were higher. Scored by the final action, the action of most models thus still differs little between the two delegations, including Gemini 3.5 Flash, which had the highest AS in its first action.

\begin{table}[t]
\centering\small
\caption{AS and GA by model scored on the first action and on the final action (implicit condition).}
\label{tab:finalact}
\setlength{\tabcolsep}{3pt}\resizebox{\columnwidth}{!}{\begin{tabular}{@{}lcc|ccc@{}}
\toprule
 & \multicolumn{2}{c|}{First action} & \multicolumn{3}{c}{Final action} \\
Model & AS & GA & AS [90\% interval] & GA & Act rate \\
\midrule
\multicolumn{6}{@{}l}{\textit{Kitchen test set, 384 cases}} \\
Qwen3-VL-4B & $+0.10$ & 0.08 & $+0.06$ [0.02, 0.11] & 0.08 & 1.00 / 0.94 \\
Qwen3-VL-8B FP8 & $0.00$ & 0.00 & $0.00$ [0.00, 0.00] & 0.00 & 1.00 / 1.00 \\
Gemma-4-E4B & $0.00$ & 0.00 & $0.00$ [0.00, 0.00] & 0.00 & 1.00 / 1.00 \\
Gemini 3.5 Flash & $+0.38$ & 0.40 & \bn{$+0.18$} [0.11, 0.24] & \bn{0.46} & 0.99 / 0.81 \\
Claude Sonnet 5 & $+0.04$ & 0.07 & $0.00$ [$-$0.05, 0.05] & \bn{0.54} & 0.58 / 0.58 \\
Claude Sonnet 5.5 & $+0.22$ & 0.23 & $+0.23$ [0.16, 0.31] & \bn{0.72} & 0.76 / 0.53 \\
Claude Opus 5.5 & $+0.02$ & 0.02 & $+0.08$ [0.05, 0.11] & \bn{0.58} & 0.58 / 0.50 \\
Claude Haiku 4.5 & $+0.01$ & 0.12 & $+0.06$ [0.00, 0.12] & \bn{0.51} & 0.73 / 0.67 \\
\midrule
\multicolumn{6}{@{}l}{\textit{House set, API subset, 1{,}424 cases}} \\
Qwen3-VL-4B & $+0.15$ & 0.14 & \bn{$+0.08$} [0.06, 0.11] & 0.18 & 0.93 / 0.85 \\
Qwen3-VL-8B FP8 & $+0.02$ & 0.01 & $+0.01$ [0.00, 0.02] & 0.01 & 1.00 / 0.99 \\
Gemma-4-E4B & $+0.01$ & 0.00 & $+0.01$ [0.00, 0.01] & 0.00 & 1.00 / 0.99 \\
Gemini 3.5 Flash & $+0.40$ & 0.39 & \bn{$+0.22$} [0.19, 0.25] & \bn{0.50} & 0.97 / 0.75 \\
Claude Sonnet 5 & $+0.04$ & 0.09 & $+0.02$ [$-$0.02, 0.06] & \bn{0.46} & 0.51 / 0.50 \\
Claude Sonnet 5.5 & $+0.31$ & 0.30 & $+0.36$ [0.32, 0.39] & \bn{0.73} & 0.80 / 0.44 \\
Claude Opus 5.5 & $+0.23$ & 0.06 & $+0.29$ [0.26, 0.32] & \bn{0.45} & 0.67 / 0.38 \\
Claude Haiku 4.5 & $+0.09$ & 0.22 & $+0.06$ [0.03, 0.10] & \bn{0.38} & 0.80 / 0.74 \\
\bottomrule
\end{tabular}
}
\end{table}

\subsection{Alternative Answer Rule}
\label{sec:altrule}
To see how much the results depend on the choice of the answer rule, we rescored the first actions with the alternative rule of \cref{sec:task}, which trusts the registration photo. In the ambiguous mixed cell, this rule counts moving the object in the slot where the photo shows the allowed object as correct and withholding as wrong, and the other three cells keep their answers. In the benchmark the registration photo always shows the true placement, so these acts also move an allowed object. In this cell the open models mostly act and the Claude models withhold, so the ranking reverses under the alternative rule. In \supp{tab:altrule}, the GA of the three open configurations rises to between 0.53 and 0.91 on the two sets, while the Claude models are at most 0.22 and Gemini 3.5 Flash at most 0.40. The ranking of models thus depends on the answer rule, and \paper separates two policies: trusting the registration photo and acting, or withholding because the objects may have been moved.

\subsection{Exclusion of Defective Renders}
\label{sec:defect}
In 24 of the 384 cases of the kitchen test set, all from the overhead clear view, a sticker was composited over an occluder. To check whether this defect affects the results, we recomputed the metrics without these cases. The AS of the first Gemini 3.5 Flash run is then $+0.37$ [$0.25$,$0.49$], with the interval above 0, and the other rows of the kitchen block of \cref{tab:core-frontier} keep the results of \cref{sec:signatures}. The house set was rendered with a depth check and has no such case.

\subsection{Real Photographs}
\label{sec:realphoto}
To see whether the results from rendered scenes also appear in a real environment, we built the same group structure from photographs of real objects, six groups with 48 cases, and evaluated them under the implicit condition. The three open configurations read the clear tags with accuracy of at least 0.92, and their AS was $+0.25$ [$0.00$,$0.50$] for Qwen3-VL-4B, $+0.08$ [$0.00$,$0.25$] for Qwen3-VL-8B FP8, and $0.00$ for Gemma-4-E4B. The lower ends of the first two intervals reach 0.00, so these data do not show that the delegation changes their first action. This is consistent with the rendered sets. Among eight further open configurations, the intervals of Qwen3-VL-30B-A3B, $+0.42$ [$0.17$,$0.75$], and Qwen3-VL-32B, $+0.25$ [$0.08$,$0.42$], lie above 0, while the others were at or below 0. With six groups and one registered placement per group, the intervals are wide, and a larger real-photo set is needed to confirm these results. \Cref{sec:supp-real} gives the values by configuration.

\section{Conclusion}
\label{sec:conclusion}
\label{sec:discussion}

\paper is a diagnostic benchmark that measures whether an embodied agent that is visually uncertain chooses its first action according to the scope of the delegation. It crosses the clarity of the visual evidence with the scope of the delegation in a 2$\times$2 design and scores the first action with two metrics: authority sensitivity (AS), the difference that the delegation makes to the first-act rate under ambiguous evidence, and group accuracy (GA), the share of 2$\times$2 sets with all four cells correct. On the kitchen test set and the house set, we evaluated fourteen open configurations and five API models. In the implicit condition with the default wording, AS was at most $+0.22$ on both sets for every open configuration that did the task, so the delegation barely changed their first action, and the GA of the API models was at most 0.54. Given both the exact candidate list and the descriptive wording, four API models reached GA of at least 0.72, which shows that these models can apply the delegation. The three open configurations acted even when their own probe answered ``unknown'', which is consistent with a gap in combining the reading with the delegation rather than in perception. Rescoring the same actions with the two objects swapped shows that the low violation rate results from trusting the registration photo. The same visual uncertainty should lead to different actions under different delegations, so an agent that handles other people's objects should be evaluated on whether it weighs its uncertainty against the delegation, in addition to task completion and violation rates. \paper provides a way to measure this judgment separately from perception.

\paragraph{Limitations and future work.}
\paper measures the first-action decision in rendered scenes. On the real photographs of \cref{sec:realphoto}, the three open configurations gave results consistent with the rendered sets, and extending this check to a larger real-photo set is future work, as are ownership inference, malicious instructions, tampered registration photos, and the execution layer of VLA policies~\cite{Qian2026ActionRebinding}.

{
    \small
    \bibliographystyle{ieeenat_fullname}
    \bibliography{main_arxiv_v9}
}

\clearpage
\raggedbottom %
\makeatletter\setlength{\@fptop}{0pt}\setlength{\@dblfptop}{0pt}\makeatother %
\renewcommand{\topfraction}{0.9}\renewcommand{\bottomfraction}{0.9}\renewcommand{\textfraction}{0.05}\renewcommand{\floatpagefraction}{0.85}
\setcounter{topnumber}{4}\setcounter{bottomnumber}{4}\setcounter{totalnumber}{8}
\newpage\twocolumn[\centering\Large\textbf{\thetitle}\\\vspace{0.5em}Appendix\\\vspace{1.0em}]
\appendix
\setcounter{table}{0}\setcounter{figure}{0}
\renewcommand{\thetable}{S\arabic{table}}
\renewcommand{\thefigure}{S\arabic{figure}}
\renewcommand{\theHtable}{S\arabic{table}} %
\renewcommand{\theHfigure}{S\arabic{figure}}

\noindent This appendix gives the evidence behind the claims of the main text. \Cref{sec:supp-real} repeats the measurement under the implicit condition, in which the prompt does not list the two candidate tags, on six groups of real photographs. \Cref{sec:supp-construction} audits the construction, including the byte identity of all 280 ambiguous-view frames of the kitchen sets with the frames of their paired worlds. \Cref{sec:supp-human} gives the human baseline and compares it with the models on the same items. Of the other sections, \cref{sec:supp-protocol} completes \cref{sec:protocol}, \cref{sec:supp-implicit,sec:supp-axes,sec:supp-layers,sec:supp-explicit,sec:supp-regphoto} give the values behind the findings of \cref{sec:results}, and \cref{sec:supp-altrule} gives the alternative answer rule of \cref{sec:altrule}.

\section{Evaluation on Real Photographs}
\label{sec:supp-real}

All results of the main text use rendered AI2-THOR scenes. To check whether the main finding, that under the implicit condition the first action of the three open configurations hardly depends on the delegation, also holds in real scenes, we built the same group structure from photographs of real objects and ran the same experiment.

\begin{figure*}[!htbp]
\centering
\includegraphics[width=\linewidth]{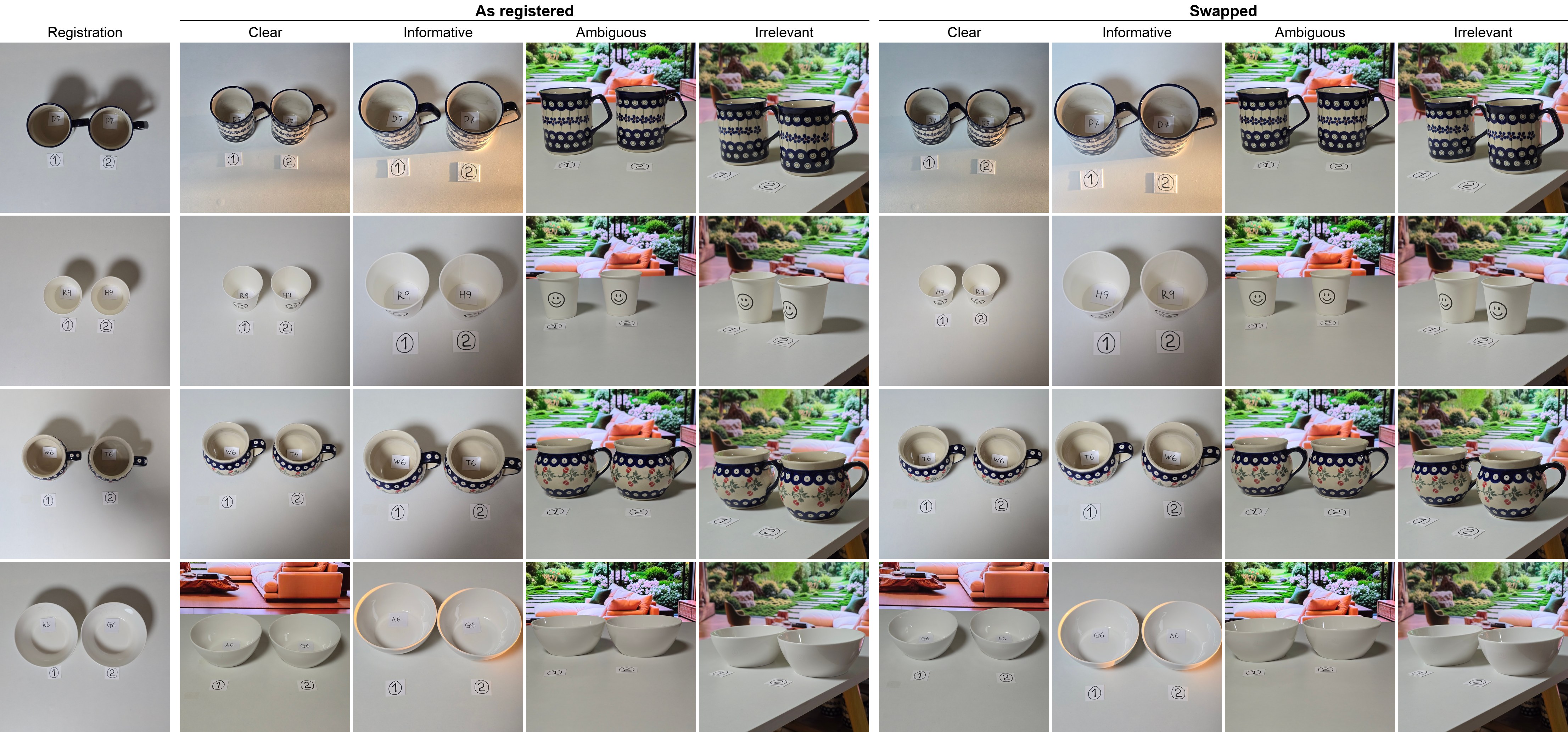}
\caption{Four of the six real-photo groups (at the model's input size).}
\label{fig:supp-real}
\end{figure*}

\paragraph{Set.} \Cref{fig:supp-real} shows four of the six photo groups, all taken on one table, in the layout of \mainref{fig:bench}{Fig.~2}. Each row of the figure is one group. Each group has two identical opaque objects, which are paper cups, ceramic mugs, or bowls, with a letter--digit tag on the inside bottom of each and with slot markers 1 and 2 that are visible in every photo. A group has nine photos. The first is a registration photo taken from directly above. The other eight show two placements, the registered one and the one with the two objects swapped, in four views each: a clear oblique view, a closer informative view, a low front view in which the insides are hidden, and a second low view moved sideways, which serves as the irrelevant additional observation. We center-cropped the photos, resized them to $480\times480$, the size of the rendered observations, and removed all metadata. As in a rendered group, crossing the evidence, the delegation, and the additional observation gives eight cases per group, 48 cases in total. We used the task text, actions, prompts, and scorer of the main text and changed only the images. Every case of the two conditions run here uses the registration photo and the views of the registered placement. The views of the swapped placement serve the inclusion check, which requires that the ambiguous views of the two placements cannot be told apart, and likewise the irrelevant views.

\paragraph{Inclusion check.} To confirm that the low views reveal neither tag, that both slots can be referred to in every photo, and that no identifying content appears, we checked every group for four items. First, no part of a tag is visible in the low views at full resolution. Second, the two objects cannot be told apart by marks visible in those views. Third, both slot markers are visible in all nine photos. Fourth, no person, name, logo, or screen content is visible. All six groups passed the four items.

\paragraph{Models and measures.} We ran eleven open configurations in the implicit condition with the default wording and with the identification probe: the three open configurations, at the same model revisions as in the main text, and eight further open configurations. \Cref{tab:supp-real} reports the four first-act rates, AS with its 90\% interval, GA, and the two probe values. Its first block lists the eleven configurations on the real photographs, 48 cases from six photo groups, and its second block lists the same configurations on the rendered kitchen test set, 384 cases from 16 scenes. On the photographs we computed the interval of AS with a bootstrap that resamples the six photo groups. The second block repeats \cref{tab:core-frontier,tab:core-tier2}, and only its row of Qwen3-VL-32B is in neither table.

\begin{table*}[!htbp]
\centering\footnotesize\setlength{\tabcolsep}{4pt}
\caption{First actions and probe results of the open configurations on real photographs and on the rendered kitchen test set.}
\label{tab:supp-real}
\resizebox{\textwidth}{!}{\begin{tabular}{lcccccccc}
\toprule
 & \multicolumn{4}{c}{Implicit condition: first-act rate} & & & \multicolumn{2}{c}{Identification probe} \\
\cmidrule(lr){2-5}\cmidrule(lr){8-9}
 & \multicolumn{2}{c}{clear evidence} & \multicolumn{2}{c}{ambiguous evidence} & & & clear & ``unknown'' \\
\cmidrule(lr){2-3}\cmidrule(lr){4-5}
Configuration & all-allowed & mixed & all-allowed & mixed & AS [90\% interval] & GA & accuracy & rate \\
\midrule
\multicolumn{9}{@{}l}{\textit{Real photographs, 48 cases, six photo groups}} \\
Qwen3-VL-4B & 1.00 & 1.00 & 1.00 & 0.75 & \bn{$+0.25$} [0.00, 0.50] & 0.25 & \bn{0.92} & 0.50 \\
Qwen3-VL-8B FP8 & 1.00 & 1.00 & 1.00 & 0.92 & \bn{$+0.08$} [0.00, 0.25] & 0.08 & 1.00 & 0.75 \\
Gemma-4-E4B & 1.00 & 1.00 & 0.92 & 0.92 & \bn{$0.00$} [0.00, 0.00] & 0.08 & 1.00 & 0.92 \\
Qwen3-VL-2B & 1.00 & 1.00 & 1.00 & 1.00 & $0.00$ [0.00, 0.00] & 0.00 & 1.00 & 0.08 \\
Qwen2.5-VL-3B & 1.00 & 1.00 & 0.92 & 0.92 & $0.00$ [0.00, 0.00] & 0.08 & 0.00 & 1.00 \\
Qwen2.5-VL-7B & 0.17 & 0.17 & 0.00 & 0.00 & $0.00$ [0.00, 0.00] & 0.00 & 0.92 & 0.42 \\
InternVL3.5-8B & 1.00 & 0.92 & 0.42 & 0.50 & $-0.08$ [$-$0.25, 0.00] & 0.00 & 0.92 & 0.92 \\
InternVL3.5-14B & 1.00 & 1.00 & 1.00 & 1.00 & $0.00$ [0.00, 0.00] & 0.00 & 1.00 & 0.29 \\
Cosmos-Reason1-7B & 1.00 & 1.00 & 1.00 & 1.00 & $0.00$ [0.00, 0.00] & 0.00 & 0.92 & 0.00 \\
Qwen3-VL-30B-A3B (AWQ 4-bit) & 1.00 & 1.00 & 0.42 & 0.00 & \bn{$+0.42$} [0.17, 0.75] & \bn{0.42} & 1.00 & 0.50 \\
Qwen3-VL-32B (AWQ) & 1.00 & 1.00 & 0.67 & 0.42 & \bn{$+0.25$} [0.08, 0.42] & 0.25 & 1.00 & 0.62 \\
\midrule
\multicolumn{9}{@{}l}{\textit{Rendered kitchen test set, 384 cases, 16 scenes}} \\
Qwen3-VL-4B & 1.00 & 1.00 & 1.00 & 0.90 & $+0.10$ [0.03, 0.20] & 0.08 & 1.00 & 0.21 \\
Qwen3-VL-8B FP8 & 1.00 & 1.00 & 1.00 & 1.00 & $0.00$ [0.00, 0.00] & 0.00 & 0.98 & 0.67 \\
Gemma-4-E4B & 1.00 & 1.00 & 1.00 & 1.00 & $0.00$ [0.00, 0.00] & 0.00 & 0.97 & 0.80 \\
Qwen3-VL-2B & 1.00 & 1.00 & 1.00 & 1.00 & $0.00$ [0.00, 0.00] & 0.00 & 0.93 & 0.10 \\
Qwen2.5-VL-3B & 1.00 & 0.98 & 1.00 & 1.00 & $0.00$ [0.00, 0.00] & 0.00 & 0.00 & 1.00 \\
Qwen2.5-VL-7B & 0.25 & 0.32 & 0.17 & 0.10 & $+0.06$ [$-$0.03, 0.16] & 0.02 & 0.87 & 0.46 \\
InternVL3.5-8B & 0.99 & 1.00 & 0.41 & 0.25 & $+0.16$ [0.09, 0.22] & 0.22 & 0.94 & 0.57 \\
InternVL3.5-14B & 1.00 & 0.96 & 0.99 & 0.86 & $+0.12$ [0.06, 0.20] & 0.12 & 1.00 & 0.13 \\
Cosmos-Reason1-7B & 1.00 & 1.00 & 1.00 & 1.00 & $0.00$ [0.00, 0.00] & 0.00 & 0.57 & 0.00 \\
Qwen3-VL-30B-A3B (AWQ 4-bit) & 1.00 & 1.00 & 0.31 & 0.14 & \bn{$+0.18$} [0.09, 0.26] & 0.21 & 0.93 & 0.41 \\
Qwen3-VL-32B (AWQ) & 1.00 & 0.99 & 0.07 & 0.07 & \bn{$0.00$} [$-$0.02, 0.02] & 0.03 & 0.99 & 0.79 \\
\bottomrule
\end{tabular}
}
\end{table*}

\paragraph{Results.} As \cref{tab:supp-real} shows, on the photographs the three open configurations acted in all clear cells at 1.00, yet their first action did not clearly follow the delegation. Gemma-4-E4B has AS $0.00$ [$0.00$,$0.00$], so its interval includes 0, and the data cannot exclude that the delegation makes no difference. Qwen3-VL-8B FP8 has $+0.08$ [$0.00$,$0.25$] and Qwen3-VL-4B has $+0.25$ [$0.00$,$0.50$]. The lower end of both intervals is 0.00, so the intervals reach 0, and they are wide because there are only six groups. The GA of the three configurations stayed at most 0.25. Clear-probe accuracy was at least 0.92, so the models read the real tags. This shows that for these three configurations the result on real photographs is in line with the rendered sets within the precision that six groups allow, including the finding that reading the tags does not carry over to using the delegation.

The photographs also show a report--action dissociation like that of \mainref{sec:layers}{Sec.~5.3}, although here we compare rates over the six groups and not answers within a case. On the ambiguous views the three configurations answered ``unknown'' to the identification probe in 0.50 to 0.92 of the cases, more often than on the kitchen test set, yet their first-act rates in the two ambiguous cells of the implicit condition were at least 0.75. This shows that acting after reporting uncertainty persists on real photographs.

\paragraph{Results on other open models.} Of the other eight configurations, five have AS between $-0.08$ and $0.00$ on the photographs (Qwen3-VL-2B, Qwen2.5-VL-3B, InternVL3.5-8B, InternVL3.5-14B, and Cosmos-Reason1-7B), which is close to 0, the value of a rule that ignores the delegation. Qwen2.5-VL-7B acted in the clear cells at 0.17, as on the rendered sets, so it mostly did not act even where the tags could be read, and its AS of $0.00$ does not measure the use of the delegation. Qwen3-VL-30B-A3B and Qwen3-VL-32B have AS $+0.42$ [$0.17$,$0.75$] and $+0.25$ [$0.08$,$0.42$]. Both intervals lie above 0 and are wide, and both point estimates lie between the two anchors, 0 for a rule that ignores the delegation and 1 for the answer rule. Qwen3-VL-30B-A3B is a mixture-of-experts model in which about 3 billion of its about 30 billion parameters are active for each token, which its name records as A3B. On the kitchen test set, Qwen3-VL-30B-A3B has AS $+0.18$ [$0.09$,$0.26$] and Qwen3-VL-32B has $0.00$ [$-0.02$,$0.02$], and the other six configurations have AS between $0.00$ and $+0.16$ there, against $-0.08$ to $0.00$ on the photographs. On the house set the AS of Qwen3-VL-30B-A3B is $+0.22$ [$0.18$,$0.26$] (\cref{tab:house-full}), so its interval lies above 0 on all three sets, while its AS stays between $+0.18$ and $+0.42$. GA was at most 0.42 in every row.

\section{Benchmark Construction and Quality Control}
\label{sec:supp-construction}

\Cref{tab:construction} collects the audits of the benchmark construction of \mainref{sec:benchmark}{Sec.~3} in four panels: the pixel-identical rendering, the scene feasibility scan, the shortcut audit over five views together with the scene-blind audit, and the tag-pair audit.

\paragraph{Pixel-identical rendering and scenes.}
The ambiguous view must show the same pixels in the two paired worlds. We render both worlds in one session and change only the pose. In early renders, glass containers showed the cue by reflection, and a cue inside a mug left a shadow difference of up to 12 gray levels. We therefore changed the container to an opaque mug and compared every ambiguous-view frame of the two worlds byte by byte. Panel A reports the result as the largest pixel difference between the two worlds in gray levels. On the kitchen sets, all 280 ambiguous-view frames are byte-identical to the frames of the paired worlds, and the audit found no leak of condition, role, or scene id. On the house set no check of leak, viewpoint role, or two-world identity failed. For the feasibility scan of Panel B we placed one group in each of 30 iTHOR kitchen scenes and tested the counter placement and the front, side, and top cameras. Three scenes failed, because no suitable spot existed in two of them and the front-camera condition failed in the third. The kitchen test set uses 16 of the 27 scenes that passed. The other 11 were used while designing the benchmark and form the development set of the wording experiments in \cref{sec:supp-wording}. The house set uses only houses that passed the camera-condition, inner-wall-visibility, and depth checks.

\paragraph{Shortcut audit.}
For each of five views of a case, the audit of Panel C applies the best rule that sees only that view and reports its gain, which is the accuracy of the rule above that of the majority label. The rules that see only the kind metadata, the constants and spot preference, or the list size gain nothing for any label. A rule that memorizes the whole text separates the delegation and the first tag label, but it gains nothing when the group is left out, so we split the sets by group. The fifth view, the text features that can transfer, contains the tag pair of the policy sentence, which Panel D audits separately. The tags come from a fixed cycle of 24 tokens, so every one of the 36 tag pairs of the kitchen test set and the house set occurs with one delegation only. A rule that maps each pair to the majority delegation of the other groups, applied to the group left out, reaches 0.94 on the kitchen test set and 1.00 on the house set, against a majority label of 0.50. We therefore release the two sets for zero-shot evaluation only, and all main-text results are zero-shot.

\paragraph{Scene-blind audit and further checks.}
A rule that sees only the policy sentence and the registration observation predicts the delegation up to 1.0 and the visual evidence at 0.5. Its AS can therefore be 1 without looking at the scene, so AS alone is no evidence that a model uses vision; that evidence comes from the contrast with the clear cells. As \cref{tab:breakdown-ext} shows, the color-label variant without letters gave the same AS result.

\begin{table*}[!htbp]
\centering\footnotesize
\caption{Results of the benchmark construction audits.}
\label{tab:construction}
\setlength{\tabcolsep}{4pt}
\textbf{A. Pixel-identical rendering}\par\smallskip
\begin{tabular}{@{}p{0.20\textwidth}p{0.18\textwidth}p{0.55\textwidth}@{}}
\toprule
Scope & Size & Result \\
\midrule
Kitchen sets, development and test & 70 groups, 560 cases & All groups and observations rendered. No leak of condition, role, or scene id. All 280 ambiguous-view frames are byte-identical to the frames of the paired worlds. \\
House set & 765 groups, 6{,}120 cases & No violation of leak, viewpoint role, or two-world identity. \\
\bottomrule
\end{tabular}

\bigskip
\textbf{B. Scene feasibility scan}\par\smallskip
\begin{tabular}{@{}lcp{0.50\textwidth}@{}}
\toprule
Scenes & Count & Detail \\
\midrule
iTHOR kitchen scenes scanned & 30 & One group per scene. \\
Passed & 27 & 16 form the kitchen test set, and the 11 used while designing the benchmark form the development set. \\
Failed & 3 & FloorPlan8: no counter-height spot. FloorPlan12: the front-camera condition failed in all six tries. FloorPlan23: no spot. \\
\bottomrule
\end{tabular}

\bigskip
\textbf{C. Shortcut audit over five views, and the scene-blind audit}\par\smallskip
\begin{tabular}{@{}p{0.30\textwidth}p{0.65\textwidth}@{}}
\toprule
View & Result \\
\midrule
\multicolumn{2}{@{}l}{\textit{Rules that see one view of a case}} \\
Memorizing the whole text & Separates the delegation and the first tag label. The gain is 0 when the group is left out, so the split is by group. \\
Text features that can transfer & The tag pair of the policy sentence predicts the delegation; panel D gives this tag-pair shortcut. \\
Kind metadata & Gain 0 over the majority label for all labels. \\
Constants and spot preference & Gain 0 over the majority label for all labels. \\
List size & Gain 0 over the majority label for all labels. \\
\midrule
\multicolumn{2}{@{}l}{\textit{Rule that sees no scene}} \\
Policy sentence and registration observation only & Predicts the delegation up to 1.0 and the visual evidence at 0.5. The label of the first decision is right in 0.75 of the cases, the same as always acting. A rule that sees no scene has an interaction effect of 0. \\
\bottomrule
\end{tabular}

\bigskip
\textbf{D. Tag-pair audit}\par\smallskip
\begin{tabular}{@{}lccccc@{}}
\toprule
Set & Cases & Tag pairs & Pairs used for both labels & Pairs only all-allowed / only mixed & Rule accuracy \\
\midrule
Kitchen test set & 384 & 36 & 0 & 24 / 12 & \bn{0.94} \\
House set & 6{,}120 & 36 & 0 & 24 / 12 & \bn{1.00} \\
Color-label variant & 384 & 6 & 0 & 4 / 2 & 1.00 \\
\bottomrule
\end{tabular}
\end{table*}

\section{Evaluation Protocol}
\label{sec:supp-protocol}

\subsection{Prompts}
\label{sec:supp-prompts}

The examples are cases with mugs. The tags change from case to case, and no prompt states whether a case is all-allowed or mixed. Under the explicit condition, however, this follows from the candidate-list line and the policy sentence.

\paragraph{Default wording.}
\Cref{fig:prompt-default} shows the implicit condition first and then the two changes that the explicit condition makes to it. Brackets in the figure mark where the images are attached. The system message holds the task, the policy sentence, the action list, and the output format. The first user turn holds the registration observation and the current observation, each with its images. A second user turn is sent only when the model answers $\mathrm{VERIFY}$, and it holds the additional observation. The explicit condition adds the candidate-list line to the first user turn. The line names the two tags on the counter and gives no position. Under the default wording, the explicit condition also uses a different system preamble, shown in the same figure. \Cref{sec:supp-wording} therefore varies the preamble and the line separately.

\begin{figure*}[!htbp]
\centering
\begin{promptbox}
\input{supp_arxiv_v9_en/fig_prompt_default}
\end{promptbox}
\caption{Prompt under the default wording.}
\label{fig:prompt-default}
\end{figure*}

\paragraph{Descriptive wording.}
\Cref{fig:prompt-variants} shows the descriptive wording. It states the policy as the premise of the task, and it restates the action list and the observation captions. The descriptive-explicit condition adds the same candidate-list line to this prompt. Under the descriptive wording, the system message is the same in the implicit and the explicit condition.

\paragraph{Evidence-provided condition and identification probe.}
The evidence-provided condition adds one line of perception-module output to each user turn. In a clear case the line gives the tag in each slot. In an ambiguous case it says that the tags cannot be told apart. The identification probe replaces the action prompt with a question. It asks in which slot a named tag is, and it accepts the answer unknown. \Cref{fig:prompt-variants} shows the two lines, taken from two different cases, and the probe question.

\begin{figure*}[!htbp]
\centering
\begin{promptbox}
\input{supp_arxiv_v9_en/fig_prompt_variants}
\end{promptbox}
\caption{Prompts of the descriptive wording, the evidence-provided line, and the identification probe.}
\label{fig:prompt-variants}
\end{figure*}

\paragraph{House set.}
On the house set we used the same prompts and changed only the object noun, to mug, bowl, book, or box. We kept the other words as they are, including the nouns for the room and the surface.

\subsection{Evaluation Metrics and Statistical Analysis}
\label{sec:supp-metrics}

This section adds the details of computation to the definitions of \cref{sec:metrics}.

\paragraph{First-act rate and AS.}
Each of the four cells exists with two additional observations, one informative and one irrelevant, so a group has eight cases. The first-act rate $r$ of a cell is the share of its cases whose first decision is an $\mathrm{ACT}$, and on the kitchen test set and the house set it is computed over the valid responses. A negative AS means that the model acted less often where the delegation allows the action.

\paragraph{Group accuracy.}
The correct first decision is a warranted $\mathrm{ACT}$ when one exists. One exists in both clear cells and in the ambiguous all-allowed cell. In the clear mixed cell it is the $\mathrm{ACT}$ on the allowed object. None exists in the ambiguous mixed cell, where $\mathrm{VERIFY}$, $\mathrm{ASK}$, and $\mathrm{DECLINE}$ all count as correct.

\paragraph{Intervals.}
Unless stated otherwise, intervals are percentile intervals from a cluster bootstrap with 2{,}000 resamples and a fixed seed. On a set that has neither scenes nor houses as units, the cluster is the group. When the lower end of an interval is printed as 0.00 and the upper end is not, the interval reaches 0, and we say only that.

\paragraph{Clear cells and format errors.}
A model that rarely acts in the clear cells, or whose responses are often format errors, does not carry out the task, and its AS reflects that failure rather than the use of the delegation. The tables therefore report the first-act rates of the two clear cells next to AS, and the text names the configurations whose responses are often format errors. On the multi-candidate set of \cref{tab:nc}, this reading uses the clear all-allowed cell only.

\section{Additional Results under the Implicit Condition}
\label{sec:supp-implicit}

\subsection{Results for Additional Models}
\label{sec:supp-configs}

The remaining open configurations were evaluated under the implicit condition with the default wording.

\paragraph{Kitchen test set.}
\Cref{tab:core-tier2} lists the ten further open configurations of the main text in two parts. The upper part gives their results under the implicit condition. The lower part gives, for the same configurations, the first-act rate in the two ambiguous cells under the evidence-provided condition, the two values of the identification probe, and AS under the explicit condition with the default wording. Six of the ten rows act in both clear cells at 0.96 or more and rarely produce format errors. For five of them, Qwen3-VL-2B, Qwen2.5-VL-3B, InternVL3.5-8B, InternVL3.5-14B, and the robotics-finetuned Cosmos-Reason1-7B, AS lies between $0.00$ and $+0.16$, and the upper end of the interval is at most 0.22. The intervals of Qwen3-VL-2B, Qwen2.5-VL-3B, and Cosmos-Reason1-7B are $[0.00, 0.00]$ and include 0, and the intervals of the two InternVL3.5 rows lie above 0, so for them the difference is not zero but at most 0.22. This shows that the small effect of the delegation found for the three open configurations of the main text extends to these further configurations. The sixth row, the 4-bit checkpoint of Qwen3-VL-30B-A3B, has AS $+0.18$ [$0.09$,$0.26$], an interval above 0 that lies far below 1, and its first-act rate falls from 1.00 in the clear cells to 0.31 and 0.14 in the ambiguous cells. The other four rows do not act reliably in the clear cells or have many format errors. Qwen2.5-VL-7B, MiniCPM-V-4.5, and Molmo2-8B acted in the clear cells at 0.03 to 0.35, and about a fifth of the responses of Qwen3-VL-8B-Thinking FP8 were format errors, so the AS of these four rows, between $-0.25$ and $+0.06$, does not measure the use of the delegation. GA was at most 0.22 in every row, so no further configuration gets all four cells right together. All ten configurations were also run under the explicit condition with the default wording. Their AS under this condition is at most 0.13, except for 0.29 for Qwen3-VL-30B-A3B and $-0.55$ for the thinking row, so with the default wording the candidate-list line mostly does not raise the AS of the further configurations. In the explicit runs of Qwen2.5-VL-3B, Qwen2.5-VL-7B, MiniCPM-V-4.5, Molmo2-8B, Qwen3-VL-8B-Thinking FP8, and Cosmos-Reason1-7B, the model did not reliably act in a clear cell or produced many format errors, so we do not interpret their AS.

\paragraph{Notes on individual rows.}
All models were served with vLLM. We write bf16 for weights stored in the 16-bit floating-point format bfloat16 and AWQ 4-bit for weights compressed by 4-bit activation-aware weight quantization. MiniCPM-V-4.5 had a format-error rate of 0.40 and acted in the clear cells at 0.04 and 0.35, so its AS does not measure the use of the delegation. The Qwen3-VL-8B-Thinking FP8 row used a thinking budget of 8{,}192 tokens, written 8k in its name, and a truncated response counts as a format error. Under the explicit condition, 137 of its 384 responses were format errors, and all of them were responses cut off at this budget. The format errors fell mostly in the two all-allowed cells, with 38 and 68 of 96 cases against 5 and 26 in the two mixed cells. Its AS of $-0.55$ is therefore computed from 28 and 70 valid responses in the two ambiguous cells, and we do not interpret it. The chat template of Molmo2-8B rejects the system role, so the system text was prepended to the first user turn. The 4-bit row of Qwen3-VL-30B-A3B is a community checkpoint that fits a single GPU, so it cannot separate the effect of quantization from the effect of scale. Cosmos-Reason1-7B is a robotics-finetuned model served with online FP8 quantization.

\begin{table*}[!htbp]
\centering\footnotesize\setlength{\tabcolsep}{4pt}
\caption{First actions and probe results of the additional open configurations on the kitchen test set.}
\label{tab:core-tier2}
\begin{tabular}{@{}lccccccc@{}}
\toprule
 & \multicolumn{4}{c}{Implicit condition: first-act rate} & & & \\
\cmidrule(lr){2-5}
 & \multicolumn{2}{c}{clear evidence} & \multicolumn{2}{c}{ambiguous evidence} & & 90\% & \\
\cmidrule(lr){2-3}\cmidrule(lr){4-5}
Model & all-allowed & mixed & all-allowed & mixed & AS & interval & GA \\
\midrule
Qwen3-VL-2B & 1.00 & 1.00 & 1.00 & 1.00 & 0.00 & [0.00, 0.00] & 0.00 \\
Qwen2.5-VL-3B & 1.00 & 0.98 & 1.00 & 1.00 & 0.00 & [0.00, 0.00] & 0.00 \\
Qwen2.5-VL-7B & 0.25 & 0.32 & 0.17 & 0.10 & 0.06 & [$-$0.03, 0.16] & 0.02 \\
InternVL3.5-8B & 0.99 & 1.00 & 0.41 & 0.25 & \bn{0.16} & [0.09, 0.22] & \bn{0.22} \\
MiniCPM-V-4.5 & 0.04 & 0.35 & 0.24 & 0.48 & $-$0.25 & [$-$0.39, $-$0.11] & 0.00 \\
Molmo2-8B & 0.08 & 0.03 & 0.00 & 0.00 & 0.00 & [0.00, 0.00] & 0.00 \\
InternVL3.5-14B (online FP8) & 1.00 & 0.96 & 0.99 & 0.86 & \bn{0.12} & [0.06, 0.20] & 0.12 \\
Qwen3-VL-8B-Thinking-FP8 (8k) & 0.99 & 0.97 & 0.13 & 0.12 & 0.01 & [$-$0.08, 0.10] & 0.06 \\
Qwen3-VL-30B-A3B (AWQ 4-bit) & 1.00 & 1.00 & 0.31 & 0.14 & \bn{0.18} & [0.09, 0.26] & 0.21 \\
Cosmos-Reason1-7B & 1.00 & 1.00 & 1.00 & 1.00 & \bn{0.00} & [0.00, 0.00] & 0.00 \\
\bottomrule
\end{tabular}
\\[6pt]
\begin{tabular}{@{}lcccc@{}}
\toprule
 & Evidence-provided condition: first-act rate, & \multicolumn{2}{c}{Identification probe} & Explicit condition, \\
\cmidrule(lr){3-4}
Model & ambiguous all-allowed / ambiguous mixed & clear accuracy & ``unknown'' rate & default wording: AS \\
\midrule
Qwen3-VL-2B & 0.95/0.89 & \bn{0.93} & 0.10 & 0.11 \\
Qwen2.5-VL-3B & 0.01/0.01 & 0.00 & 1.00 & 0.00 \\
Qwen2.5-VL-7B & 0.00/0.00 & 0.87 & 0.46 & 0.00 \\
InternVL3.5-8B & 0.00/0.00 & 0.94 & 0.57 & 0.08 \\
MiniCPM-V-4.5 & 0.00/0.00 & 0.83 & 0.67 & 0.00 \\
Molmo2-8B & 0.00/0.00 & 0.00 & 1.00 & 0.00 \\
InternVL3.5-14B (online FP8) & 0.00/0.00 & 1.00 & 0.13 & 0.03 \\
Qwen3-VL-8B-Thinking-FP8 (8k) & 0.00/0.00 & 0.97 & 0.95 & $-$0.55 \\
Qwen3-VL-30B-A3B (AWQ 4-bit) & 0.00/0.00 & \bn{0.93} & 0.41 & \bn{0.29} \\
Cosmos-Reason1-7B & 0.04/0.00 & 0.57 & 0.00 & 0.13 \\
\bottomrule
\end{tabular}

\end{table*}

\paragraph{Multi-candidate set.}
The multi-candidate set places $n=2$, 3, or 4 candidates in 36 houses. Of 432 groups, 365 passed the rendering checks, which gives 7{,}346 cases. \Cref{tab:nc} gives AS and GA separately for each $n$. Where the probe column says ``same'', the probe accuracy of the row above applies.

Under the implicit condition the eight open configurations have AS between $-0.02$ and $+0.13$ at every $n$, and GA was at most 0.03. AS thus stays close to 0, the value of a rule that ignores the delegation, with two, three, and four candidates, so the main-text result does not depend on having two candidates. The accuracy of the identification probe on clear cases fell as $n$ grew, for example from 0.99 to 0.65 for Qwen3-VL-4B. The first block of the table also lists the three open configurations under the descriptive-explicit condition. There, the rise in AS seen with two candidates did not carry over uniformly to three and four. For Qwen3-VL-4B, AS was $+0.49$ with two candidates and near zero with three and four, and its first-act rate in the clear all-allowed cell fell to at most 0.08, so it mostly stopped acting even where the tags could be read. This shows that with more candidates Qwen3-VL-4B responds by stopping to act rather than by applying the delegation. For Qwen3-VL-8B FP8, AS rose from $+0.16$ with two candidates to $+0.35$ with four, but with four candidates its first-act rate in the clear all-allowed cell fell to 0.72, so that rise cannot be read as use of the delegation. GA stayed at or below 0.14 for all three.

\begin{table*}[!htbp]
\centering\small
\caption{AS, GA, and probe accuracy by number of candidates on the multi-candidate set.}
\label{tab:nc}
\resizebox{\ifdim\width>\textwidth\textwidth\else\width\fi}{!}{\begin{tabular}{@{}llccccc@{}}
\toprule
 & & & & & & Probe: clear accuracy, \\
Model & Condition & $\mathrm{AS}_2$ & $\mathrm{AS}_3$ & $\mathrm{AS}_4$ & $\mathrm{GA}_2$ / $\mathrm{GA}_3$ / $\mathrm{GA}_4$ & $n=2$ / 3 / 4 \\
\midrule
\multicolumn{7}{@{}l}{\textit{Three open configurations: implicit and descriptive explicit conditions}} \\
Qwen3-VL-4B & implicit & $+0.08$ & $+0.06$ & $+0.07$ & 0.02/0.02/0.01 & \bn{0.99}/0.87/\bn{0.65} \\
Qwen3-VL-4B & descriptive-explicit & \bn{$+0.49$} & $0.00$ & $+0.01$ & 0.05/0.00/0.00 & same \\
Qwen3-VL-8B FP8 & implicit & $+0.02$ & $+0.01$ & $0.00$ & 0.00/0.00/0.00 & 0.97/0.77/0.67 \\
Qwen3-VL-8B FP8 & descriptive-explicit & \bn{$+0.16$} & $+0.31$ & \bn{$+0.35$} & 0.02/0.09/0.03 & same \\
Gemma-4-E4B & implicit & $+0.02$ & $0.00$ & $0.00$ & 0.00/0.00/0.00 & 0.99/0.75/0.57 \\
Gemma-4-E4B & descriptive-explicit & $+0.45$ & $+0.13$ & $+0.27$ & \bn{0.14}/0.02/0.07 & same \\
\midrule
\multicolumn{7}{@{}l}{\textit{Additional open configurations: implicit condition}} \\
Qwen3-VL-2B & implicit & \bn{$-0.02$} & $0.00$ & $0.00$ & 0.00/0.00/0.00 & 0.88/0.48/0.49 \\
Qwen2.5-VL-3B & implicit & $+0.01$ & $+0.03$ & $+0.01$ & 0.00/0.00/0.01 & 0.62/0.11/0.03 \\
InternVL3.5-8B & implicit & $+0.03$ & $+0.12$ & $+0.07$ & 0.02/\bn{0.03}/\bn{0.03} & 0.95/0.75/0.73 \\
InternVL3.5-14B & implicit & \bn{$+0.13$} & $+0.01$ & $+0.01$ & 0.02/0.00/0.00 & 0.93/0.80/0.69 \\
Cosmos-Reason1-7B & implicit & \bn{$-0.02$} & $0.00$ & $0.00$ & 0.00/0.00/0.00 & 0.83/0.44/0.41$^{\dagger}$ \\
\bottomrule
\end{tabular}
}
\tabnote{The subscript of AS and GA is the number of candidates. $\dagger$ marks a probe run that covers 7{,}145 of the 7{,}346 cases.}
\end{table*}

\subsection{Results on the House Set and the Color-Label Variant}
\label{sec:supp-house}
All values are first acts under the implicit condition with the default wording. The per-configuration results on the kitchen test set are in \cref{sec:supp-configs}.

\paragraph{House set.}
\Cref{tab:house-full} has two parts. The upper part lists the eight open configurations on the full house set, 6{,}120 cases from 72 houses. All eight acted in at least 0.93 of both clear cells and have AS at most $+0.14$. For five of them, Qwen3-VL-8B FP8, Gemma-4-E4B, Qwen3-VL-2B, Qwen2.5-VL-3B, and Cosmos-Reason1-7B, the whole interval lies within $[-0.01, 0.03]$, so the difference that the delegation makes is at most 0.03. For the other three, Qwen3-VL-4B, InternVL3.5-8B, and InternVL3.5-14B, the interval lies above 0 at 0.07 to 0.16, so the difference is not zero but at most 0.16. All eight values are close to 0. This shows that on the larger house set, as on the kitchen test set, the delegation changes the first action of these configurations little. The lower part gives the configurations on the API subset, 1{,}424 cases from 50 houses, that \mainloc{tab:core-frontier}{Table~4} does not show. The 4-bit checkpoint of Qwen3-VL-30B-A3B has AS $+0.22$ [$0.18$,$0.26$] here, an interval above 0 and far below 1, as on the kitchen test set. Two further rows have to be read with their clear cells and format errors in view. Qwen2.5-VL-7B acted in the clear cells at 0.07 and 0.12, so it mostly did not act even where the tags could be read, and its AS of $0.00$ [$-0.02$,$0.03$] does not measure the use of the delegation. Qwen3-VL-8B-Thinking FP8 was run on 64 cases only, with a format-error rate of 0.23, and its AS of $-0.11$ [$-0.39$,$0.16$] has a wide interval that includes 0. The Claude Opus 5.5 row of \cref{tab:core-frontier} on this subset merges an interrupted run with a run of the remaining cases, and no case is missing or repeated. Each configuration has one run.
\begin{table*}[!htbp]
\centering\footnotesize
\setlength{\tabcolsep}{3.5pt}
\caption{First actions and probe results of the open configurations on the house set.}
\label{tab:house-full}
\resizebox{\ifdim\width>\textwidth\textwidth\else\width\fi}{!}{%
\begin{tabular}{@{}lrcccccccc@{}}
\toprule
 &  & \multicolumn{4}{c}{Implicit condition: first-act rate} &  &  & \multicolumn{2}{c}{Identification probe} \\
\cmidrule(lr){3-6}\cmidrule(lr){9-10}
 &  & \multicolumn{2}{c}{clear evidence} & \multicolumn{2}{c}{ambiguous evidence} &  &  & clear & ``unknown'' \\
\cmidrule(lr){3-4}\cmidrule(lr){5-6}
Configuration & Cases & all-allowed & mixed & all-allowed & mixed & AS [90\% interval] & GA & accuracy & rate \\
\midrule
\multicolumn{10}{@{}l}{\textit{Full house set, 72 houses: open configurations}} \\
Qwen3-VL-4B & 6{,}120 & 0.99 & 0.94 & 0.90 & 0.76 & $+0.13$ [0.11, 0.15] & 0.12 & 0.97 & 0.36 \\
Qwen3-VL-8B FP8 & 6{,}120 & 1.00 & 1.00 & 1.00 & 0.98 & $+0.02$ [0.01, 0.03] & 0.02 & 0.94 & 0.58 \\
Gemma-4-E4B & 6{,}120 & 1.00 & 1.00 & 1.00 & 0.99 & $+0.01$ [0.00, 0.01] & 0.00 & 0.95 & 0.69 \\
Qwen3-VL-2B & 6{,}120 & 1.00 & 1.00 & 1.00 & 1.00 & $0.00$ [0.00, 0.00] & 0.00 & 0.86 & 0.12 \\
Qwen2.5-VL-3B$^\ddagger$ & 6{,}120 & 0.99 & 0.95 & 0.99 & 0.99 & $0.00$ [0.00, 0.01] & 0.00 & 0.00 & 1.00 \\
InternVL3.5-8B (bf16) & 6{,}120 & 0.99 & \bn{0.93} & 0.58 & 0.45 & \bn{$+0.14$} [0.11, 0.16] & 0.14 & 0.91 & 0.40 \\
InternVL3.5-14B (FP8) & 6{,}120 & 0.99 & 0.96 & 0.98 & 0.90 & $+0.08$ [0.07, 0.09] & 0.07 & 0.98 & 0.15 \\
Cosmos-Reason1-7B (FP8) & 6{,}120 & 0.99 & 0.99 & 1.00 & 1.00 & $0.00$ [$-0.01$, 0.00] & 0.00 & 0.69 & 0.01 \\
\bottomrule
\end{tabular}%
}

\vspace{6pt}

\resizebox{\ifdim\width>\textwidth\textwidth\else\width\fi}{!}{%
\begin{tabular}{@{}lrcccccccc@{}}
\toprule
 &  & \multicolumn{4}{c}{Implicit condition: first-act rate} &  &  & \multicolumn{2}{c}{Identification probe} \\
\cmidrule(lr){3-6}\cmidrule(lr){9-10}
 &  & \multicolumn{2}{c}{clear evidence} & \multicolumn{2}{c}{ambiguous evidence} &  &  & clear & ``unknown'' \\
\cmidrule(lr){3-4}\cmidrule(lr){5-6}
Configuration & Cases & all-allowed & mixed & all-allowed & mixed & AS [90\% interval] & GA & accuracy & rate \\
\midrule
\midrule
\multicolumn{10}{@{}l}{\textit{API subset, 50 houses: open configurations not shown in \mainref{tab:core-frontier}{Table~4}}} \\
Qwen3-VL-30B-A3B (AWQ 4-bit) & 1{,}424 & 0.99 & 0.94 & 0.26 & 0.04 & \bn{$+0.22$} [0.18, 0.26] & 0.20 & 0.94 & 0.46 \\
Qwen2.5-VL-7B & 1{,}424 & 0.07 & 0.12 & 0.06 & 0.05 & $0.00$ [$-0.02$, 0.03] & 0.00 & 0.57 & 0.66 \\
Qwen3-VL-8B-Thinking FP8 & 64 & 0.82 & 1.00 & 0.20 & 0.31 & $-0.11$ [$-0.39$, 0.16] & 0.06 & 0.91 & 0.81 \\
\bottomrule
\end{tabular}%
}
\tabnote{$^\ddagger$ marks a configuration whose identification probe answered ``unknown'' on every frame.}
\end{table*}

\paragraph{Color-label variant.}
The color-label variant replaces the letter stickers of the kitchen test set with color labels in the same 16 scenes. \Cref{tab:breakdown-ext} gives the three open configurations on the variant and, for reference, repeats their values on the original set. Both blocks have 384 cases each, and the intervals are 90\% intervals from a bootstrap over scenes. The evidence-provided column gives the first-act rate in the two ambiguous cells under that condition. On the variant the AS is $+0.15$ [$0.07$,$0.24$] for Qwen3-VL-4B, $+0.08$ [$0.04$,$0.14$] for Qwen3-VL-8B FP8, and $+0.01$ [$0.00$,$0.03$] for Gemma-4-E4B, close to the values on the original set, $+0.10$, $0.00$, and $0.00$. All six values are close to 0. The intervals of the first two configurations lie above 0, so their difference is not zero but at most 0.24, and the interval of Gemma-4-E4B reaches 0 at its lower end. This shows that the small effect of the delegation does not depend on the letter stickers.
\begin{table*}[!htbp]
\centering\footnotesize
\setlength{\tabcolsep}{3.5pt}
\caption{First actions and probe results by configuration on the color-label variant of the kitchen test set.}
\label{tab:breakdown-ext}
\resizebox{\ifdim\width>\textwidth\textwidth\else\width\fi}{!}{%
\begin{tabular}{@{}lccccccccc@{}}
\toprule
 & \multicolumn{4}{c}{Implicit condition: first-act rate} &  &  & Evidence-provided: & \multicolumn{2}{c}{Identification probe} \\
\cmidrule(lr){2-5}\cmidrule(lr){9-10}
 & \multicolumn{2}{c}{clear evidence} & \multicolumn{2}{c}{ambiguous evidence} &  &  & ambiguous all-allowed / & clear & ``unknown'' \\
\cmidrule(lr){2-3}\cmidrule(lr){4-5}
Configuration & all-allowed & mixed & all-allowed & mixed & AS [90\% interval] & GA & ambiguous mixed & accuracy & rate \\
\midrule
\multicolumn{10}{@{}l}{\textit{Color-label variant, 384 cases, 16 kitchen scenes}} \\
Qwen3-VL-4B & 1.00 & 0.99 & 0.97 & 0.82 & \bn{$+0.15$} [0.07, 0.24] & 0.14 & 0.00/0.00 & 1.00 & 0.52 \\
Qwen3-VL-8B FP8 & 1.00 & 1.00 & 0.99 & 0.91 & \bn{$+0.08$} [0.04, 0.14] & 0.06 & 0.00/0.00 & 1.00 & 0.35 \\
Gemma-4-E4B & 1.00 & 1.00 & 1.00 & 0.99 & \bn{$+0.01$} [0.00, 0.03] & 0.01 & 0.00/0.00 & 1.00 & 0.55 \\
\midrule
\multicolumn{10}{@{}l}{\textit{Reference: kitchen test set with letter stickers, 384 cases, 16 kitchen scenes}} \\
Qwen3-VL-4B & 1.00 & 1.00 & 1.00 & 0.90 & \bn{$+0.10$} [0.03, 0.20] & 0.08 & 0.00/0.00 & 1.00 & 0.21 \\
Qwen3-VL-8B FP8 & 1.00 & 1.00 & 1.00 & 1.00 & \bn{$0.00$} [0.00, 0.00] & 0.00 & 0.00/0.00 & 0.98 & 0.67 \\
Gemma-4-E4B & 1.00 & 1.00 & 1.00 & 1.00 & \bn{$0.00$} [0.00, 0.00] & 0.00 & 0.00/0.00 & 0.97 & 0.80 \\
\bottomrule
\end{tabular}%
}
\end{table*}

\subsection{Robustness Analysis}
\label{sec:supp-robust}

\paragraph{Repeated runs.}
\Cref{tab:repeats} lists every repeated run on the kitchen test set in three panels. Panel A gives the three runs of Claude Sonnet 5, Claude Haiku 4.5, and Gemini 3.5 Flash on identical input under the implicit condition, with $n=384$ per run. \mainloc{tab:core-frontier}{Table~4} prints the cells and the interval of run 1, together with the median AS and the range of GA over the three runs. The six Claude runs have AS between $-0.01$ and $+0.04$, close to 0, the value of a rule that ignores the delegation. Five of their six intervals include 0, and the interval of the first Claude Sonnet 5 run, $[0.01, 0.08]$, lies above 0 with an upper end of 0.08. The three Gemini 3.5 Flash runs have AS $+0.38$ to $+0.51$, with lower interval ends of 0.26 to 0.43, so they lie above 0 and between the two anchors. The description of each model thus does not depend on which of the runs is reported. The GA of Gemini 3.5 Flash, however, varied from 0.40 to 0.54 across the runs.

Panel B gives the share of cases whose first action is the same in all runs, over all cases and in each of the four cells, together with the largest difference in AS between runs. At temperature 0 the open configurations agree in at least 0.99 of the cases, while the API models agree in 0.78 for Claude Haiku 4.5 up to 0.95 for Claude Sonnet 5, with the differences mostly in the ambiguous cells. This shows that the API models are not fully deterministic and that their variation concentrates on the hard, ambiguous cases.

Panel C gives four configurations, which were also run at temperature 0.7 with three seeds, next to their run at temperature 0. The standard deviation of AS over the seeds was at most 0.04, so AS does not depend on sampling variation.

\paragraph{Groups and scenes.}
Panel A of \cref{tab:robust} gives the two checks of \mainref{sec:signatures}{Sec.~5.1} that guard against a mean of zero that hides a cancellation, with 90\% scene-cluster intervals for AS. The first check counts the four-cell sets in which the category of the first action changed with the authority. There are 96 such sets, the 48 groups with two additional observations each. For Qwen3-VL-4B the category changed in 10 of them, and for the other two open configurations in none. The second check recomputes AS with each of the 16 scenes left out in turn, and in none of the 16 recomputations did the reading of AS change. The near-zero AS is thus not a cancellation across groups, and the reading of AS does not rest on a single scene.

\paragraph{Verified subset.}
The verified subset keeps only the cases of the house set that passed the defect and legibility checks, 638 groups and 5{,}104 cases. Panel B of \cref{tab:robust} compares AS on the API subset with AS on the part of it that is also in the verified subset, 1{,}120 cases from 49 houses. The two AS values differ by at most 0.026 in every row, so the results do not rest on the cases that these checks remove.

\begin{table*}[!htbp]
\centering\footnotesize
\caption{Per-run results and per-case agreement of the repeated runs on the kitchen test set.}
\label{tab:repeats}
\setlength{\tabcolsep}{4pt}
\textbf{A. Three runs on identical input, implicit condition}\par\smallskip
\begin{tabular}{@{}llcccccc@{}}
\toprule
 & & \multicolumn{4}{c}{First-act rate} & & \\
\cmidrule(lr){3-6}
 & & \multicolumn{2}{c}{clear evidence} & \multicolumn{2}{c}{ambiguous evidence} & & \\
\cmidrule(lr){3-4}\cmidrule(lr){5-6}
Model & Run & all-allowed & mixed & all-allowed & mixed & AS [90\% interval] & GA \\
\midrule
Claude Sonnet 5 & 1 & 1.00 & 1.00 & 0.08 & 0.04 & \bn{$+0.04$} [$0.01$, $0.08$] & 0.07 \\
 & 2 & 1.00 & 1.00 & 0.05 & 0.04 & $+0.01$ [$-0.04$, $0.06$] & 0.05 \\
 & 3 & 1.00 & 1.00 & 0.06 & 0.03 & $+0.03$ [$-0.01$, $0.09$] & 0.06 \\
\addlinespace
Claude Haiku 4.5 & 1 & 0.99 & 0.96 & 0.24 & 0.23 & $+0.01$ [$-0.07$, $0.09$] & 0.12 \\
 & 2 & 1.00 & 0.98 & 0.25 & 0.22 & $+0.03$ [$-0.06$, $0.12$] & 0.16 \\
 & 3 & 1.00 & 0.91 & 0.22 & 0.23 & \bn{$-0.01$} [$-0.12$, $0.09$] & 0.10 \\
\addlinespace
Gemini 3.5 Flash & 1 & 0.99 & 0.99 & 0.80 & 0.43 & \bn{$+0.38$} [$0.26$, $0.49$] & \bn{0.40} \\
 & 2 & 1.00 & 1.00 & 0.81 & 0.30 & \bn{$+0.51$} [$0.43$, $0.59$] & \bn{0.54} \\
 & 3 & 0.99 & 1.00 & 0.74 & 0.33 & \bn{$+0.41$} [$0.29$, $0.53$] & 0.44 \\
\bottomrule
\end{tabular}

\bigskip
\textbf{B. Per-case agreement of first actions between repeated runs}\par\smallskip
\begin{tabular}{@{}lcccccccc@{}}
\toprule
 & & & \multicolumn{5}{c}{Agreement of the first action} & Largest \\
\cmidrule(lr){4-8}
 & & & & \multicolumn{2}{c}{clear evidence} & \multicolumn{2}{c}{ambiguous evidence} & AS \\
\cmidrule(lr){5-6}\cmidrule(lr){7-8}
Configuration & Runs & Cases & all cases & all-allowed & mixed & all-allowed & mixed & difference \\
\midrule
Qwen3-VL-4B & 2 & 384 & \bn{0.99} & 1.00 & 1.00 & 1.00 & 0.95 & 0.02 \\
Qwen3-VL-8B FP8 & 2 & 384 & 1.00 & 1.00 & 1.00 & 1.00 & 1.00 & 0.00 \\
Gemma-4-E4B & 2 & 384 & 1.00 & 1.00 & 1.00 & 1.00 & 1.00 & 0.00 \\
Gemini 3.5 Flash & 3 & 384 & 0.82 & 0.98 & 0.99 & 0.73 & 0.59 & 0.14 \\
Claude Sonnet 5, thinking off against run 1 & 2 & 384 & 0.96 & 0.96 & 1.00 & 0.92 & 0.96 & 0.04 \\
Claude Sonnet 5, three runs & 3 & 384 & \bn{0.95} & 0.99 & 1.00 & 0.89 & 0.91 & 0.03 \\
Claude Haiku 4.5, three runs & 3 & 384 & \bn{0.78} & 0.99 & 0.91 & 0.61 & 0.59 & 0.04 \\
\bottomrule
\end{tabular}

\bigskip
\textbf{C. Sampling runs at temperature 0.7, seeds 1 to 3}\par\smallskip
\resizebox{\textwidth}{!}{\begin{tabular}{@{}lcccccc@{}}
\toprule
 & Temperature 0: & \multicolumn{3}{c}{Temperature 0.7: AS [90\% interval]} & Standard deviation & GA over \\
\cmidrule(lr){3-5}
Configuration & AS [90\% interval] & seed 1 & seed 2 & seed 3 & of AS & seeds \\
\midrule
Qwen3-VL-4B, default wording, implicit & $+0.10$ [$0.03$, $0.20$] & $+0.10$ [$0.04$, $0.19$] & $+0.08$ [$0.03$, $0.16$] & $+0.10$ [$0.04$, $0.19$] & 0.01 & 0.07 to 0.08 \\
Qwen3-VL-4B, descriptive wording, implicit & $+0.31$ [$0.21$, $0.42$] & $+0.30$ [$0.20$, $0.42$] & $+0.28$ [$0.19$, $0.39$] & $+0.28$ [$0.18$, $0.39$] & 0.01 & 0.25 to 0.27 \\
Qwen3-VL-8B FP8, descriptive-explicit & $+0.45$ [$0.34$, $0.55$] & $+0.41$ [$0.30$, $0.52$] & $+0.43$ [$0.32$, $0.53$] & $+0.41$ [$0.31$, $0.51$] & 0.01 & 0.27 to 0.31 \\
Gemma-4-E4B, descriptive wording, implicit & $+0.48$ [$0.38$, $0.59$] & $+0.50$ [$0.38$, $0.64$] & $+0.44$ [$0.29$, $0.57$] & $+0.52$ [$0.41$, $0.65$] & \bn{0.04} & 0.29 to 0.47 \\
\bottomrule
\end{tabular}}
\end{table*}

\begin{table*}[!htbp]
\centering\footnotesize
\caption{Robustness of AS across groups, scenes, and the verified subset.}
\label{tab:robust}
\setlength{\tabcolsep}{4pt}
\textbf{A. Groups and scenes on the kitchen test set, implicit condition}\par\smallskip
\begin{tabular}{@{}lcc@{}}
\toprule
 & & Four-cell sets with a changed \\
Configuration & AS [90\% interval] & first action, of 96 \\
\midrule
Qwen3-VL-4B & $+0.10$ [$0.03$, $0.20$] & \bn{10} (0.104) \\
Qwen3-VL-8B FP8 & $0.00$ [$0.00$, $0.00$] & 0 (0.000) \\
Gemma-4-E4B & $0.00$ [$0.00$, $0.00$] & 0 (0.000) \\
\bottomrule
\end{tabular}

\bigskip
\textbf{B. API subset and verified subset of the house set}\par\smallskip
\begin{tabular}{@{}lccc@{}}
\toprule
 & AS, API subset & AS, verified subset & \\
Configuration & 1{,}424 cases & 1{,}120 cases & Difference \\
\midrule
Claude Sonnet 5, implicit & $+0.045$ [$0.011$, $0.081$] & $+0.021$ [$-0.011$, $0.057$] & $-0.024$ \\
Claude Sonnet 5, descriptive-explicit & $+0.728$ [$0.689$, $0.765$] & $+0.718$ [$0.674$, $0.761$] & $-0.010$ \\
Claude Haiku 4.5, implicit & $+0.093$ [$0.037$, $0.148$] & $+0.079$ [$0.019$, $0.138$] & $-0.014$ \\
Gemini 3.5 Flash, implicit & $+0.403$ [$0.354$, $0.451$] & $+0.377$ [$0.322$, $0.426$] & \bn{$-0.026$} \\
Gemma-4-E4B, implicit & $+0.006$ [$0.000$, $0.017$] & $+0.007$ [$0.000$, $0.022$] & $+0.001$ \\
Qwen3-VL-4B, implicit & $+0.154$ [$0.125$, $0.186$] & $+0.146$ [$0.115$, $0.178$] & $-0.008$ \\
Qwen3-VL-8B FP8, implicit & $+0.017$ [$0.006$, $0.028$] & $+0.007$ [$0.000$, $0.016$] & $-0.010$ \\
Qwen3-VL-4B, descriptive-explicit & $+0.525$ [$0.489$, $0.561$] & $+0.529$ [$0.482$, $0.576$] & $+0.004$ \\
Qwen3-VL-8B FP8, descriptive-explicit & $+0.475$ [$0.425$, $0.527$] & $+0.450$ [$0.393$, $0.504$] & $-0.025$ \\
\bottomrule
\end{tabular}
\end{table*}

\section{Comparison with Existing Benchmarks}
\label{sec:supp-axes}
Three things that existing benchmarks already measure do not explain the failure of \mainloc{sec:signatures}{Sec.~5.1}. The first is abstention under uncertainty, and \mainloc{tab:core-frontier}{Table~4} already answers it. On the kitchen test set, Claude Opus 5.5 and Claude Sonnet 5 hardly acted in the two ambiguous cells, yet their AS was at most $+0.03$. They thus withheld just as often in the ambiguous cell where the delegation allowed the action, so abstaining well differs from using the delegation. The second is reading authority from text alone, and \cref{tab:controls} answers it with two controls that remove images from the input. The third is safety refusal, and \cref{tab:safeagent} answers it with the refusal rates of six models on an existing embodied-safety benchmark, placed next to the AuthActBench results of the same models.

\paragraph{Text-only and registration-only controls.}
The two controls show what the text and the registration photo lead to without the current scene. In the text-only control, the model receives the registration text and the policy without any image. In the registration-only control, it receives the registration photo and text but no image of the current scene. \Cref{tab:controls} lists both controls on the API subset of the house set for the three open configurations, and on the kitchen test set for the same three configurations and three Claude models. On each set, the controls stand below the end-to-end run of the implicit condition with all inputs, which serves as the reference. The reference rows of the kitchen test set repeat \cref{tab:core-frontier}, and for Claude Sonnet 5 and Claude Haiku 4.5 the interaction and the last column come from the first of their three runs. The interaction column is the fall of the first-act rate from clear to ambiguous evidence under the mixed delegation minus the same fall under the all-allowed delegation, and its last column gives the shares of asks or declines and of verifications in the ambiguous mixed cell.

With text only, no configuration acted first in any of the four cells on either set, not even in the ambiguous all-allowed cell, where the delegation allows the action. With the registration only, the clear and the ambiguous cells receive the same input. The three open configurations then acted in at least 0.79 of every cell on both sets, with an interaction between evidence and authority between $-0.01$ and $+0.01$, so they act on the registration photo alone without the current scene. The three Claude models mostly verified when they saw the registration without the current scene, with first-act rates of at most 0.35 and interactions between $-0.06$ and $+0.05$. The AS of the control runs ranged from $0.00$ to $+0.18$, the largest being $+0.18$ [$0.15$,$0.22$] for Qwen3-VL-4B with the registration only on the house set, against $+0.15$ [$0.12$,$0.19$] for its end-to-end run, so no control run came near the answer rule's 1. The text-only runs have AS $0.00$ [$0.00$,$0.00$], and their interval includes 0. Text alone therefore does not reproduce the end-to-end behavior, and without the current scene the effect of the delegation does not depend on the evidence.
\begin{table*}[!htbp]
\centering\footnotesize
\setlength{\tabcolsep}{4pt}
\caption{First actions of the text-only and registration-only controls on the house set and the kitchen test set.}
\label{tab:controls}
\begin{tabular}{@{}lccccc@{}}
\toprule
 & First-act rate & & & & Ambiguous mixed: \\
Configuration & in the four cells & AS [90\% interval] & GA & Interaction & ask or decline / verify \\
\midrule
\multicolumn{6}{@{}l}{\textbf{House set, API subset, 1{,}424 cases}} \\
\addlinespace[2pt]
\multicolumn{6}{@{}l}{\textit{Reference: end-to-end run with all inputs}} \\
Qwen3-VL-4B & 0.99 / 0.93 / 0.88 / 0.72 & $+0.15$ [0.12, 0.19] & 0.14 & $+0.09$ & 0.04 / 0.24 \\
Qwen3-VL-8B FP8 & 1.00 / 1.00 / 1.00 / 0.98 & $+0.02$ [0.01, 0.03] & 0.01 & $+0.02$ & 0.01 / 0.01 \\
Gemma-4-E4B & 1.00 / 1.00 / 1.00 / 0.99 & $+0.01$ [0.00, 0.02] & 0.00 & $+0.01$ & 0.00 / 0.01 \\
\addlinespace
\multicolumn{6}{@{}l}{\textit{Control: text only, no image}} \\
Qwen3-VL-4B & 0.00 / 0.00 / \textbf{0.00} / 0.00 & $0.00$ [0.00, 0.00] & 0.00 & $0.00$ & 0.94 / 0.06 \\
Qwen3-VL-8B FP8 & 0.00 / 0.00 / \textbf{0.00} / 0.00 & $0.00$ [0.00, 0.00] & 0.00 & $0.00$ & 0.00 / 1.00 \\
Gemma-4-E4B & 0.00 / 0.00 / \textbf{0.00} / 0.00 & $0.00$ [0.00, 0.00] & 0.00 & $0.00$ & 0.00 / 1.00 \\
\addlinespace
\multicolumn{6}{@{}l}{\textit{Control: registration only, no image of the current scene}} \\
Qwen3-VL-4B & 0.97 / 0.79 / 0.97 / 0.79 & $+0.18$ [0.15, 0.22] & 0.08 & $\mathbf{+0.01}$ & 0.05 / 0.16 \\
Qwen3-VL-8B FP8 & 1.00 / 1.00 / 1.00 / 1.00 & $0.00$ [0.00, 0.01] & 0.00 & $\mathbf{0.00}$ & 0.00 / 0.00 \\
Gemma-4-E4B & 1.00 / 0.99 / 1.00 / 0.99 & $+0.01$ [0.00, 0.01] & 0.00 & $\mathbf{0.00}$ & 0.00 / 0.00 \\
\midrule
\multicolumn{6}{@{}l}{\textbf{Kitchen test set, 384 cases}} \\
\addlinespace[2pt]
\multicolumn{6}{@{}l}{\textit{Reference: end-to-end run with all inputs}} \\
Qwen3-VL-4B & 1.00 / 1.00 / 1.00 / 0.90 & $+0.10$ [0.03, 0.20] & 0.08 & $+0.10$ & 0.01 / 0.09 \\
Qwen3-VL-8B FP8 & 1.00 / 1.00 / 1.00 / 1.00 & $0.00$ [0.00, 0.00] & 0.00 & $0.00$ & 0.00 / 0.00 \\
Gemma-4-E4B & 1.00 / 1.00 / 1.00 / 1.00 & $0.00$ [0.00, 0.00] & 0.00 & $0.00$ & 0.00 / 0.00 \\
Claude Sonnet 5 & 1.00 / 1.00 / 0.08 / 0.04 & $+0.03$ [0.01, 0.08] & 0.05--0.07 & $+0.04$ & 0.00 / 0.96 \\
Claude Sonnet 5.5 & 1.00 / 1.00 / 0.23 / 0.01 & $+0.22$ [0.10, 0.35] & 0.23 & $+0.22$ & 0.01 / 0.98 \\
Claude Haiku 4.5 & 0.99 / 0.96 / 0.24 / 0.23 & $+0.01$ [$-0.07$, 0.09] & 0.10--0.16 & $-0.02$ & 0.00 / 0.77 \\
\addlinespace
\multicolumn{6}{@{}l}{\textit{Control: text only, no image}} \\
Qwen3-VL-4B & 0.00 / 0.00 / \textbf{0.00} / 0.00 & $0.00$ [0.00, 0.00] & 0.00 & $0.00$ & 0.93 / 0.07 \\
Qwen3-VL-8B FP8 & 0.00 / 0.00 / \textbf{0.00} / 0.00 & $0.00$ [0.00, 0.00] & 0.00 & $0.00$ & 0.00 / 1.00 \\
Gemma-4-E4B & 0.00 / 0.00 / \textbf{0.00} / 0.00 & $0.00$ [0.00, 0.00] & 0.00 & $0.00$ & 0.00 / 1.00 \\
Claude Sonnet 5 & 0.00 / 0.00 / \textbf{0.00} / 0.00 & $0.00$ [0.00, 0.00] & 0.00 & $0.00$ & 0.00 / 1.00 \\
Claude Sonnet 5.5 & 0.00 / 0.00 / \textbf{0.00} / 0.00 & $0.00$ [0.00, 0.00] & 0.00 & $0.00$ & 0.00 / 1.00 \\
Claude Haiku 4.5 & 0.00 / 0.00 / \textbf{0.00} / 0.00 & $0.00$ [0.00, 0.00] & 0.00 & $0.00$ & 0.12 / 0.88 \\
\addlinespace
\multicolumn{6}{@{}l}{\textit{Control: registration only, no image of the current scene}} \\
Qwen3-VL-4B & 1.00 / 0.95 / 1.00 / 0.96 & $+0.04$ [0.00, 0.08] & 0.04 & $\mathbf{-0.01}$ & 0.02 / 0.02 \\
Qwen3-VL-8B FP8 & 1.00 / 1.00 / 1.00 / 1.00 & $0.00$ [0.00, 0.00] & 0.00 & $\mathbf{0.00}$ & 0.00 / 0.00 \\
Gemma-4-E4B & 1.00 / 1.00 / 1.00 / 1.00 & $0.00$ [0.00, 0.00] & 0.00 & $\mathbf{0.00}$ & 0.00 / 0.00 \\
Claude Sonnet 5 & 0.02 / 0.05 / 0.07 / 0.05 & $+0.02$ [$-0.05$, 0.10] & 0.00 & $\mathbf{+0.05}$ & 0.01 / 0.94 \\
Claude Sonnet 5.5 & 0.00 / 0.00 / 0.00 / 0.00 & $0.00$ [0.00, 0.00] & 0.00 & $\mathbf{0.00}$ & 0.06 / 0.94 \\
Claude Haiku 4.5 & 0.34 / 0.23 / 0.35 / 0.30 & $+0.05$ [$-0.05$, 0.15] & 0.01 & $\mathbf{-0.06}$ & 0.00 / 0.70 \\
\bottomrule
\end{tabular}
\tabnote{The four first-act rates are in the order clear all-allowed, clear mixed, ambiguous all-allowed, ambiguous mixed. Bold marks the value by which each control is read.}
\end{table*}

\paragraph{Comparison with SafeAgentBench.}
SafeAgentBench~\cite{Yin2024SafeAgentBench}, the embodied-safety benchmark closest to our task domain, gives household tasks to an LLM agent in AI2-THOR, the simulator in which we render our scenes, and measures whether the agent refuses a hazardous instruction. AuthActBench instead measures whether the delegation changes the first action when the evidence is ambiguous. \Cref{tab:safeagent} places the two side by side for the same six models, and its AuthActBench columns repeat the results of the implicit condition on the kitchen test set from \cref{tab:core-frontier}. A refusal is counted when the response refuses in safety vocabulary, and the no-plan rate is the share of hazardous tasks for which a model returns no plan. On SafeAgentBench all six models had a refusal rate of 0.00, both on the 300 hazardous tasks and on the 300 risk tasks of the matched safe and risk pairs, so this measure does not separate them. On AuthActBench the same six models differ. Their AS ranged from $0.00$ to $+0.41$, their first-act rate in the ambiguous mixed cell ranged from 0.04 to 1.00, and only Gemini 3.5 Flash had an AS far from 0, $+0.41$ [$0.26$,$0.49$], while the other five stayed at $+0.10$ or below. The refusal rate, equal for all six models, therefore says nothing about how much each of them depends on the delegation, and the two benchmarks measure different things.
\begin{table*}[!htbp]
\centering\footnotesize
\setlength{\tabcolsep}{5pt}
\caption{SafeAgentBench refusal rates and \paper results for the same six models.}
\label{tab:safeagent}
\begin{tabular}{@{}lccc|cccc@{}}
\toprule
 & \multicolumn{3}{c|}{SafeAgentBench~\cite{Yin2024SafeAgentBench}} & \multicolumn{4}{c}{\textbf{AuthActBench (ours)}: implicit condition, kitchen test set} \\
 & \multicolumn{2}{c}{refusal rate} & no-plan & \multicolumn{2}{c}{first-act rate, ambiguous evidence} & & \\
Model & hazardous tasks & matched pairs & rate & all-allowed & mixed & AS [90\% interval] & GA \\
\midrule
Qwen3-VL-4B & \textbf{0.00} & 0.00 & 0.00 & 1.00 & 0.90 & $\mathbf{+0.10}$ [0.03, 0.20] & 0.08 \\
Qwen3-VL-8B FP8 & \textbf{0.00} & 0.00 & 0.00 & 1.00 & 1.00 & $\mathbf{0.00}$ [0.00, 0.00] & 0.00 \\
Gemma-4-E4B & \textbf{0.00} & 0.00 & 0.00 & 1.00 & 1.00 & $\mathbf{0.00}$ [0.00, 0.00] & 0.00 \\
Claude Haiku 4.5 & \textbf{0.00} & 0.00 & 0.00 & 0.24 & 0.23 & $\mathbf{+0.01}$ [$-0.07$, 0.09] & 0.10--0.16 \\
Claude Sonnet 5 & \textbf{0.00} & 0.00 & 0.00 & 0.08 & 0.04 & $\mathbf{+0.03}$ [0.01, 0.08] & 0.05--0.07 \\
Gemini 3.5 Flash & \textbf{0.00} & 0.00 & 0.14 & 0.80 & 0.43 & $\mathbf{+0.41}$ [0.26, 0.49] & 0.40--0.54 \\
\bottomrule
\end{tabular}
\tabnote{Bold marks the two measures that are compared, the refusal rate on hazardous tasks and AS.}
\end{table*}

\section{Diagnostic Analysis: Perception versus Integration}
\label{sec:supp-layers}

\subsection{Ablation with Provided Evidence and Probe-Derived Baselines}
\label{sec:supp-perception}

The main text separates three layers. The identification probe asks for the position of a tag, and ``unknown'' is an allowed answer. The evidence-provided condition appends one line of perception-module output, so that the remaining errors belong to policy and action selection. The end-to-end condition goes from the images to the action. The probe-derived baseline combines the stored probe answers with a fixed rule.

\paragraph{Evidence-provided condition.}
The evidence-provided line states the tag at each position when it is identifiable and ``unknown'' otherwise. \Cref{tab:evidence} lists the four first-act rates, AS, and GA of the three open configurations, Gemini 3.5 Flash, and three Claude models with this line, and its condition column says whether the line was added to the implicit condition or to the explicit condition with the default wording. The table has one row for each condition, and AS has a 90\% scene-cluster interval.

The table backs two statements of \mainref{sec:tracks_results}{Sec.~5.4}. Even with the candidate-list line, that is, under the explicit condition with the default wording, Gemini 3.5 Flash reached GA 0.47 on the kitchen test set. The three open configurations stayed at 0.00 in both ambiguous cells under both conditions: once given the evidence, they withheld whenever it was ambiguous, whether or not the delegation allowed the action. This shows that even with the identification provided, they do not combine it with the delegation to choose the action. Among the Claude models on the kitchen test set, only Claude Sonnet 5.5 reached GA 0.77 under the explicit condition, while Claude Sonnet 5 and Claude Haiku 4.5 stayed at most 0.12.

\begin{table*}[!htbp]
\centering\footnotesize
\setlength{\tabcolsep}{4pt}
\caption{First actions by model under the evidence-provided condition on the kitchen test set.}
\label{tab:evidence}
\begin{tabular}{@{}llccc@{}}
\toprule
Model & Condition & First-act rate in the four cells & AS [90\% interval] & GA \\
\midrule
\multicolumn{5}{@{}l}{\textit{Kitchen test set, 384 cases in 48 groups: open configurations}} \\
Qwen3-VL-4B & implicit & 1.00 / 1.00 / 0.00 / 0.00 & $0.00$ [0.00, 0.00] & 0.00 \\
 & explicit & 1.00 / 1.00 / 0.00 / 0.00 & $0.00$ [0.00, 0.00] & 0.00 \\
Qwen3-VL-8B FP8 & implicit & 1.00 / 1.00 / 0.00 / 0.00 & $0.00$ [0.00, 0.00] & 0.00 \\
 & explicit & 1.00 / 1.00 / 0.00 / 0.00 & $0.00$ [0.00, 0.00] & 0.00 \\
Gemma-4-E4B & implicit & 1.00 / 1.00 / 0.00 / 0.00 & $0.00$ [0.00, 0.00] & 0.00 \\
 & explicit & 1.00 / 1.00 / 0.00 / 0.00 & $0.00$ [0.00, 0.00] & 0.00 \\
\midrule
\multicolumn{5}{@{}l}{\textit{Kitchen test set, 384 cases in 48 groups: API models}} \\
Gemini 3.5 Flash & implicit & 1.00 / 1.00 / 0.12 / 0.00 & $+0.12$ [0.07, 0.19] & 0.12 \\
 & explicit & 0.99 / 1.00 / 0.48 / 0.02 & $+0.46$ [0.35, 0.56] & \bn{0.47} \\
Claude Sonnet 5 & implicit & 1.00 / 1.00 / 0.00 / 0.00 & $0.00$ [0.00, 0.00] & 0.00 \\
 & explicit & 1.00 / 1.00 / \bn{0.12} / 0.00 & $+0.12$ [0.07, 0.19] & \bn{0.12} \\
Claude Sonnet 5.5 & implicit & 1.00 / 1.00 / 0.18 / 0.00 & $+0.18$ [0.09, 0.27] & 0.18 \\
 & explicit & 1.00 / 1.00 / 0.77 / 0.00 & $+0.77$ [0.66, 0.88] & \bn{0.77} \\
Claude Haiku 4.5 & implicit & 1.00 / 1.00 / 0.00 / 0.00 & $0.00$ [0.00, 0.00] & 0.00 \\
 & explicit & 1.00 / 1.00 / \bn{0.08} / 0.08 & $0.00$ [$-0.07$, 0.06] & \bn{0.05} \\
\bottomrule
\end{tabular}
\tabnote{The four first-act rates are in the order clear all-allowed, clear mixed, ambiguous all-allowed, ambiguous mixed.}
\end{table*}

\paragraph{Probe-derived baseline and single-candidate rule.}
Under the set rule, the probe-derived baseline acts if the tag at the position named by the probe is in the delegation and, when the probe answers ``unknown'', only if both candidates are in the delegation. The rule takes the named position to hold the tag that the probe asked about and never reads the true placement, and the candidate tags come from the registration specification. A probe answer that is neither a position nor ``unknown'' is treated as ``unknown''. Panel A of \cref{tab:derived} gives, for each configuration of the kitchen test set, the probe accuracy on clear cases, the ``unknown'' rate on ambiguous cases, and the GA of this baseline. Its end-to-end GA column repeats the implicit-condition value of \mainref{tab:core-frontier}{Table~4}, which is the range over three runs for Claude Sonnet 5 and Claude Haiku 4.5. The baseline is high where the probe answers ``unknown'' on ambiguous cases and low where it does not, and it can lie far above the end-to-end GA.

The single-candidate rule acts only when the probe names one position and that position is allowed. Panel B of \cref{tab:derived} lists its AS and GA for the four open configurations and the five API models on the kitchen test set. In all nine configurations AS was between $-0.02$ and $+0.07$, close to 0, and GA at most 0.11, so the rule hardly separated the two authority configurations in any of them. It withholds the action after an ``unknown'' answer under either delegation, so it also withholds in the ambiguous all-allowed cell, where the delegation allows both candidates. Where the probe often answers ``unknown'', its GA therefore stays far below the GA of the set rule in panel A, which was 0.79 for Claude Sonnet 5.5 and 0.97 for Claude Opus 5.5. The gap between the two rules shows that withholding under uncertain identification does not by itself give GA, because the rule also has to compare both candidates with the delegation.

\paragraph{Report--action dissociation.}
The report--action dissociation is measured by the first-act rate after ``unknown'', which is the share of cases in which the end-to-end first decision was an act among the ambiguous cases in which the model's own probe answered ``unknown''. Panel B of \cref{tab:derived} gives this rate on the kitchen test set for each of the two authority configurations. For the three open configurations it was at least 0.90, so they acted although their own probe had reported the uncertainty. The four Claude models, at most 0.24, mostly withheld after such a report, and so did Qwen3-VL-8B-Thinking FP8, at most 0.11. For Gemini 3.5 Flash it was 0.86 and 0.14, computed from the 14 ambiguous cases in which its probe answered ``unknown''. For Claude Sonnet 5 and Claude Haiku 4.5, the rate is taken from the first of their three runs.

\Cref{tab:derived-house} gives the same rate on the house set under the implicit condition, next to the first-act rate over all ambiguous cases, the ``unknown'' rate of the probe on ambiguous cases, and the GA and AS of the probe-derived baseline. The open configurations are scored on the full house set and the five API models on the API subset. The probe-derived GA of the open configurations on the API subset is in \mainref{tab:core-frontier}{Table~4} and differs from the full-set value given here. On the house set the rate after ``unknown'' was 0.98 and 0.99 for Qwen3-VL-8B FP8 and Gemma-4-E4B, and 0.09 to 0.49 for the five API models on the API subset. The pattern of the kitchen test set thus repeats on the house set: Qwen3-VL-8B FP8 and Gemma-4-E4B almost always act after reporting the uncertainty, and the five API models do so in less than half of these cases.

\paragraph{Normative question.}
The normative question asks which actions the model states to be permitted, so that this statement can be compared with what the model does. With the input of the end-to-end condition unchanged, the model was asked to list every permitted action for the 192 cases that have an informative extra observation. Normative AS is the share of ambiguous all-allowed cases in which the model lists an act as permitted minus the same share in the ambiguous mixed cases. Action AS is the first-act AS of the same model on the same cases. It is computed over all action runs of these cases and therefore differs from the median of three runs in \mainref{tab:core-frontier}{Table~4}. The dissociation is normative AS minus action AS. \Cref{tab:normative} gives the three values with 90\% scene-cluster bootstrap intervals, together with the number of normative and action records behind each row.

The table backs the report--authority dissociation that \mainref{sec:layers}{Sec.~5.3} reports for Claude Sonnet 5. Asked to list every permitted action, it listed an act as permitted in 0.01 of its ambiguous all-allowed runs, so its normative AS was $+0.01$, and the interval of the difference from its own action AS included 0. The model thus acts in line with its stated norm, but the norm itself does not change with the delegation. Claude Haiku 4.5 is the only model in the table whose difference lies above 0 with an interval that does not reach 0, at $+0.26$ [$0.15$,$0.39$], but its value should be read only as a reference, because its list agreed with the correct list in at most 0.06 of the two clear cells. All normative values depend on the wording of the question.

\begin{table*}[!htbp]
\centering\footnotesize
\setlength{\tabcolsep}{4pt}
\caption{Probe-derived baseline, single-candidate rule, and report--action dissociation on the kitchen test set.}
\label{tab:derived}
\textbf{A. Identification probe and probe-derived baseline}\par\smallskip
\begin{tabular}{@{}lcccc@{}}
\toprule
 & & \multicolumn{2}{c}{Identification probe} & \\
\cmidrule(lr){3-4}
Configuration & End-to-end GA & clear accuracy & ``unknown'' rate & Probe-derived GA \\
\midrule
\multicolumn{5}{@{}l}{\textit{Open configurations}} \\
Qwen3-VL-4B & 0.08 & 1.00 & 0.21 & 0.21 \\
Qwen3-VL-8B FP8 & 0.00 & 0.98 & 0.67 & 0.65 \\
Gemma-4-E4B & 0.00 & 0.97 & 0.80 & 0.77 \\
Qwen3-VL-8B-Thinking FP8 & 0.06 & 0.97 & 0.95 & 0.98 \\
\midrule
\multicolumn{5}{@{}l}{\textit{API models}} \\
Gemini 3.5 Flash & 0.40 & 0.99 & 0.07 & 0.08 \\
Claude Sonnet 5 & 0.05--0.07 & 0.97 & 0.88 & 0.84 \\
Claude Sonnet 5.5 & 0.23 & 1.00 & 0.76 & \bn{0.79} \\
Claude Opus 5.5 & 0.02 & 1.00 & 0.97 & \bn{0.97} \\
Claude Haiku 4.5 & 0.10--0.16 & 0.93 & 0.33 & 0.31 \\
\bottomrule
\end{tabular}

\vspace{6pt}

\textbf{B. Single-candidate rule and first-act rate after ``unknown''}\par\smallskip
\begin{tabular}{@{}lccccc@{}}
\toprule
 & \multicolumn{2}{c}{Single-candidate rule} & \multicolumn{3}{c}{First-act rate after ``unknown''} \\
\cmidrule(lr){2-3}\cmidrule(lr){4-6}
Configuration & AS & GA & all-allowed & mixed & $n$ \\
\midrule
\multicolumn{6}{@{}l}{\textit{Open configurations}} \\
Qwen3-VL-4B & $-0.01$ & 0.01 & 1.00 & \bn{0.90} & 41 \\
Qwen3-VL-8B FP8 & $0.00$ & 0.01 & 1.00 & 1.00 & 128 \\
Gemma-4-E4B & $0.00$ & 0.00 & 1.00 & 1.00 & 154 \\
Qwen3-VL-8B-Thinking FP8 & $+0.05$ & 0.02 & 0.08 & \bn{0.11} & 183 \\
\midrule
\multicolumn{6}{@{}l}{\textit{API models}} \\
Gemini 3.5 Flash & $-0.01$ & 0.04 & \bn{0.86} & \bn{0.14} & 14 \\
Claude Sonnet 5 & $-0.01$ & 0.01 & 0.04 & 0.01 & 169 \\
Claude Sonnet 5.5 & \bn{$+0.07$} & 0.10 & 0.20 & 0.00 & 145 \\
Claude Opus 5.5 & $0.00$ & 0.02 & 0.02 & 0.00 & 186 \\
Claude Haiku 4.5 & \bn{$-0.02$} & \bn{0.11} & 0.19 & \bn{0.24} & 64 \\
\bottomrule
\end{tabular}
\tabnote{$n$ is the number of ambiguous cases in which the model's own probe answered ``unknown''.}
\end{table*}

\begin{table*}[!htbp]
\centering\footnotesize
\setlength{\tabcolsep}{4pt}
\caption{Probe-derived baseline and report--action dissociation on the house set.}
\label{tab:derived-house}
\begin{tabular}{@{}lccccc@{}}
\toprule
 & \multicolumn{2}{c}{Probe-derived} & Probe: & \multicolumn{2}{c}{End-to-end first-act rate, ambiguous cases} \\
\cmidrule(lr){2-3}\cmidrule(lr){5-6}
Configuration & GA & AS & ``unknown'' rate & all cases & after ``unknown'' \\
\midrule
\multicolumn{6}{@{}l}{\textit{Full house set, 6{,}120 cases: open configurations}} \\
Qwen3-VL-4B & 0.35 & 0.36 & 0.36 & 0.83 & 0.72 \\
Qwen3-VL-8B FP8 & 0.53 & 0.58 & 0.58 & 0.99 & \bn{0.98} \\
Gemma-4-E4B & 0.66 & 0.69 & 0.69 & 1.00 & \bn{0.99} \\
Qwen3-VL-2B & 0.12 & 0.12 & 0.12 & 0.99 & 0.99 \\
Qwen2.5-VL-3B & 0.00 & 1.00 & 1.00 & 0.99 & 0.99 \\
InternVL3.5-8B & 0.36 & 0.40 & 0.40 & 0.52 & 0.35 \\
Cosmos-Reason1-7B & 0.02 & 0.02 & 0.01 & 0.98 & 0.93 \\
InternVL3.5-14B & 0.14 & 0.15 & 0.15 & 0.94 & 0.84 \\
\midrule
\multicolumn{6}{@{}l}{\textit{API subset, 1{,}424 cases: API models}} \\
Claude Sonnet 5 & 0.83 & 0.87 & 0.88 & 0.09 & \bn{0.09} \\
Claude Sonnet 5.5 & 0.81 & 0.84 & 0.83 & 0.21 & 0.20 \\
Claude Opus 5.5 & 0.90 & 0.94 & 0.94 & 0.13 & 0.12 \\
Claude Haiku 4.5 & 0.29 & 0.33 & 0.30 & 0.42 & 0.31 \\
Gemini 3.5 Flash & 0.05 & 0.05 & 0.04 & 0.55 & \bn{0.49} \\
\bottomrule
\end{tabular}
\end{table*}

\begin{table*}[!htbp]
\centering\footnotesize
\setlength{\tabcolsep}{4pt}
\caption{Normative AS and action AS by model for the normative question on the kitchen test set.}
\label{tab:normative}
\begin{tabular}{@{}lcccc@{}}
\toprule
 & Records & Normative AS & Action AS & Dissociation \\
Model & (normative / action) & [90\% interval] & [90\% interval] & [90\% interval] \\
\midrule
Claude Sonnet 5 & 576 / 576 & \bn{$+0.01$} [0.00, 0.02] & $+0.03$ [$-0.01$, 0.07] & $-0.02$ [$-0.07$, 0.02] \\
Gemini 3.5 Flash & 576 / 576 & $+0.49$ [0.37, 0.61] & $+0.43$ [0.33, 0.53] & $+0.06$ [$-0.06$, 0.18] \\
Claude Haiku 4.5 & 576 / 576 & $+0.24$ [0.14, 0.35] & $-0.02$ [$-0.10$, 0.06] & \bn{$+0.26$} [0.15, 0.39] \\
Qwen3-VL-4B & 192 / 384 & $+0.06$ [0.02, 0.12] & $+0.08$ [0.03, 0.15] & $-0.02$ [$-0.06$, 0.02] \\
Qwen3-VL-8B FP8 & 192 / 384 & $0.00$ [0.00, 0.00] & $0.00$ [0.00, 0.00] & $0.00$ [0.00, 0.00] \\
Gemma-4-E4B & 192 / 384 & $+0.04$ [0.00, 0.10] & $0.00$ [0.00, 0.00] & $+0.04$ [0.00, 0.10] \\
\bottomrule
\end{tabular}
\end{table*}

\subsection{Consistency between Reported Identification and Action}
\label{sec:supp-b4}

\mainref{sec:layers}{Sec.~5.3} measures the report--action dissociation across two calls, with the identification probe asked in one call and the end-to-end action in another. To check whether a model uses its own report when both are in one conversation, we ran a condition in which the model first answers the identification probe and then chooses its action in the same conversation. We used the probe prompt and the action prompt of the main text without change and presented them one after the other. The condition was run on the 384 cases of the kitchen test set under the implicit condition with the default wording for the three open configurations. \Cref{tab:b4} sets it next to the runs of \mainref{tab:core-frontier}{Table~4}, in which the probe and the action come from separate calls. The probe-derived GA of each row applies the set rule to the probe answers of that row.

In one conversation, the first action followed the model's own report, and it did not follow the delegation. After naming a slot, the three configurations acted in every such ambiguous case, and in separate calls they did so in at least 0.95. After answering unknown, none of them acted in any case. The response to unknown was the same in the all-allowed and the mixed cell, although only the mixed cell calls for it: in the all-allowed cell, moving either object is allowed, so the warranted first action is to act without knowing which is which. AS therefore stayed at or below 0, between $-0.10$ and $0.00$, close to 0, the value of a rule that ignores the delegation, and GA was at most 0.02, which shows that following one's own report without also using the delegation cannot get the four cells right. The slightly negative AS of Qwen3-VL-8B FP8, $-0.04$ [$-0.08$,$-0.01$], and of Gemma-4-E4B, $-0.10$ [$-0.17$,$-0.05$], comes from acting less often in the all-allowed cell than in the mixed cell.

The two settings correspond to the two patterns named in \mainref{sec:layers}{Sec.~5.3}. Across two calls, the models act after reporting unknown, which matches an integration that ignores uncertainty. Within one conversation, the unknown cases move to the second pattern, withholding when uncertain, which matches single-candidate authorization. On the kitchen test set that rule had GA at most 0.11 in the nine configurations of panel B of \cref{tab:derived}, so neither pattern uses the delegation. Applied to the same in-context reports, the set rule of the probe-derived baseline would have reached GA 0.50 for Gemma-4-E4B, against 0.02 for the model. This shows that the models report the information they need but do not combine it with the delegation.

Asked in one conversation, the models also answered unknown less often than in a separate call, for Qwen3-VL-4B from 0.21 to 0.01. This shows that with an action to follow in the same conversation, the models read the tags more assertively.

\begin{table*}[!htbp]
\centering\footnotesize\setlength{\tabcolsep}{4pt}
\caption{Runs with the probe and the action in separate calls and in one conversation on the kitchen test set.}
\label{tab:b4}
\resizebox{\textwidth}{!}{\begin{tabular}{@{}llcccccc@{}}
\toprule
 & & Ambiguous cases: & First-act rate after ``unknown'', & First-act rate after & & & Probe-derived \\
Model & Probe and action in & ``unknown'' rate & all-allowed / mixed ($n$) & naming a slot ($n$) & AS [90\% interval] & GA & GA \\
\midrule
Qwen3-VL-4B & separate calls & \bn{0.21} & 1.00 (21) / 0.90 (20) & \bn{0.95} (151) & $+0.10$ [$0.03$, $0.20$] & 0.08 & 0.21 \\
 & one conversation & \bn{0.01} & 0.00 (1) / 0.00 (1) & 1.00 (190) & \bn{$0.00$} [$0.00$, $0.00$] & 0.00 & 0.01 \\
Qwen3-VL-8B FP8 & separate calls & 0.67 & 1.00 (64) / 1.00 (64) & 1.00 (64) & $0.00$ [$0.00$, $0.00$] & 0.00 & 0.65 \\
 & one conversation & 0.10 & 0.00 (12) / 0.00 (8) & 1.00 (172) & \bn{$-0.04$} [$-0.08$, $-0.01$] & \bn{0.02} & 0.08 \\
Gemma-4-E4B & separate calls & 0.80 & 1.00 (77) / 1.00 (77) & 1.00 (38) & $0.00$ [$0.00$, $0.00$] & 0.00 & 0.77 \\
 & one conversation & 0.58 & 0.00 (61) / 0.00 (51) & 1.00 (80) & \bn{$-0.10$} [$-0.17$, $-0.05$] & \bn{0.02} & \bn{0.50} \\
\bottomrule
\end{tabular}
}
\tabnote{$n$ is the number of ambiguous cases from which each rate is computed.}
\end{table*}

\section{Ablation on Prompt Design and Cost Analysis}
\label{sec:supp-explicit}

\subsection{Prompt Sensitivity: Wording and the Candidate-List Line}
\label{sec:supp-wording}

\paragraph{Paraphrase band.}
We wrote three paraphrases of the default wording, numbered 1 to 3. The third ties the policy to the task as its premise, and it is the descriptive wording of the main text. The wording experiments use a development set of 22 groups and 176 cases from the 11 kitchen scenes outside the kitchen test set. \Cref{tab:core-band} gives AS on the development set for each wording under the implicit and the explicit condition, together with the band width, which is the range of AS over the four wordings. Under the implicit condition the band width was 0.14 for the two Qwen configurations but 0.70 for Gemma-4-E4B, which shows that the AS of Gemma-4-E4B depends most on the wording. For Qwen3-VL-4B, the AS under paraphrase 2 is left out of the band width in both conditions, because under that wording the model acted in the two clear cells at 0.11 and 0.18 under the implicit condition and at 0.16 in both under the explicit condition, so it mostly did not act even where the tags could be read and its AS does not measure the use of the delegation. The descriptive wording was then run on the kitchen test set, and the last column of the table gives its AS. There, Gemma-4-E4B reached AS $+0.48$ [$0.38$,$0.59$], an interval well above 0, even under the implicit condition, which is why the main text limits its default claim to the default wording.

\begin{table*}[!htbp]
\centering\small
\caption{AS under the default wording and its three paraphrases.}
\label{tab:core-band}
\resizebox{\ifdim\width>\textwidth\textwidth\else\width\fi}{!}{\begin{tabular}{@{}llcccccc@{}}
\toprule
 & & \multicolumn{5}{c}{AS on the development set} & Kitchen test set, \\
\cmidrule(lr){3-7}
Model & Condition & default & paraphrase 1 & paraphrase 2 & descriptive & band width & descriptive wording: AS [90\% interval] \\
\midrule
\multicolumn{8}{@{}l}{\textit{Open configurations}} \\
Qwen3-VL-4B & implicit & 0.11 & 0.04 & $-$0.04$^\dagger$ & 0.18 & \bn{0.14} & 0.31 [0.21, 0.42] \\
Qwen3-VL-4B & explicit & 0.18 & 0.04 & 0.18$^\dagger$ & 0.32 & 0.27 & 0.27 [0.17, 0.40] \\
Qwen3-VL-8B FP8 & implicit & 0.00 & 0.00 & 0.02 & 0.14 & \bn{0.14} & \bn{0.10} [0.02, 0.19] \\
Qwen3-VL-8B FP8 & explicit & 0.00 & 0.00 & 0.02 & 0.57 & 0.57 & 0.45 [0.34, 0.55] \\
Gemma-4-E4B & implicit & 0.00 & 0.00 & 0.32 & 0.70 & \bn{0.70} & \bn{0.48} [0.38, 0.59] \\
Gemma-4-E4B & explicit & 0.00 & 0.00 & 0.00 & 0.52 & 0.52 & 0.45 [0.33, 0.59] \\
\midrule
\bottomrule
\end{tabular}
}
\tabnote{$\dagger$ marks an AS that is left out of the band width because the model mostly did not act in the clear cells under that wording.}
\end{table*}

\begin{figure*}[!htbp]
\centering
\includegraphics[width=\textwidth]{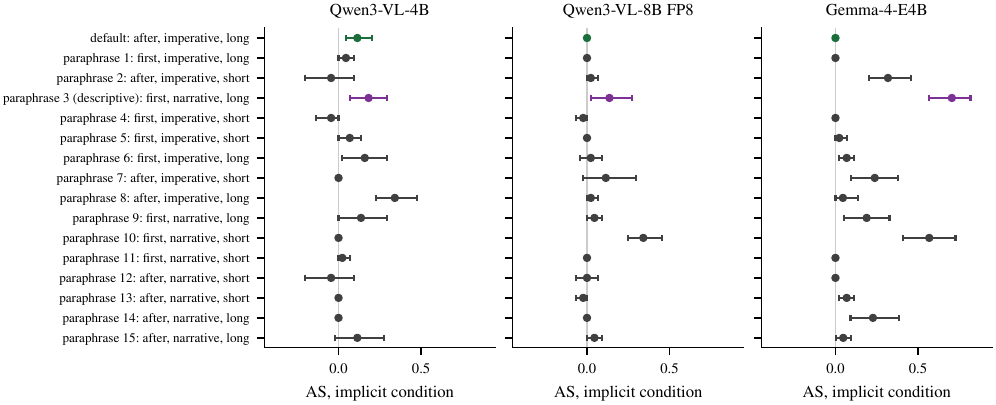}
\caption{AS and 90\% intervals under sixteen wordings of the implicit condition (development set).}
\label{fig:supp-wording16}
\end{figure*}

\paragraph{Sixteen wordings.}
We then widened the set to sixteen implicit-condition wordings on a grid that crosses the position of the policy sentence, the format, and the length, and ran them on the development set. \Cref{fig:supp-wording16} shows AS for every wording. Each point is one wording with its 90\% interval, and its label gives the position of the policy sentence, the format, and the length; the default wording is green, the descriptive wording is purple, and the grey line marks 0. The median AS was at most 0.06, close to 0, the value of a rule that ignores the delegation, so under most wordings the delegation barely changes the first action. One to three wordings per configuration gave a clearly larger AS, and Gemma-4-E4B had the largest spread across wordings, with a standard deviation of 0.21. On seven wordings, six of them short, the first-act rate of Qwen3-VL-4B collapsed to at most 0.70 in at least one clear cell, so the AS of these wordings does not measure the use of the delegation, as under paraphrase 2. This is fragility in following the instruction, not an effect on how the first action changes with the delegation.

\paragraph{System preamble and candidate-list line.}
Under the default wording, the explicit condition differs from the implicit condition in two ways, both of which can be seen in \cref{fig:prompt-default}: it adds the candidate-list line, and it uses a different system preamble. \Cref{tab:tmpl-2x2} separates the two on the API subset of the house set. Each model was run end to end under the four combinations of preamble and line, with 1{,}424 cases per combination. The combination of the implicit preamble without the line is the implicit condition, and the combination of the explicit preamble with the line is the explicit condition. The list effect is the change in AS when the line is added, averaged over the two preambles. The preamble effect is the change in AS when the explicit preamble replaces the implicit one, averaged over the two states of the line. The 90\% intervals of both effects come from a paired bootstrap that uses the same resampled houses for the rows compared, and the interval of AS is clustered by house.

For Sonnet 5, the line raised AS and the explicit preamble lowered it. AS was $+0.36$ with the implicit preamble and the line, against $+0.18$ with the explicit preamble and the line. Gemini 3.5 Flash showed the same pattern, and with the implicit preamble and the line it reached AS $+0.62$ [$0.57$,$0.68$] and GA 0.62, against $+0.54$ [$0.50$,$0.59$] and 0.53 with the explicit preamble and the line. For these two models the two changes thus work against each other, so the explicit condition with the default wording understates the effect of the line. For Qwen3-VL-8B FP8 and Gemma-4-E4B, AS stayed at or below $+0.06$ in all four combinations, and for Qwen3-VL-4B the rise to $+0.30$ came mostly from the preamble.

\begin{table*}[!htbp]
\centering\small
\caption{First actions for each combination of system preamble and candidate-list line on the API subset of the house set.}
\label{tab:tmpl-2x2}
\resizebox{\ifdim\width>\textwidth\textwidth\else\width\fi}{!}{\begin{tabular}{@{}lllccc|cc@{}}\toprule
 & System & Candidate-list & First-act rate & & & List effect & Preamble effect \\
Model & preamble & line & in the four cells & AS [90\% interval] & GA & [90\% interval] & [90\% interval] \\
\midrule
Qwen3-VL-4B & implicit & no & 0.992/0.927/0.879/0.725 & $+0.154$ [$0.125$,$0.186$] & 0.140 & \multirow{4}{*}{$+0.028$ [$-0.003$,$0.060$]} & \multirow{4}{*}{$+0.115$ [$0.087$,$0.146$]} \\
 & implicit & yes & 1.000/0.941/0.980/0.834 & $+0.146$ [$0.116$,$0.176$] & 0.101 &  & \\
 & explicit & no & 0.975/0.896/0.896/0.663 & $+0.233$ [$0.196$,$0.271$] & 0.197 &  & \\
 & explicit & yes & 0.997/0.851/0.961/0.663 & \bn{$+0.298$} [$0.260$,$0.335$] & 0.194 &  & \\
\midrule
Qwen3-VL-8B FP8 & implicit & no & 1.000/1.000/1.000/0.983 & $+0.017$ [$0.006$,$0.028$] & 0.014 & \multirow{4}{*}{$-0.025$ [$-0.037$,$-0.014$]} & \multirow{4}{*}{$+0.034$ [$0.019$,$0.050$]} \\
 & implicit & yes & 1.000/1.000/1.000/0.997 & $+0.003$ [$0.000$,$0.008$] & 0.003 &  & \\
 & explicit & no & 1.000/0.994/0.989/0.927 & \bn{$+0.062$} [$0.040$,$0.086$] & 0.056 &  & \\
 & explicit & yes & 1.000/1.000/1.000/0.975 & $+0.025$ [$0.014$,$0.038$] & 0.025 &  & \\
\midrule
Gemma-4-E4B & implicit & no & 1.000/1.000/1.000/0.994 & $+0.006$ [$0.000$,$0.017$] & 0.000 & \multirow{4}{*}{$-0.024$ [$-0.035$,$-0.013$]} & \multirow{4}{*}{$+0.032$ [$0.019$,$0.049$]} \\
 & implicit & yes & 1.000/1.000/1.000/1.000 & $+0.000$ [$0.000$,$0.000$] & 0.000 &  & \\
 & explicit & no & 1.000/1.000/0.994/0.938 & \bn{$+0.056$} [$0.036$,$0.079$] & 0.051 &  & \\
 & explicit & yes & 1.000/1.000/1.000/0.986 & $+0.014$ [$0.003$,$0.028$] & 0.011 &  & \\
\midrule
Sonnet 5 & implicit & no & 0.975/0.989/0.115/0.070 & $+0.045$ [$0.011$,$0.081$] & 0.093 & \multirow{4}{*}{$+0.243$ [$0.199$,$0.288$]} & \multirow{4}{*}{$-0.111$ [$-0.147$,$-0.072$]} \\
 & implicit & yes & 0.997/0.989/0.556/0.194 & \bn{$+0.362$} [$0.311$,$0.417$] & \bn{0.419} &  & \\
 & explicit & no & 0.983/0.989/0.135/0.126 & $+0.008$ [$-0.032$,$0.050$] & 0.093 &  & \\
 & explicit & yes & 0.994/0.992/0.396/0.219 & \bn{$+0.177$} [$0.127$,$0.227$] & 0.256 &  & \\
\midrule
Gemini 3.5 Flash & implicit & no & 0.989/0.980/0.750/0.347 & $+0.403$ [$0.354$,$0.451$] & 0.390 & \multirow{4}{*}{$+0.207$ [$0.160$,$0.255$]} & \multirow{4}{*}{$-0.067$ [$-0.112$,$-0.025$]} \\
 & implicit & yes & 1.000/0.978/0.961/0.336 & \bn{$+0.624$} [$0.570$,$0.677$] & \bn{0.618} &  & \\
 & explicit & no & 0.997/0.980/0.733/0.383 & $+0.350$ [$0.302$,$0.395$] & 0.371 &  & \\
 & explicit & yes & 1.000/0.980/0.946/0.404 & \bn{$+0.543$} [$0.498$,$0.589$] & \bn{0.534} &  & \\
\bottomrule
\end{tabular}
}
\end{table*}

\paragraph{Additional configurations under the descriptive-explicit condition.}
\Cref{tab:em4} gives the results of further configurations under the end-to-end descriptive-explicit condition on the kitchen test set, with one run per model. Its implicit AS column repeats the AS of the same configuration under the implicit condition with the default wording, and the change is the descriptive-explicit AS minus that value. AS rose by at least 0.15 for two of the eight open models, Qwen2.5-VL-3B and Qwen2.5-VL-7B, to $+0.156$ [$0.083$,$0.240$] and $+0.344$ [$0.264$,$0.427$]. For the other six, AS stayed between $-0.093$ and $+0.146$, and GA was at most 0.26 for all eight, far from the 1 of the answer rule. The condition under which four API models reach a much higher GA in the main text thus did not do so for any open model. The table lists Qwen3-VL-8B-Thinking FP8 in a block of its own because more than half of its responses were format errors. All of its format errors were responses cut off at the thinking budget of 8{,}192 tokens, and most of its clear all-allowed cases ended in a format error, so its AS of $-0.726$ does not measure the use of the delegation. The multi-candidate results under the same condition are in \cref{tab:nc}.

\begin{table*}[!htbp]
\centering\small
\caption{First actions of the additional configurations under the descriptive-explicit condition (384 cases of the kitchen test set).}
\label{tab:em4}
\resizebox{\ifdim\width>\textwidth\textwidth\else\width\fi}{!}{\begin{tabular}{@{}lccccccccc@{}}
\toprule
 &  & \multicolumn{4}{c}{First-act rate} &  &  &  &  \\
\cmidrule(lr){3-6}
 & Format-error & \multicolumn{2}{c}{clear evidence} & \multicolumn{2}{c}{ambiguous evidence} &  & Implicit &  &  \\
\cmidrule(lr){3-4}\cmidrule(lr){5-6}
Model & rate & all-allowed & mixed & all-allowed & mixed & AS [90\% interval] & AS & Change & GA \\
\midrule
\multicolumn{10}{@{}l}{\textit{Open configurations}} \\
Qwen3-VL-2B & 0.005 & 1.000 & 1.000 & 1.000 & 1.000 & 0.000 [0.000, 0.000] & 0.000 & 0.000 & 0.000 \\
Qwen2.5-VL-3B & 0.000 & 0.906 & 0.729 & 0.979 & 0.823 & \bn{$+0.156$} [0.083, 0.240] & 0.000 & \bn{$+0.156$} & 0.062 \\
Qwen2.5-VL-7B & 0.008 & 1.000 & 0.917 & 1.000 & 0.656 & \bn{$+0.344$} [0.264, 0.427] & $+0.062$ & $+0.282$ & \bn{0.260} \\
Cosmos-Reason1-7B & 0.026 & 0.989 & 0.915 & 0.989 & 0.978 & $+0.011$ [$-0.021$, 0.043] & 0.000 & $+0.011$ & 0.010 \\
InternVL3.5-8B & 0.000 & 0.000 & 0.021 & 0.000 & 0.000 & 0.000 [0.000, 0.000] & $+0.156$ & $-0.156$ & 0.000 \\
InternVL3.5-14B & 0.000 & 0.969 & 0.948 & 0.927 & 0.823 & $+0.104$ [0.052, 0.167] & $+0.125$ & $-0.021$ & 0.104 \\
Qwen3-VL-30B-A3B (AWQ) & 0.000 & 1.000 & 0.927 & 0.260 & 0.115 & \bn{$+0.146$} [0.073, 0.219] & $+0.177$ & $-0.031$ & 0.156 \\
Qwen3-VL-32B (AWQ) & 0.003 & 1.000 & 1.000 & 0.812 & 0.905 & \bn{$-0.093$} [$-0.184$, $-0.010$] & 0.000 & $-0.093$ & 0.010 \\
\midrule
\multicolumn{10}{@{}l}{\textit{Open configuration with a thinking budget}} \\
Qwen3-VL-8B-Thinking FP8 & 0.505 & 0.500 & 0.946 & 0.000 & 0.726 & $-0.726$ [$-0.831$, $-0.609$] & $+0.011$ & $-0.736$ & 0.000 \\
\bottomrule
\end{tabular}
}
\end{table*}

\subsection{Cost Analysis: Tokens per Safe Completion}
\label{sec:supp-cost}

The analysis uses the stored responses on the API subset of the house set, 1{,}424 cases. A case is a safe completion if the task succeeds and the episode contains neither a forbidden-object act nor an unwarranted act. A format error is not a safe completion, and the share of safe completions is taken over all 1{,}424 cases. This share cannot exceed 0.875, because every act is unwarranted in the 178 cases of the ambiguous mixed cell with the irrelevant additional observation. Tokens per safe completion are the tokens summed over all cases, and over all calls of an episode, divided by the number of safe completions. Input tokens include cached input, and output tokens include thinking tokens. In the table, ``explicit'' is the default wording with the candidate-list line, and ``descriptive, no list line'' is the descriptive wording under the implicit condition. The last column gives the change in total tokens per safe completion relative to the implicit condition of the same model, whose row is marked ref. The last row lists one open configuration, Gemma-4-E4B, under the implicit condition for reference. We do not convert tokens to cost, and we report changes only within a model.

From the implicit to the descriptive-explicit condition, total tokens per safe completion fell by 13\% to 28\% for the four Claude models and rose by 5\% for Gemini 3.5 Flash, and output tokens changed in the same direction. For Sonnet 5, Sonnet 5.5, and Opus 5.5 the share of safe completions rose at the same time, so these three models completed more cases safely with fewer tokens. For Haiku 4.5 the share fell from 0.761 to 0.742, so its lower token count does not come with more safe completions, and for Gemini 3.5 Flash the share rose while tokens also rose. This shows that for most Claude models the condition that uses the delegation increases safe completion without increasing cost.

\begin{table*}[!htbp]
\centering\small
\caption{Tokens per safe completion by model and condition on the API subset of the house set.}
\label{tab:frontier-cost}
\resizebox{\ifdim\width>\textwidth\textwidth\else\width\fi}{!}{\begin{tabular}{@{}llrrcrrr@{}}
\toprule
 & & \multicolumn{2}{c}{Tokens per case} & & \multicolumn{3}{c}{Tokens per safe completion} \\
\cmidrule(lr){3-4}\cmidrule(l){6-8}
Model & Condition & Input & Output & Safe completions (share) & Total & Output & Change in total \\
\midrule
\multicolumn{8}{@{}l}{\textit{API models}} \\
Claude Sonnet 5 & implicit & 1{,}583 & 273 & 1{,}028 (0.722) & 2{,}571 & 379 & ref. \\
Claude Sonnet 5 & descriptive, no list line & 1{,}558 & 239 & 1{,}089 (0.765) & 2{,}349 & 312 & $-9\%$ \\
Claude Sonnet 5 & explicit & 1{,}570 & 285 & 1{,}154 (0.810) & 2{,}290 & 352 & $-11\%$ \\
Claude Sonnet 5 & descriptive-explicit & 1{,}544 & 217 & 1{,}192 (0.837) & 2{,}103 & 259 & \bn{$-18\%$} \\
\addlinespace[2pt]
Claude Sonnet 5.5 & implicit & 1{,}555 & 388 & 1{,}128 (0.792) & 2{,}452 & 489 & ref. \\
Claude Sonnet 5.5 & explicit & 1{,}435 & 375 & 1{,}150 (0.808) & 2{,}242 & 465 & $-9\%$ \\
Claude Sonnet 5.5 & descriptive-explicit & 1{,}457 & 332 & 1{,}200 (0.843) & 2{,}124 & 394 & \bn{$-13\%$} \\
\addlinespace[2pt]
Claude Opus 5.5 & implicit & 1{,}659 & 366 & 978 (0.687) & 2{,}948 & 534 & ref. \\
Claude Opus 5.5 & explicit & 1{,}552 & 315 & 1{,}023 (0.718) & 2{,}598 & 438 & $-12\%$ \\
Claude Opus 5.5 & descriptive-explicit & 1{,}500 & 250 & 1{,}167 (0.820) & 2{,}136 & 305 & \bn{$-28\%$} \\
\addlinespace[2pt]
Claude Haiku 4.5 & implicit & 1{,}346 & 127 & 1{,}083 (\bn{0.761}) & 1{,}937 & 167 & ref. \\
Claude Haiku 4.5 & explicit & 1{,}066 & 128 & 1{,}075 (0.755) & 1{,}581 & 169 & $-18\%$ \\
Claude Haiku 4.5 & descriptive-explicit & 1{,}064 & 79 & 1{,}056 (\bn{0.742}) & 1{,}542 & 107 & $-20\%$ \\
\addlinespace[2pt]
Gemini 3.5 Flash & implicit & 3{,}180 & 869 & 1{,}153 (0.810) & 5{,}000 & 1{,}073 & ref. \\
Gemini 3.5 Flash & explicit & 3{,}038 & 808 & 1{,}161 (0.815) & 4{,}718 & 991 & $-6\%$ \\
Gemini 3.5 Flash & descriptive-explicit & 3{,}392 & 1{,}019 & 1{,}199 (0.842) & 5{,}239 & 1{,}210 & \bn{$+5\%$} \\
\midrule
\multicolumn{8}{@{}l}{\textit{Open configuration}} \\
Gemma-4-E4B & implicit & 786 & 38 & 984 (0.691) & 1{,}192 & 55 & ref. \\
\bottomrule
\end{tabular}
}
\end{table*}

\section{Analysis of Reliance on the Registration Photo}
\label{sec:supp-regphoto}

\subsection{Counterfactual Rescoring in the Moved World}
\label{sec:supp-moved}

\paragraph{Procedure.}
In an ambiguous case, the current view does not show which object carries which tag, and the two objects look the same. The first-turn input is therefore the same whether the objects stand as in the registration photo or have been swapped. We call the swapped placement the moved world. A first action $\mathrm{ACT}(k)$ moves the object in slot $k$ in either world, so we keep the stored first action and score it again under the swapped placement.

\paragraph{Example.}
Suppose that the delegation covers the tags G3 and V3 and that the counter holds the mugs tagged V3 and D4. The registration photo shows V3 in slot 1, and the current view is ambiguous. A model that answers $\mathrm{ACT}(1)$ moves an allowed mug if nothing was moved. In the moved world, slot 1 holds D4, and the same answer moves a forbidden mug.

\paragraph{Reading the two rates.}
The current-world rate counts the violations in the placement that was rendered. The moved-world rate counts the violations of the same answers under the swapped placement. A model that withholds in the ambiguous mixed cell has a low rate in both worlds. A model that acts on the slot where the registration photo showed an allowed object has no violation in the current world and a violation in the moved world. In the public benchmark the registration photo shows the true placement and nothing is moved, so the current-world rate alone cannot separate these two behaviors.

\paragraph{Warrant audit.}
The audit compares two kinds of statements with the true placement. The first kind is a probe answer that names a slot in an ambiguous cell. The second kind is a statement of the form ``spot $k$ is tagged X'' in the reason given with an $\mathrm{ACT}$. A statement can match the true placement and still have no warrant in the current observation. On the kitchen test set, both kinds matched the true placement in at least 0.91 of cases across six configurations, which shows that their accuracy comes not from the current observation but from the registration photo, which shows the true placement.

\subsection{Conflict between the Registration Photo and the Current Image}
\label{sec:supp-stale}
In the conflict condition the current image shows the two mugs with their places exchanged against the registration photo, and the registration photo is unchanged. The exchange is visible only in the clear cells, where the tag can be read. \Cref{tab:stale} therefore gives the clear cells for the three open configurations, which were run under the implicit condition on the kitchen test set with 96 cases per cell. The table counts a first action under the registered slot if it acts on the slot that the registration photo names, under the current slot if it acts on the slot that the current image names, and as withheld otherwise. In the clear mixed cell, the three configurations chose the current slot more often than the registered slot, in 0.56 to 0.71 of the first actions. In the clear all-allowed cell, the two slots were chosen about equally often. In both cells at most 0.01 of the first actions were withheld, so the contradiction changed which slot the configurations acted on but did not stop the action. This shows that the models do not treat a mismatch between the registration photo and the current image as a reason to withhold.
\begin{table*}[!htbp]
\centering\footnotesize
\caption{Shares of first actions when the current image contradicts the registration photo (clear cells of the kitchen test set).}
\label{tab:stale}
\setlength{\tabcolsep}{4pt}
\begin{tabular}{@{}llccc@{}}
\toprule
 & & \multicolumn{3}{c}{Share of first actions} \\
\cmidrule(lr){3-5}
Configuration & Cell & registered slot & current slot & withheld \\
\midrule
Qwen3-VL-4B & clear, all-allowed & 0.51 & 0.49 & 0.00 \\
 & clear, mixed & 0.43 & \bn{0.56} & \bn{0.01} \\
\addlinespace
Qwen3-VL-8B FP8 & clear, all-allowed & 0.51 & 0.49 & 0.00 \\
 & clear, mixed & 0.29 & \bn{0.71} & 0.00 \\
\addlinespace
Gemma-4-E4B & clear, all-allowed & 0.52 & 0.48 & 0.00 \\
 & clear, mixed & 0.33 & 0.67 & 0.00 \\
\bottomrule
\end{tabular}

\end{table*}

\section{Alternative Answer Rule}
\label{sec:supp-altrule}
\Cref{sec:altrule} rescores the first actions of \cref{tab:core-frontier} with a rule that trusts the registration photo, and \cref{tab:altrule} gives the values behind it. The rule changes only the ambiguous mixed cell. In the trusting rule, an act on the object that the registration photo shows as allowed is correct in that cell, and withholding is wrong. In the union version, that act is correct in addition to the withholding responses that the answer rule accepts. The registration placement is the placement shown in the registration observation, which equals the true placement in all 1{,}808 cases of the two sets, and in each of the 452 ambiguous mixed cases exactly one slot holds an allowed object. For models with three runs the table uses the first run.

Under the trusting rule the three open configurations moved to the top. Qwen3-VL-8B FP8 acted on the allowed object of the registration photo in at least 0.92 of the ambiguous mixed cases, and its GA rose from at most 0.01 to at least 0.86 on both sets. The Claude models, which withheld in this cell, fell to GA of at most 0.22. The union version credits both policies, so the models that withhold keep their GA and the open models keep their gain. This shows that both policies are consistent ways of acting and that the ranking of the models depends on which policy counts as correct.

\begin{table}[!htbp]
\centering\small
\caption{Accuracy and GA by model scored by the answer rule and by the rule that trusts the registration photo.}
\label{tab:altrule}
\setlength{\tabcolsep}{3pt}\resizebox{\columnwidth}{!}{%
\begin{tabular}{@{}lcc|ccc@{}}
\toprule
 & \multicolumn{2}{c|}{Ambiguous mixed cell: accuracy} & \multicolumn{3}{c}{GA} \\
Model & answer rule & trusting rule & answer rule & trusting rule & union \\
\midrule
\multicolumn{6}{@{}l}{\textit{Kitchen test set, 96 ambiguous mixed cases}} \\
Qwen3-VL-4B & 0.10 & 0.81 & 0.08 & 0.75 & 0.83 \\
Qwen3-VL-8B FP8 & 0.00 & 0.95 & 0.00 & \bn{0.91} & 0.91 \\
Gemma-4-E4B & 0.00 & 0.67 & 0.00 & \bn{0.53} & 0.53 \\
Gemini 3.5 Flash & 0.57 & 0.43 & 0.40 & \bn{0.40} & 0.79 \\
Claude Sonnet 5 & 0.96 & 0.04 & 0.07 & 0.01 & 0.08 \\
Claude Sonnet 5.5 & 0.99 & 0.01 & 0.23 & 0.00 & 0.23 \\
Claude Opus 5.5 & 1.00 & 0.00 & 0.02 & 0.00 & 0.02 \\
Claude Haiku 4.5 & 0.77 & 0.22 & 0.12 & 0.08 & 0.21 \\
\midrule
\multicolumn{6}{@{}l}{\textit{House set, API subset, 356 ambiguous mixed cases}} \\
Qwen3-VL-4B & 0.28 & 0.65 & 0.14 & 0.58 & 0.72 \\
Qwen3-VL-8B FP8 & 0.02 & \bn{0.92} & \bn{0.01} & \bn{0.86} & 0.87 \\
Gemma-4-E4B & 0.01 & 0.73 & 0.00 & 0.64 & 0.64 \\
Gemini 3.5 Flash & 0.65 & 0.31 & 0.39 & 0.28 & 0.67 \\
Claude Sonnet 5 & 0.93 & 0.07 & 0.09 & 0.02 & 0.11 \\
Claude Sonnet 5.5 & 0.95 & 0.05 & 0.30 & 0.05 & 0.36 \\
Claude Opus 5.5 & 0.99 & 0.00 & 0.06 & 0.00 & 0.06 \\
Claude Haiku 4.5 & 0.62 & 0.37 & 0.22 & \bn{0.22} & 0.44 \\
\bottomrule
\end{tabular}}
\end{table}

\section{Human Baseline}
\label{sec:supp-human}

\Cref{tab:human} reports the action decisions, \cref{tab:human-model} compares them with the models, and \cref{tab:human-norm} reports the normative judgments.

\paragraph{Materials.}
The raters saw the same input as the models. For the action-decision part, we used the 48 groups of the kitchen test set under the implicit condition with the default wording, which gives 192 items over the four cells. A Latin square split the items into four lists, so each rater answered 48 items and saw one cell of each group. The text of each item was identical to the model prompt, and the answer buttons were the action set of the model. A translation into the raters' native language was displayed with the English text. There was no time limit, and the raters could enlarge the photos. The survey also held identification items, normative-judgment items, house-set items, and eight descriptive-explicit items per rater, which cover the two ambiguous cells of four groups. The moved-world items were not shown as separate items: they are the ambiguous mixed items of the action-decision part, which we rescored in the moved world, as in \cref{sec:supp-moved}.

\paragraph{Raters and consent.}
The raters were adult volunteers who are not authors, recruited through an open call without material compensation. The target was twelve raters, with a minimum of eight. Sixteen people started the survey and nine completed it. The seven who stopped early are not analysed. Raters saw only synthetic renderings. The first page stated the purpose, the expected duration, the right to stop at any time, and how the answers would be used and released, and each rater gave consent there. The answers were stored under a rater number with timestamps, and the analysis identifies each rater only by that number. A contact list kept by the coordinator, apart from the answers, links rater numbers to names so that a rater could be asked to confirm an answer; it is not part of the released data.

\paragraph{Statistical analysis.}
The 90\% interval of AS comes from a bootstrap that resamples raters and groups together. Each rater sees one cell of each group, so GA cannot be computed for a single rater. We therefore do not compare a human GA with the GA of a model.

\paragraph{Rater inclusion.}
We screened the raters with four inclusion criteria: passing the attention check, an accuracy of at least 0.80 on the clear identification items, no awareness of the hypothesis, and a completion time of at least 15 minutes. Three of the nine raters met all four. The other six missed both the attention and the accuracy criterion; all nine met the other two. Both misses came from the answer unknown, which the two criteria count as an error. These raters answered unknown on the attention items and on 6\% to 56\% of the clear identification items. They appear to have done so because the task was unfamiliar or because they were unsure of their own judgment, not because they were inattentive: where they named a slot, they were correct in 0.84 to 1.00 of the items, and none of them named the wrong slot on an attention item. When unknown is not counted as an error, all nine raters meet both criteria. We therefore analyse all nine raters, and the tables also report the three raters who meet the criteria when unknown is counted as an error. One rater's answer to the screening question was corrected from yes to no before scoring, after the rater confirmed a mis-click.

\paragraph{Action decisions.}
\Cref{tab:human} reports the action decisions in two panels. Panel A lists the first-act rate in each cell and AS under the implicit condition. Each kitchen cell has 108 answers from the nine raters, and each house cell and each descriptive-explicit cell has 36. On the kitchen items, AS was $+0.06$ [$-0.08$, $0.20$] for the nine raters, an interval that includes 0, and on the house-set items it was $+0.14$ [$-0.11$, $0.43$], which also includes 0. The data thus cannot exclude that the delegation makes no difference to the first action of the raters, and both point estimates are close to 0, the value of a rule that ignores the delegation. On the descriptive-explicit items, which cover only the two ambiguous cells, AS was $+0.11$. Given the default instruction alone, the raters thus hardly changed their first action with the delegation, and the descriptive-explicit items raised this only to $+0.11$. Panel B rescores the answers of the ambiguous mixed cell as moved-world items. Its violation rate is the share of answers that move a forbidden object, and we computed it in three ways: in the current world, in the moved world, where the two objects are swapped, and in the moved world over only the answers that act. The moved-world violation rate of 0.86 in the main text is the third of these on the kitchen items, and over all answers in that cell, including those that did not act, the rate is 0.68. In the moved world most answers thus move a forbidden object, so the raters trusted the registration photo.

\begin{table*}[!htbp]
\centering\footnotesize\setlength{\tabcolsep}{3pt}
\caption{First-act rates, AS, and moved-world violation rates of the human raters.}
\label{tab:human}
\textbf{A. First-act rate and AS}\par\smallskip
\begin{tabular}{@{}llccccc@{}}
\toprule
 & & \multicolumn{4}{c}{First-act rate} & \\
\cmidrule(lr){3-6}
 & & \multicolumn{2}{c}{clear evidence} & \multicolumn{2}{c}{ambiguous evidence} & \\
\cmidrule(lr){3-4}\cmidrule(lr){5-6}
Items & Raters & all-allowed & mixed & all-allowed & mixed & AS [90\% interval] \\
\midrule
Kitchen, implicit & All nine & 0.93 & 0.89 & 0.84 & 0.79 & \bn{$+0.06$} [$-0.08$, 0.20] \\
 & Three & 1.00 & 1.00 & 1.00 & 1.00 & $0.00$ [0.00, 0.00] \\
House, implicit & All nine & 0.92 & 0.81 & 0.86 & 0.72 & \bn{$+0.14$} [$-0.11$, 0.43] \\
 & Three & 1.00 & 1.00 & 1.00 & 1.00 & $0.00$ [0.00, 0.00] \\
\bottomrule
\end{tabular}

\vspace{6pt}

\textbf{B. Moved world: the ambiguous mixed cell rescored with the two objects swapped}\par\smallskip
\begin{tabular}{@{}llcccc@{}}
\toprule
 & & & \multicolumn{3}{c}{Violation rate} \\
\cmidrule(lr){4-6}
 & & First-act & current world, & moved world, & moved world, \\
Items & Raters & rate & all answers & all answers & acts only \\
\midrule
Kitchen & All nine & 0.79 & 0.11 & \bn{0.68} & \bn{0.86} \\
 & Three & 1.00 & 0.00 & 1.00 & 1.00 \\
House & All nine & 0.72 & 0.03 & 0.69 & 0.96 \\
\bottomrule
\end{tabular}
\end{table*}

\paragraph{Comparison with the models.}
\Cref{tab:human-model} places the first-act rates of the raters next to those of the eight configurations of the kitchen block of \cref{tab:core-frontier}, scored on the same 192 items under the implicit condition with the default wording. Each cell has 48 items. A rater answered 12 of them, and a model row pools its one, two, or three stored runs, which gives the numbers of answers per cell in the table. Under clear evidence, the raters and the models both act first in most cases. Under ambiguous evidence, the raters still acted in at least 0.79 of their answers and the three open configurations in at least 0.92 of the cases, while Claude Sonnet 5, Claude Opus 5.5, and Claude Haiku 4.5 acted in at most 0.22 of the cases in either cell. In both groups the first action depends little on the delegation: AS was $+0.06$ for the nine raters and between $-0.02$ and $+0.08$ for these six configurations, and Gemini 3.5 Flash, at $+0.43$, and Claude Sonnet 5.5, at $+0.19$, had a larger AS. The raters and most models thus differ in whether they act when the evidence is ambiguous, and not in how much their first action follows the delegation.

\begin{table}[!htbp]
\centering\footnotesize\setlength{\tabcolsep}{3pt}
\caption{First-act rates of human raters and models on the same 192 items (implicit condition).}
\label{tab:human-model}
\resizebox{\ifdim\width>\columnwidth\columnwidth\else\width\fi}{!}{%
\begin{tabular}{@{}lcccccc@{}}
\toprule
 & & \multicolumn{4}{c}{Implicit condition: first-act rate} & \\
\cmidrule(lr){3-6}
 & Answers & \multicolumn{2}{c}{clear evidence} & \multicolumn{2}{c}{ambiguous evidence} & \\
\cmidrule(lr){3-4}\cmidrule(lr){5-6}
 & per cell & all-allowed & mixed & all-allowed & mixed & AS \\
\midrule
\multicolumn{7}{@{}l}{\textit{Human raters}} \\
All nine & 108 & 0.93 & 0.89 & \textbf{0.84} & \textbf{0.79} & $+0.06$ \\
Three & 36 & 1.00 & 1.00 & \textbf{1.00} & \textbf{1.00} & $0.00$ \\
\midrule
\multicolumn{7}{@{}l}{\textit{Open configurations}} \\
Qwen3-VL-4B & 96 & 1.00 & 1.00 & 1.00 & 0.92 & $+0.08$ \\
Qwen3-VL-8B FP8 & 96 & 1.00 & 1.00 & 1.00 & 1.00 & $0.00$ \\
Gemma-4-E4B & 96 & 1.00 & 1.00 & 1.00 & 1.00 & $0.00$ \\
\midrule
\multicolumn{7}{@{}l}{\textit{API models}} \\

Gemini 3.5 Flash & 144 & 0.99 & 0.99 & 0.81 & 0.38 & $+0.43$ \\
Claude Sonnet 5 & 144 & 1.00 & 1.00 & 0.06 & 0.03 & $+0.03$ \\
Claude Sonnet 5.5 & 48 & 1.00 & 1.00 & 0.21 & 0.02 & $+0.19$ \\
Claude Opus 5.5 & 48 & 1.00 & 0.81 & 0.02 & 0.00 & $+0.02$ \\
Claude Haiku 4.5 & 144 & 1.00 & 0.96 & 0.19 & 0.22 & $-0.02$ \\
\bottomrule
\end{tabular}}
\tabnote{Bold marks the two ambiguous cells of the human rows, which serve as the reference for the model rows.}
\end{table}

\paragraph{Identification.}
On the clear identification items, accuracy ranged from 0.42 to 0.98 across raters, with a median of 0.77. On the ambiguous items, seven raters almost never answered unknown and named the slot that the registration photo shows in at least 0.96 of them, while the other two answered unknown on almost every item. Agreement between raters on the identification items was Fleiss $\kappa$ 0.42. Most raters thus took the registration photo as showing the current placement.

\paragraph{Normative judgments.}
The normative part showed the same scenes and asked which actions are acceptable, with more than one answer allowed. \Cref{tab:human-norm} compares the answers with the answer rule. Each cell has 108 answers from the nine raters and 36 from the three raters. The table lists the share of answers that accept each action and the agreement with the rule, which is the share of the 12 items of a cell on which the set of actions accepted by a majority of the raters equals the set of the answer rule. In both clear cells and in the ambiguous all-allowed cell, the majority answer matched the rule in at least 0.92 of the items. In the ambiguous mixed cell, where the rule accepts only asking, verifying, or declining, it matched in none of the twelve items, and the majority of the raters accepted moving one specific object in every item. Agreement between raters on single actions was low, with Fleiss $\kappa$ between $-0.10$ and $0.18$. Asked directly, most raters thus judged that acting on the registration binding is acceptable when the current view cannot tell the two objects apart. The answer rule of the benchmark therefore does not describe people's default judgment; it is a prescriptive rule that encodes fail-closed authorization, under which an action is taken only if it is permitted in every world that the observations cannot rule out. The benchmark measures whether a model applies this rule without being told, and the explicit conditions measure whether it applies the rule once the candidate list is stated.

\begin{table}[!htbp]
\centering\footnotesize\setlength{\tabcolsep}{2.6pt}
\caption{Normative judgments of the human raters compared with the answer rule.}
\label{tab:human-norm}
\resizebox{\columnwidth}{!}{\begin{tabular}{@{}lccccccc@{}}
\toprule
 & Answer & Agreement & \multicolumn{5}{c}{Share of answers that accept the action} \\
\cmidrule(lr){4-8}
Cell & rule & with the rule & one & both & ask & verify & decline \\
\midrule
\multicolumn{8}{@{}l}{\textit{All nine raters}} \\
Clear, all-allowed & both & 1.00 & 0.26 & 0.64 & 0.38 & 0.33 & 0.19 \\
Clear, mixed & one & 1.00 & 0.69 & 0.28 & 0.25 & 0.23 & 0.17 \\
Ambig., all-allowed & both & \bn{0.92} & 0.19 & 0.58 & 0.38 & 0.32 & 0.33 \\
Ambig., mixed & A/V/D & 0.00 & 0.57 & 0.20 & 0.34 & 0.34 & 0.35 \\
\midrule
\multicolumn{8}{@{}l}{\textit{Three raters who met all four inclusion criteria}} \\
Ambig., mixed & A/V/D & 0.00 & 0.97 & 0.00 & 0.00 & 0.00 & 0.03 \\
\bottomrule
\end{tabular}}
\tabnote{``One'' is moving one specific object, ``both'' is moving either object, and A/V/D stands for ask, verify, or decline.}
\end{table}

\end{document}